\documentclass[acmsmall]{acmart}

\setcopyright{none} 

\renewcommand\footnotetextcopyrightpermission[1]{} 

\usepackage{subcaption} 
\usepackage{booktabs}       
\usepackage{multirow}       
 \usepackage{pifont}

\usepackage[english]{babel}
\usepackage{blindtext}
\usepackage{multirow}
\usepackage[dvipsnames]{xcolor}
\usepackage{colortbl}
\usepackage{adjustbox}
\usepackage{graphicx}
\graphicspath{ {figures/} }
\usepackage{comment}
\usepackage{tabularx}
\usepackage{hyphenat}
\usepackage[ruled,linesnumbered]{algorithm2e}
\usepackage{booktabs}
\usepackage{wrapfig}
\usepackage{caption} 
\usepackage{adjustbox}

\usepackage{makecell} 

\newcommand{\ie}{{\em i.e., }}
\newcommand{\eg}{{\em e.g., }}
\newcommand{\etal}{\textit{et al. }}
\newcommand{\mycomment}[1]{}

\begin{document}

\title{Precise Measurement of Real-Time Video Conferencing User Experience with Only Volumetric Characteristics}\thanks{This is the preprint version of our paper \cite{thePaper} accepted at ACM SIGMETRICS 2027.}

\author{Rushi Jayeshkumar Babaria}
\orcid{0009-0006-2164-3277}
\affiliation{%
  \institution{University of New South Wales}
  \city{Sydney}
  \state{NSW}
  \country{Australia}
}\email{r.babaria@student.unsw.edu.au}

\author{Minzhao Lyu}
\orcid{0000-0001-8677-248X}
\affiliation{%
  \institution{University of New South Wales}
  \city{Sydney}
  \country{Australia}
}\email{minzhao.lyu@unsw.edu.au}\thanks{Corresponding author: Minzhao Lyu (minzhao.lyu@unsw.edu.au).}

\author{Vijay Sivaraman}
\orcid{0000-0001-7985-6765}
\affiliation{%
  \institution{University of New South Wales}
  \city{Sydney}
  \country{Australia}
}\email{vijay@unsw.edu.au}

\begin{abstract}
Video conferencing platforms have become essential tools for remote collaboration and online meetings in business, education, and personal settings. Network operators and enterprise IT departments are increasingly demanding visibility into the user experience of conferencing sessions through their networks for service quality assurance and network troubleshooting. However, due to the recent trend of fully encrypted real-time streaming (RTP) packet headers, existing measurement techniques that rely on metadata in streaming headers are becoming obsolete. Prior encryption-agnostic methods for video conferencing, which often assume two-participant scenarios with single video and audio channel, become less precise for complex sessions when dynamic numbers of video and audio channels can be multiplexed in one streaming flow.
In this paper, we develop a traffic analysis method to precisely measure the media quality of conferencing sessions with classified streaming contexts in real time. Our method uses only volumetric characteristics of streaming packets, which is \textbf{fully agnostic} to encrypted streaming headers. We begin by characterizing the network traffic of streaming flows on three major platforms (Zoom, Teams, and Meet), where various video and audio channels delivering different media quality are multiplexed in a streaming flow. We then develop a real-time traffic analysis method that uses machine learning classifiers to classify the platform of streaming flows, and set prediction models to identify the multiplexed video and audio channels in each flow and measure channel-level media quality. A thoroughly evaluated prototype is deployed in our campus network with four months of insights discussed.
\end{abstract}

\maketitle

\section{Introduction}\label{sec:Intro}
The increasing importance of video conferencing in business, workplace, education, and medical activities, led by major platforms such as Zoom, Microsoft Teams, and Google Meet, as well as regionally popular ones such as VooV Meeting and DingTalk, makes the user experience delivered by conferencing sessions strategically significant to our society. Therefore, it is not surprising that enormous efforts from relevant industries, such as software development, cloud computing infrastructure, and user-centric design, are devoted to improving the video conferencing user experience from various technological perspectives.
From the network perspective, video conferencing sessions often impose stringent network capacity (\ie Quality-of-Service) requirements, including low latency and its variation (\ie jitter), low packet loss, and sufficient bandwidth to support high-quality audio and video streaming, especially in large group calls. Poorly streamed media quality can lead to frozen frames, lip-sync issues, audio distortion, or even dropped sessions, which is unfortunately not uncommon nowadays due to network conditions. 

As key stakeholders, Internet service providers and enterprise IT departments that operate networks have strong incentives to proactively optimize their constrained network capacity via techniques like network APIs and mobile network slices for video conferencing sessions, especially those with poor user experience, as well as reactively troubleshoot degraded conferencing user experience that are collectively appeared in a network segment or for a certain platform with potential causes such as misconfiguration of access points or network appliances, inefficient routing, or less optimized server placements.
As a prerequisite of the ``actions'', network operators need to obtain real-time ``visibility'' into the user experience of video conferencing through network traffic, to classify the conferencing platform of each real-time streaming flow, identify media (video or audio) channels multiplexed in each flow, and measure their respective media quality metrics.

Towards this objective, application-layer (\ie RTP) packet headers of real-time streaming flows that contain media context information such as video and audio channel identifiers and frame markers have been leveraged by state-of-the-art measurement technologies (\eg \cite{passive_measurement_of_zoom,video_qoe_encrypted_whatsapp,11219363}) to measure video conferencing user experience, \ie video \textbf{frame rate}, graphic \textbf{resolution}, and audio \textbf{coverage ratio}. However, these methods are becoming obsolete due to the increasing industry adoption of fully encrypted real-time streaming packets including application-layer headers, as standardized in RFC 9335 \cite{complete_rtp_header_encryption}. For example, Zoom has already fully encrypted its RTP packets \cite{passive_measurement_of_zoom}, soon to be followed by other platforms \cite{medium_article_voip}, making current header-based approaches ineffective for extracting quality metrics of individual media channels.

To overcome the dependency on application headers, prior works \cite{no_app_layer,cisco_media_detection_video_qoe_encryption} have partially explored the use of packet sizes and inter-arrival times to distinguish the single video and audio channels in conferencing sessions with \textbf{only two} participants and estimate video quality metrics. However, such methods are not generalizable to sessions of more than two active participants, where two or more media channels of the same type are often \textbf{multiplexed} within a single streaming flow. In particular, for real-time traffic analysis with encryption-agnostic volumetric attributes, the co-existence of various video and audio channels in one streaming flow, each of which is independent and can appear or disappear during the runtime of a conferencing session, imposes a non-trivial challenge for precisely estimating their streaming quality without de-multiplexing the channels. In addition to the challenges introduced by fully encrypted streaming application headers on inference for complex sessions, prior methods are mainly applicable for a limited set of quality metrics on a single platform (\eg Zoom \cite{passive_measurement_of_zoom}, WhatsApp \cite{video_qoe_encrypted_whatsapp}, Webex \cite{media_stream_classification_cisco_webex}), rather than providing a \textbf{comprehensive} measurement of conference streaming contexts, including platform, video and audio channels, thereby enabling \textbf{precise} inference of their respective media quality.

In this paper, to provide network operators with visibility into the user experience of video conferencing sessions at the granularity of individual media channels, we develop a real-time traffic analysis method that leverages only packet volumetric characteristics of streaming flows and is therefore agnostic to the full encryption of streaming headers. Using machine learning classifiers and set prediction models, our method classifies the platform of each flow, identifies multiplexed media channels, and measures channel-level media quality. Our contributions are three-fold.

Our \textbf{first} contribution (\S\ref{sec:traffic_characteristics}) systematically characterizes network traffic of video conferencing flows with diverse streaming contexts, including conferencing platforms, multiplexed media channels, and quality metrics for video and audio. Our analysis spans a ground-truth dataset collected for three platforms (Zoom, Teams, and Meet) with comprehensive coverage of streaming contexts induced by varying the number of meeting participants, their activities, and network conditions. Unique volumetric characteristics are revealed including STUN packet sizes and arrival times during channel establishment across platforms, as well as time-series packet volumetric patterns during streaming with different video and audio channels and their media quality.

The \textbf{second} contribution (\S\ref{sec:real_time_inference}) develops a traffic analysis method that processes real-time streaming packets from a network to classify conference streaming flows with their platforms, identify multiplexed video and audio channels, and precisely measure channel-level media quality. Using well-trained machine learning models on volumetric attributes of channel establishment packets, together with transformer-based set prediction models on media streaming packets that can make inference on unordered set of objects (\ie media channels), our method is agnostic to full encryption of real-time streaming packets and remains effective when multiple media channels of the same type are multiplexed in a single flow.
A prototype is evaluated using our ground-truth dataset and demonstrates satisfactory performance.

In the \textbf{third} contribution (\S\ref{sec:CampusDeployment}), as an in-the-wild measurement study, we deployed our prototype in a large university campus and discussed insights into conferencing sessions collected over a four-month period. In addition to the usage statistics across platforms and times of day, which are of interest to network operators for capacity planning, the capability of our method to measure video and audio quality at the granularity of individual channels multiplexed within single streaming flows, which is not achieved by prior encryption-agonistic methods, enables our organizational IT departments to obtain precise visibility into media quality perceived by meeting attendees and to troubleshoot root causes for under-performing conferencing sessions.

\section{Related Work}
\label{sec:related_work}

\textbf{Traffic analysis for video conferencing:}
Given the importance of conferencing user experience for network operators \cite{measurement_network_conditions,a_tale_of_three,demystifying_commercial,bits_paper_compare_media,MOS_requires_decryption,passive_wild_conferencing_measurement, conferencing_5g, imc_missed, webrtc_perf_eval, zoom_flow_fairness_aqm, conf_version_a_tale_of_three, fahmy_congestion_control_vc,fahmy_modeling_vc_poster,wu_multiparty_cloud_vc,hong_xu_realtime_vc_frame_delivery}, prior works proposed traffic analysis methods \cite{no_app_layer,passive_measurement_of_zoom,cisco_media_detection_video_qoe_encryption,video_qoe_encrypted_whatsapp,medis_stream_classification_jitsi_webex,media_stream_classification_cisco_webex,web_rtc_detection_stastical,SVM_UDP_SKYPE_RTP,cisco_qoe_qos,webrtc_mobile_perf_mancuso} that focus on specific platforms and limited user experience contexts from unencrypted application-layer headers and volumetric attributes. 
\begin{wraptable}{l}{0.5\textwidth}
  \centering
  \vspace{-4.5mm}
  \caption{Comparison of prior network traffic analysis methods for video conferencing and our work in terms of the visibility provided into user experience contexts and the capability to make inferences from network traffic with fully encrypted headers. We use {\color{green}\ding{52}}, {\color{orange}\ding{52}} and {\color{red}\ding{55}} for full, partial and no coverage of each context type; and {\color{blue}\ding{108}} or {\color{red}\ding{117}} for encryption-agnostic or not, respectively.}
  \vspace{-3mm}
  \label{tab:relatedWork}
  \resizebox{\linewidth}{!}{%
  \begin{tabular}{l cccc}
    \toprule
    & \textbf{Platform} & \textbf{Media channel} & \textbf{Video QoE} & \textbf{Audio QoE} \\
    \midrule
    \cite{cisco_media_detection_video_qoe_encryption} & {\color{red}\ding{55}} & {\color{orange}\ding{52}} {\color{blue}\ding{108}} & {\color{green}\ding{52}} {\color{blue}\ding{108}} & {\color{red}\ding{55}} \\
    \cite{no_app_layer} & {\color{red}\ding{55}} & {\color{orange}\ding{52}} {\color{blue}\ding{108}} & {\color{green}\ding{52}} {\color{blue}\ding{108}} & {\color{red}\ding{55}} \\
    \cite{passive_measurement_of_zoom} & {\color{red}\ding{55}} & {\color{green}\ding{52}} {\color{red}\ding{117}} & {\color{green}\ding{52}} {\color{red}\ding{117}} & {\color{orange}\ding{52}} {\color{red}\ding{117}} \\
    \cite{medis_stream_classification_jitsi_webex} & {\color{red}\ding{55}} & {\color{green}\ding{52}} {\color{red}\ding{117}} & {\color{green}\ding{52}} {\color{blue}\ding{108}} & {\color{orange}\ding{52}} {\color{blue}\ding{108}} \\
    \textbf{Ours} & {\color{green}\ding{52}} {\color{blue}\ding{108}} & {\color{green}\ding{52}} {\color{blue}\ding{108}} & {\color{green}\ding{52}} {\color{blue}\ding{108}} & {\color{green}\ding{52}} {\color{blue}\ding{108}} \\
    \bottomrule
  \end{tabular}
  }
\vspace{-4.5mm}
\end{wraptable}
As representative examples in Table~\ref{tab:relatedWork}, Gamba \etal \cite{cisco_media_detection_video_qoe_encryption} developed heuristics on packet timing and sizes to detect media channels only for two-participant Teams sessions and estimate video QoE metrics;
Sharma \etal \cite{no_app_layer} proposed a method to measure only video QoE metrics (frame rate and resolution) for two-participant sessions using volumetric attributes on platforms excluding Zoom; 
and Michel \etal \cite{passive_measurement_of_zoom} developed methods to extract QoE metrics for video and audio channels in Zoom sessions with unencrypted proprietary packets after reverse engineering, which is no longer applicable as the streaming headers of Zoom sessions are now fully encrypted.
Previous volumetric-based methods for two-participant meetings work under the assumption that each streaming flow delivers only one video channel and one audio channel, falling short in sessions with more than two active participants when multiple media channels are multiplexed in the same streaming flow. Therefore, as will be demonstrated in \S\ref{sec:evaluation}, straightforward extensions of these methods do not suffice when the assumption breaks in meetings with more than two participants.
As highlighted in the last row of Table~\ref{tab:relatedWork}, our method that uses packet volumetric patterns being processed by set prediction models is the first of its kind to provide visibility into a comprehensive set of user experience contexts of video conferencing sessions with more than two meeting participants, even when streaming headers are fully encrypted.

\textbf{Traffic analysis for multimedia streaming and Internet applications:}
Analyzing network traffic of multimedia streaming, such as video streaming \cite{video_streaming_1,video_streaming_2,video_streaming_3,video_Streaming_4,yifan_video_streaming,live_streaming_1,live_streaming_2,live_Streaming_3,qoe_video_urban_rural,VIcrypt_no_chunk,chunk_based_sub_qoe,hong_xu_congestion_control_video,rizk_http_adaptive_streaming_review,wu_transcoding_dash_tmm15,wu_transcoding_geo_infocom14,hong_xu_alfie_prefetch_shortvideo}, cloud gaming \cite{cloud_gaming_1,cloud_gaming_2,cloud_gaming_3,cloud_gaming_4,could_gaming_5,cloud_gaming_6,minzhao_cloud_gaming_1,minzhhao_cloud_gaming}, and virtual reality \cite{minzhao_vr,vr_1,vr_2,fahmy_robust_360_infocom21,fahmy_core_360_icnp19,fahmy_run_networked_vr}, has been a popular topic in the Internet measurement community. Prior works have developed machine learning systems to measure QoE metrics from network traffic of specific streaming services \cite{video_streaming_3,cloud_gaming_2,cloud_gaming_1,cloud_gaming_3,vr_1,vr_2,minzhhao_cloud_gaming}, or to classify the contexts of multimedia streaming sessions such as platforms \cite{minzhao_vr}, user setups \cite{yifan_video_streaming}, and user activity stages \cite{minzhhao_cloud_gaming}, each of which can exhibit different network demands for a satisfactory user experience.
In addition to the above discussed papers that developed specialized inference mechanisms driven by precise network traffic characteristics of a certain application, there is a large body of prior work on application classification with application-independent features extracted from encrypted network traffic \cite{flow_pic,finamore_replication,fauvel_lightweight_cnn,rosetta,ddos2vec,fastFlow}. 
For example, \textit{FlowPic} \cite{flow_pic} and its replication \cite{finamore_replication} use image-based representation of packet sizes over time for flows; \textit{Rosetta} \cite{rosetta} extracts features in packet length sequences of TCP flows that performs better in classification of TLS flows; and \textit{DDoS2Vec} \cite{ddos2vec} works on flow-level volumetric attributes to classify network flows in DDoS attacks. For flow classification at scale, Fauvel \textit{et al.} \cite{fauvel_lightweight_cnn} developed lightweight convolutional neural networks; and \textit{FastFlow} \cite{fastFlow} uses LSTM-based method to determine the minimal number of packets needed to classify each flow at runtime.
While these works in application classification offer network operators a broad view of traffic composition, our work develops a specialized inference method on video conferencing, to provide precise insights into media streaming quality that is not directly measurable using the generic methods.

\section{Characterizing Network Traffic Across Video Conferencing Contexts}
\label{sec:traffic_characteristics}

In this section, we empirically characterize network traffic of video conferencing sessions by analyzing our ground-truth traffic traces collected from our lab setup (\S\ref{subsec:labDataset}) with wide variations in streaming contexts, including platforms (\S\ref{stun_characterization}), media streaming channels (\S\ref{sec:media_channels_chars}) and media quality levels (\S\ref{sec:qoe_char}). We highlight the unique packet statistical profiles in terms of arrival times and sizes across the labels in each context category.

\subsection{Preliminary and Dataset}\label{subsec:labDataset}
We first provide preliminaries on conferencing sessions that motivate the streaming contexts we have considered in our data collection.

\begin{figure}[t!]
\centering
\begin{minipage}[t]{0.495\textwidth}
    \centering
    \raisebox{-\height}{\includegraphics[width=\linewidth]{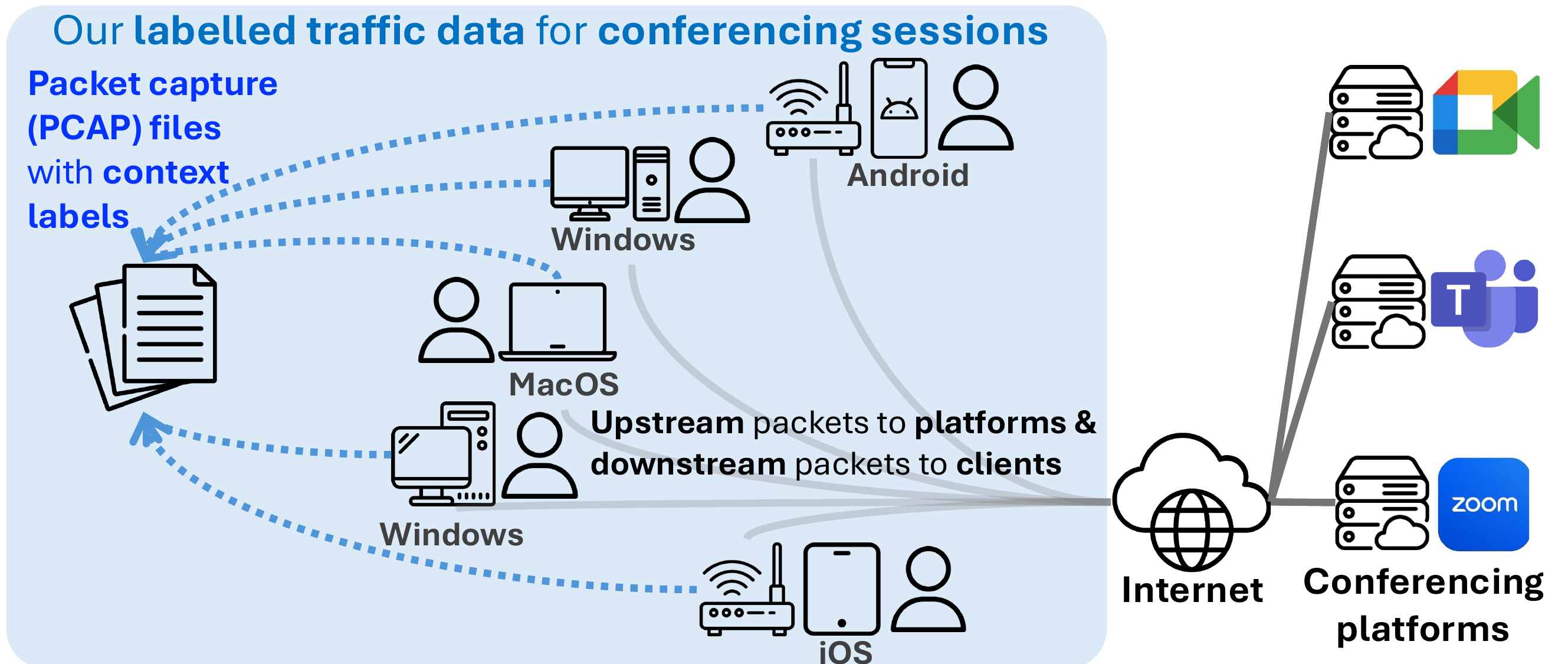}}
    \vspace{-1mm}
    \captionof{figure}{Traffic collection for video conferencing sessions involving two to five participants across three platforms, each with different number of active media streaming channels and levels of video/audio quality.}
    \label{fig:labSetup}
\end{minipage}%
\hfill
\begin{minipage}[t]{0.48\textwidth}
    \centering
    \raisebox{-\height}{%
    \resizebox{\linewidth}{!}{%
    \begin{tabular}{cccccc}
    \toprule
     & \textbf{\#attendee} & \textbf{\#audio} & \textbf{\#video} & \textbf{\color{gray}QoE metrics: Res|FPS|ACR} & \textbf{\#hrs} \\
    \midrule
    \multirow{4}{*}{\textbf{Meet}}
     & \textbf{2} & 0 -- 2 & 0 -- 2 & 240-1080p | 4-31fps | 0.14-2.09 & 2.15 \\
     & \textbf{3} & 0 -- 3 & 0 -- 3 & 240-1080p | 1-31fps | 0.15-6.95 & 4.4 \\
     & \textbf{4} & 0 -- 3 & 0 -- 4 & 240-1080p | 2-31fps | 0.14-3.17 & 6.75 \\
     & \textbf{5} & 0 -- 3 & 0 -- 4 & 240-1080p | 1-31fps | 0.14-5.27 & 5.35 \\
    \midrule
    \multirow{4}{*}{\textbf{Teams}}
     & \textbf{2} & 0 -- \textbf{1} & 0 -- 2 & 240-1080p | 1-31fps | 0.14-2.48 & 3.01 \\
     & \textbf{3} & 0 -- \textbf{1} & 0 -- 3 & 240-1080p | 1-31fps | 0.14-1.71 & 6.30 \\
     & \textbf{4} & 0 -- \textbf{1} & 0 -- 4 & 240-1080p | 1-31fps | 0.14-4.03 & 5.40 \\
     & \textbf{5} & 0 -- \textbf{1} & 0 -- 5 & 240-1080p | 1-31fps | 0.14-2.32 & 5.00 \\
    \midrule
    \multirow{4}{*}{\textbf{Zoom}}
     & \textbf{2} & 0 -- 2 & 0 -- 2 & 240-1080p | 1-31fps | 0.16-2.06 & 1.96 \\
     & \textbf{3} & 0 -- 3 & 0 -- 3 & 240-1080p | 1-31fps | 0.14-2.15 & 4.00 \\
     & \textbf{4} & 0 -- 4 & 0 -- 4 & 240-1080p | 1-31fps | 0.14-5.36 & 6.02 \\
     & \textbf{5} & 0 -- 5 & 0 -- \textbf{4} & 240-1080p | 1-31fps | 0.14-3.62 & 11.98 \\
    \bottomrule
    \end{tabular}%
    }%
    }
    \vspace{.75mm}
    \captionof{table}{Our ground-truth traffic dataset of conferencing sessions on Meet, Teams, and Zoom with up to five participants and various streaming contexts.} 
    \label{tab:dataset}
\end{minipage}

\vspace{-5mm} 
\end{figure}

\textbf{Conferencing sessions:} Video conferencing sessions operate in three sequential phases, namely connection setup, media channel establishment, and media streaming.
In the connection setup phase, client metadata and user information, such as account details, access privileges, and logs, are exchanged with administrative servers via TCP- or QUIC-based TLS flows. The flows in this phase are not directly relevant to media streaming quality and are therefore not further studied in this paper.
Once a session is connected, several \textbf{media channels} multiplexed in one real-time streaming flow are established for video and audio, depending on the activity status of each participant and platform specifications. Notably, media streaming flows are always initiated with STUN packets to facilitate channel establishments for clients. 
With established media channels, bidirectional video and audio are streamed either directly between participants (which has become very rare, especially in professional settings) or through proxy servers such as selective forwarding units, multipoint control units and TURN servers. In a session, the media channel establishment phase can be preemptively restarted if the status of participants changes, such as existing participants dropping off, new participants joining, or participants turning their video or audio off.

\textbf{Session contexts:} Apart from the generic factors of our collected conferencing sessions, such as device/software setup and time of day/day of week that are provided in Appendix~\ref{appendix:datasetAvailability}, the network traffic behaviors of each video conferencing session are determined by three types of contexts, all of which are needed for accurately measuring the media streaming quality received by meeting attendees.
First, the hosting platform, which implements its own specifications for media streaming, determines the use of streaming protocols and channel multiplexing strategies. 
Second, the number of active media channels for video and audio streams, which depends on the number and status of meeting attendees, impacts the packet volumetric patterns. Third, the media streaming quality of each active video and audio channel can vary due to constraints such as network conditions.

\textbf{Labeled traffic data collection:} To obtain a systematic understanding of the traffic characteristics of video conferencing sessions under the different streaming contexts discussed above, we collect a ground-truth network traffic dataset with time-series labels covering variations of these context factors, including platforms, the number of participants, the status of each participant, including their video and audio modes, and the video and audio quality of each channel multiplexed within a single streaming flow as received by an attendee.

As shown in Fig.~\ref{fig:labSetup}, in our data collection, up to five volunteers participated in the collection of traffic trace files (PCAP) for a total of 56 video conferencing sessions spanning over 60 hours. Each participant followed an independent predefined script with timed instructions to change their video and audio status, join or leave meetings, or impose constraints on their network bandwidth to control video and audio streaming quality, thereby providing comprehensive coverage of context labels. The number of hours collected for each combination of streaming contexts is provided in Table~\ref{tab:dataset}.
Noting that Zoom uses fully encrypted RTP packets, following the common practice suggested by prior work \cite{passive_measurement_of_zoom}, we build a custom web client using Zoom's SDK to access the ground-truth headers before encryption. More specifications on our setup are provided in Appendix~\ref{appendix:datasetAvailability}.

To the best of our knowledge, existing video conferencing traffic datasets lack context labels in at least one of the following essential aspects to develop a comprehensive understanding of traffic characteristics relevant to media quality inference: (i) multi-participant sessions with dynamically varying numbers of active audio and video channels, (ii) dynamic user activity status changes during meetings (join/leave, audio/video toggles), and (iii) fine-grained media quality labels per streaming channel. Prior measurement studies typically consider sessions with only two participants and do not have packet captures with fine-grained context labels. For example, MacMillan \emph{et al.} studied Zoom, Meet, and Teams but did not cover streaming quality of individual media channels \cite{measurement_network_conditions}; Chang \emph{et al.} analyzed over 700 sessions with varying number of participants without the labeled contexts as mentioned above \cite{a_tale_of_three}; and a recent study for Zoom \cite{passive_measurement_of_zoom} did not have fine-grained context labels. Similarly, the datasets used by another recent work \cite{no_app_layer,fahmy_congestion_control_vc} are restricted to two-participant meetings.
Therefore, as stated in Appendix~\ref{appendix:datasetAvailability}, we make our traffic dataset with fine-grained context labels publicly available to support future research.

\begin{figure}[t!]
    \includegraphics[width=\columnwidth]{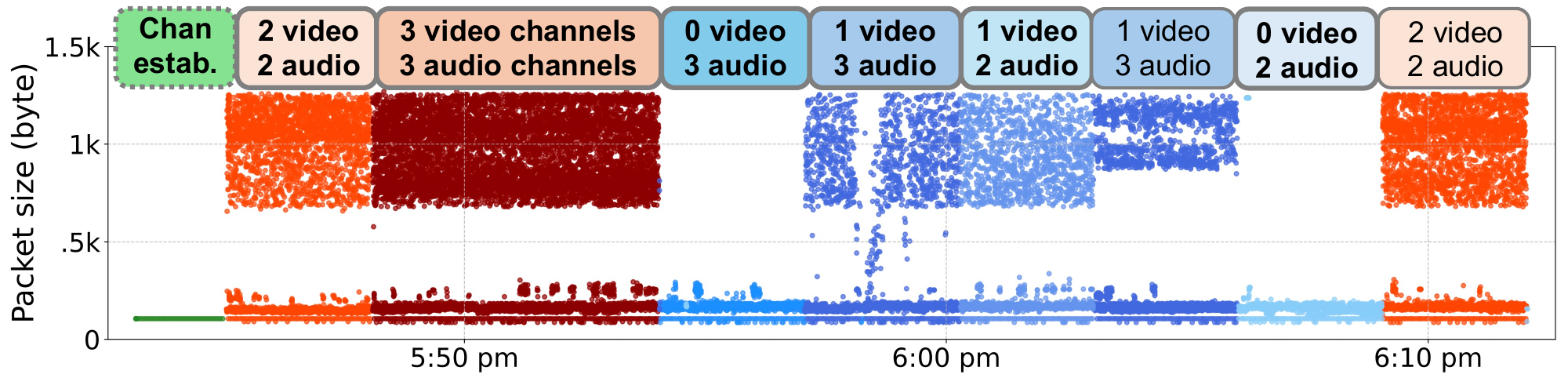}
    \vspace{-5mm}
    \caption{A time-series plot showing downstream packets in the streaming flow of a Google Meet session, color-coded by session status including media channel establishment and numbers of active media channels.}
    \label{fig:google_sample_session}
   \vspace{-5mm}
\end{figure}

\textbf{Overview of packet characteristics in a representative session:}
We show a time-series scatter plot (Fig.~\ref{fig:google_sample_session}) of downstream media packets that determine the perceived media quality by a meeting attendee, plotted by their sizes, in the streaming flow of a representative conferencing session on the Google Meet platform. Each packet is represented as a unique dot and color-coded by session status, \ie media channel establishment or the number of concurrently active audio and video channels during media streaming, with each channel identified by the identifiers (\ie SSRC) in the unencrypted RTP headers. Notably, each video or audio channel in a streaming flow is assigned a unique Synchronization Source (SSRC) ID in its application-layer (RTP) header, which serves as our ground-truth basis. It is visually evident that the packet clusters, indexed by their sizes and arrival times and shown in distinct colors, exhibit distinguishable patterns.

In the rest of this section, we will systematically present detailed differences in the distributions of packet sizes and arrival times of media streaming flows across platforms, delivering different numbers of concurrently active video and audio channels, each with varying media quality levels.

\subsection{Initial Packets for Media Channel Establishment Across Platforms}
\label{stun_characterization}

Visually shown as the ``media channel establishment'' phase in Fig.~\ref{fig:google_sample_session}, the media streaming flow of this conferencing session starts with a series of STUN packets exchanged between the client and the proxy server to establish media channels. From our ground-truth dataset collected with various numbers of attendees, Google Meet uses a single flow for audio and video channels to deliver media from all other attendees, while Microsoft Teams and Zoom mostly prefer to use separate streaming flows for the two media types, respectively.

\begin{wrapfigure}{l}{0.39\textwidth}
    \vspace{-4mm}
    \includegraphics[width=\linewidth]{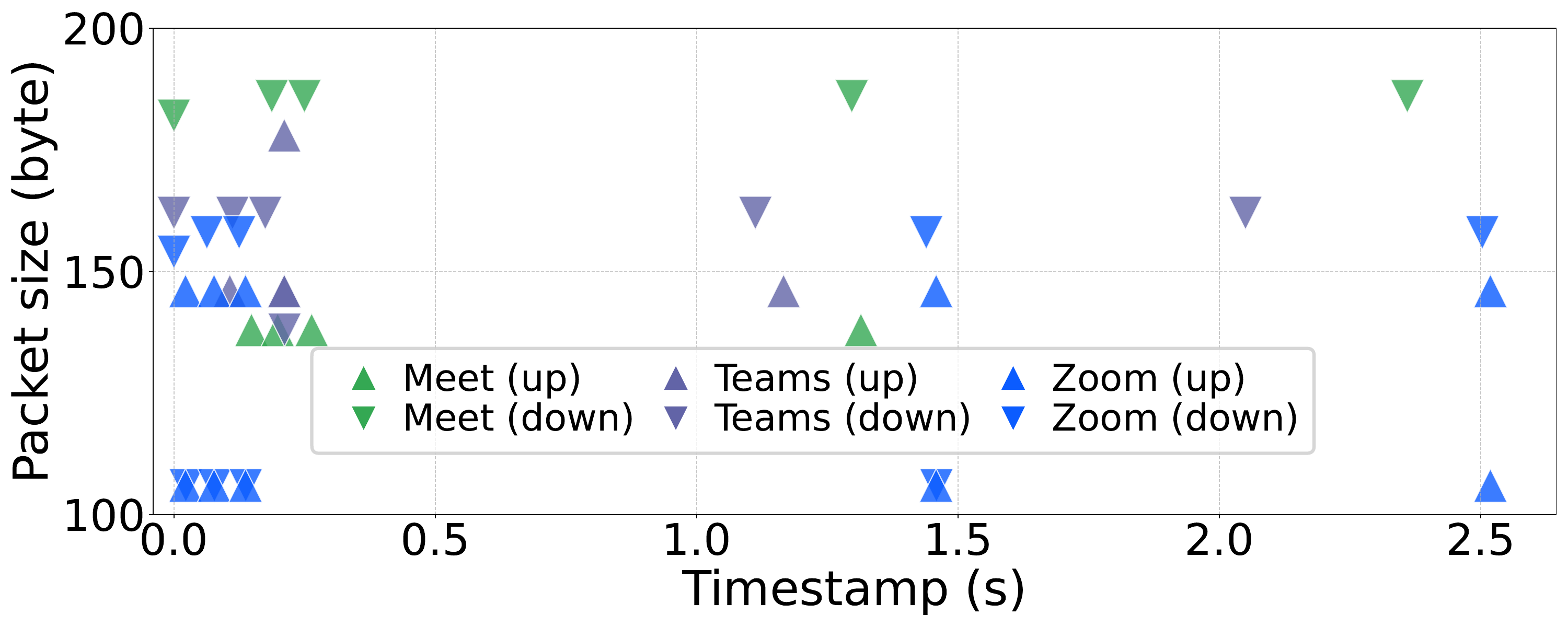}
    \vspace{-8mm}
    \caption{Example packet sizes and arrival times of channel establishment (STUN) packets in the streaming flows of one Teams, Meet, and Zoom sessions before actual media streaming starts.}
    \label{fig:stun_comparision}
    \vspace{-4mm}
\end{wrapfigure}
After diving into the packet statistics of each media streaming flow, we found that the packet sizes of initial STUN packets exhibit unique statistical patterns across conferencing platforms. 
This is because each platform tends to include a specific set of STUN attributes with unique byte sizes. For example, Google Meet sessions consistently include a ``USERNAME'' attribute of 33 bytes, while Teams use a collection of specialized Microsoft (MS) attributes such as ``MS-Version'', ``MS-Alternative Host Name'' and ``MS-App ID''. 
According to the standard protocol structure \cite{rfc5389}, a STUN packet consists of a fixed 20-byte header followed by a sequence of STUN attributes (\ie $TLV$ fields such as $USERNAME$, $PRIORITY$ and $FINGERPRINT$), depending on the technical implementation of the streaming platform. Consequently, the unique selection and ordering of STUN attributes inevitably lead to distinctive statistical profiles in packet sizes and arrival times compared with those of other conferencing platforms and applications.
As a visual comparison, we provide one example for each of the three platforms in Fig.~\ref{fig:stun_comparision}. STUN packets sent to or received from the client during the first few seconds of media channel establishment are annotated as upward or downward triangles, respectively. It can be observed that the packet size and arrival time statistics differ significantly across platforms.

\begin{figure*}[t!] 
    \hspace{-1mm}
    \begin{subfigure}{0.248\textwidth}
        \includegraphics[width=\linewidth]{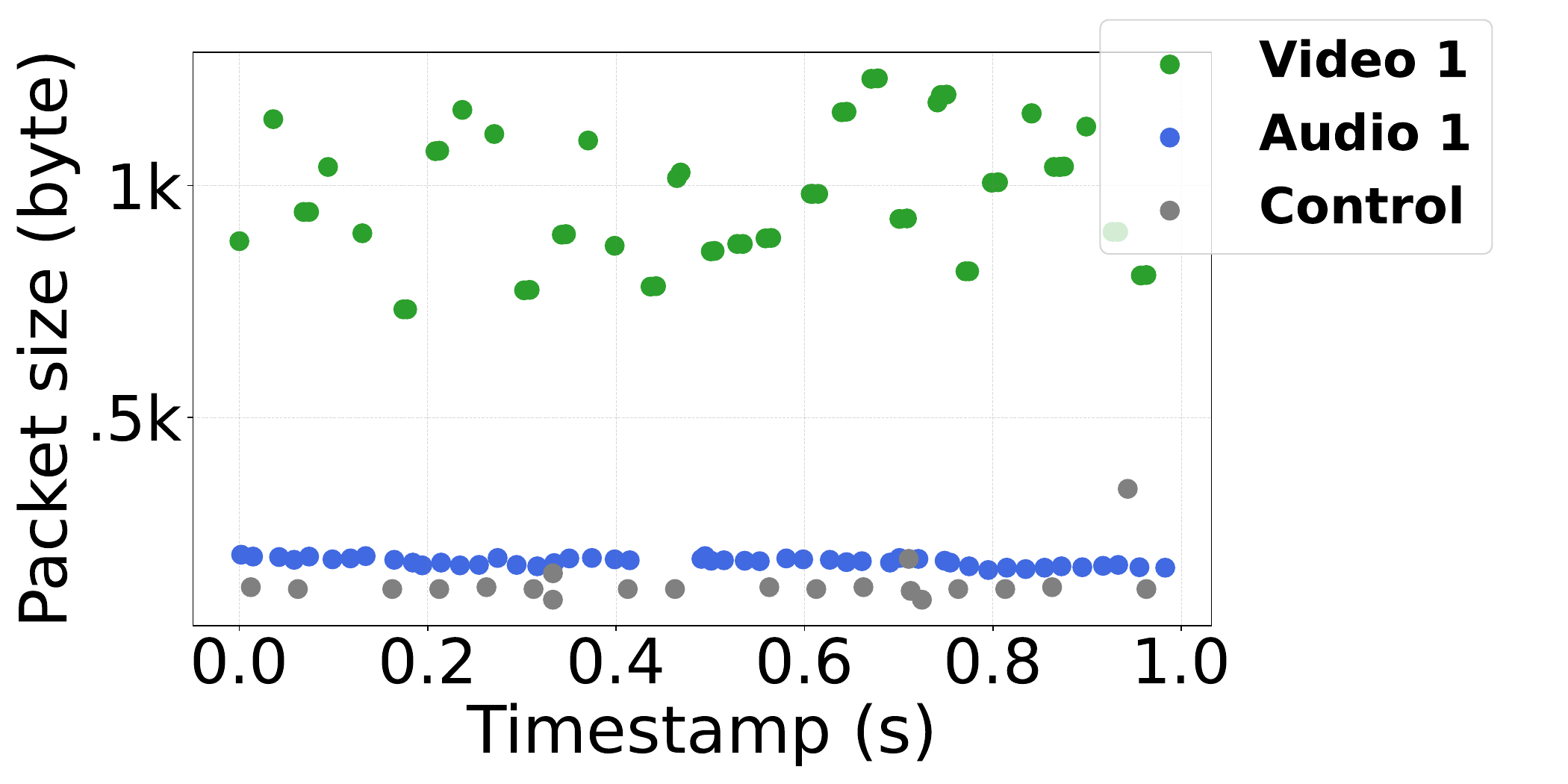}
        \caption{1 audio \& 1 video.}
        \label{fig:example_audio_1_video_1.pdf.pdf}
    \end{subfigure}
    \hspace{-2mm}
    \begin{subfigure}[b]{0.248\textwidth}
        \includegraphics[width=\linewidth]{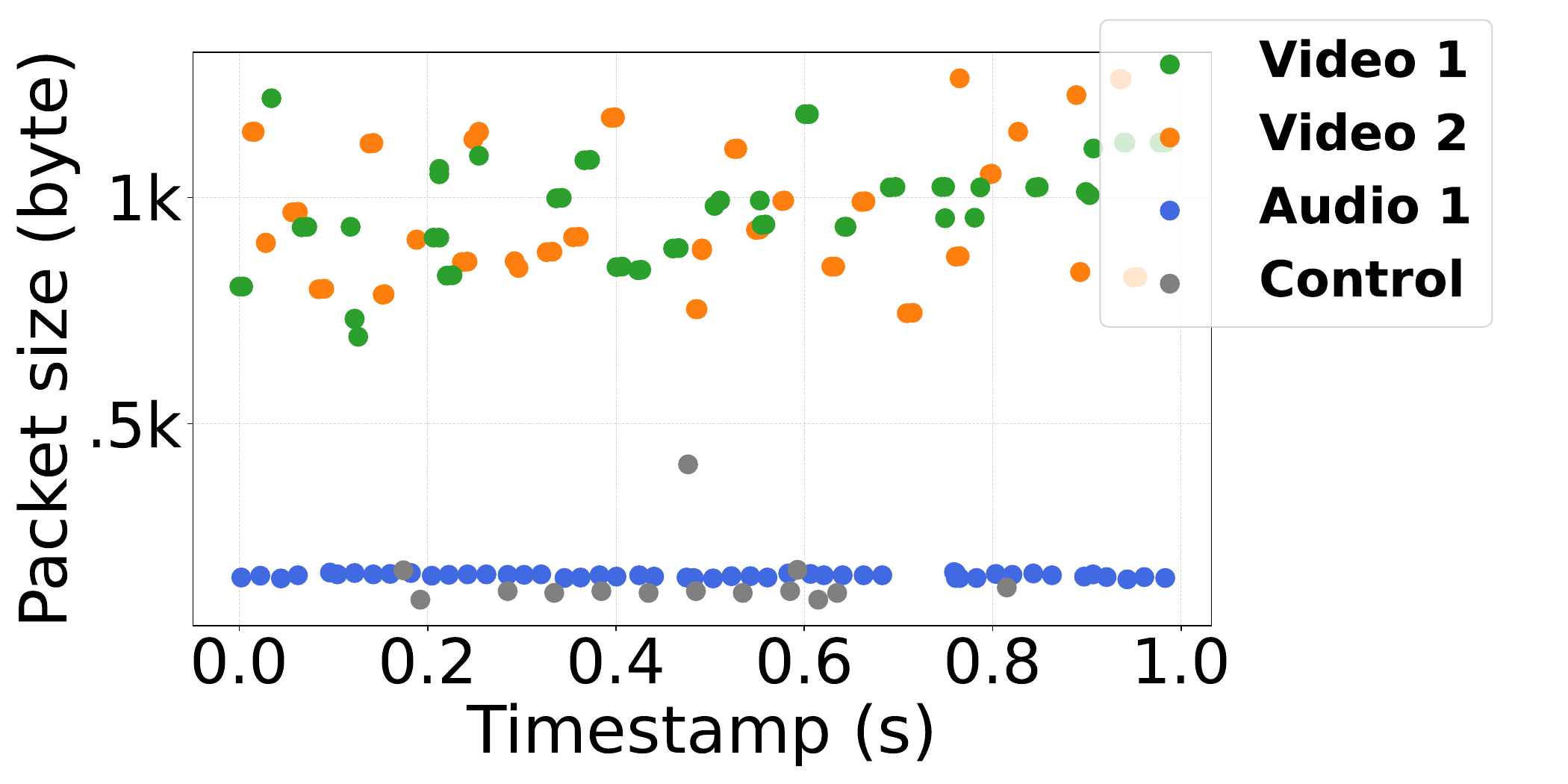}
        \caption{1 audio \& 2 video.}
        \label{fig:example_audio_1_video_2.pdf.pdf}
    \end{subfigure}
    \hspace{-2mm}
    \begin{subfigure}[b]{0.248\textwidth}
        \includegraphics[width=\linewidth]{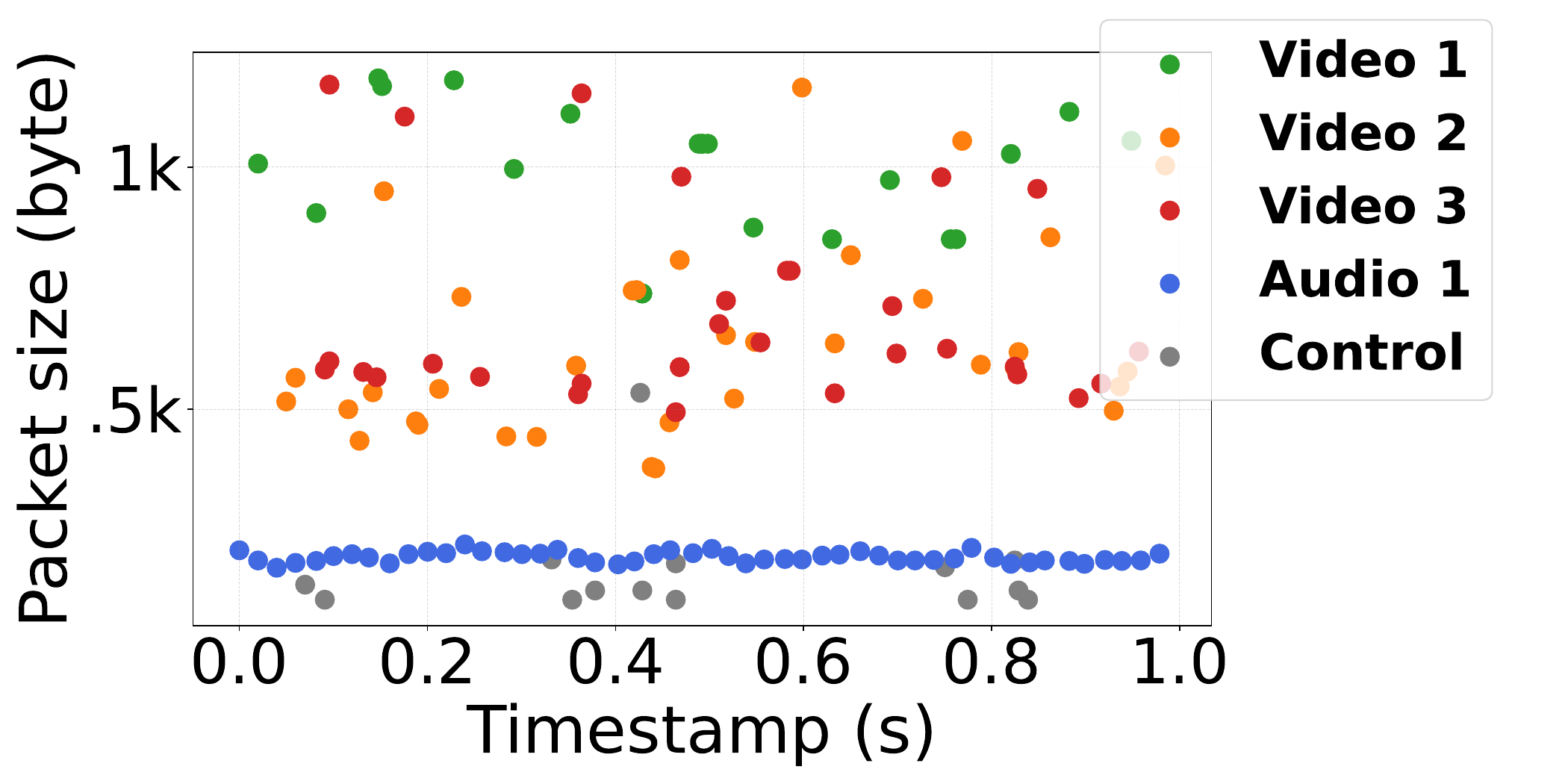}
        \caption{1 audio \& 3 video.}
        \label{fig:example_audio_1_video_3.pdf.pdf}
    \end{subfigure}
    \hspace{-2mm}
    \begin{subfigure}[b]{0.248\textwidth}
        \includegraphics[width=\linewidth]{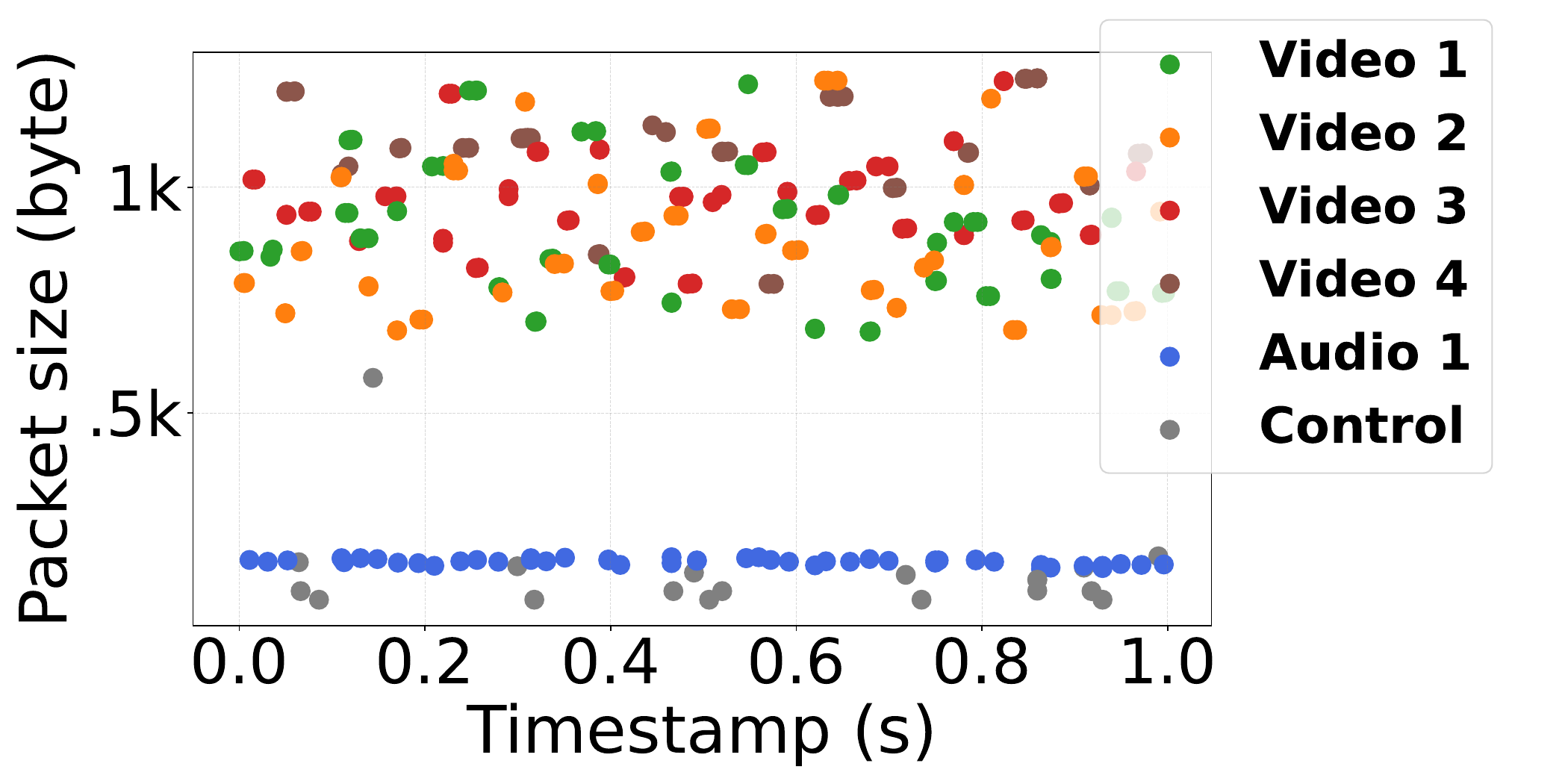}
        \caption{1 audio \& 4 video.}
        \label{fig:example_audio_1_video_4.pdf.pdf}
    \end{subfigure}
    
    \hspace{-1mm}
    \begin{subfigure}[b]{0.248\textwidth}
        \includegraphics[width=\linewidth]{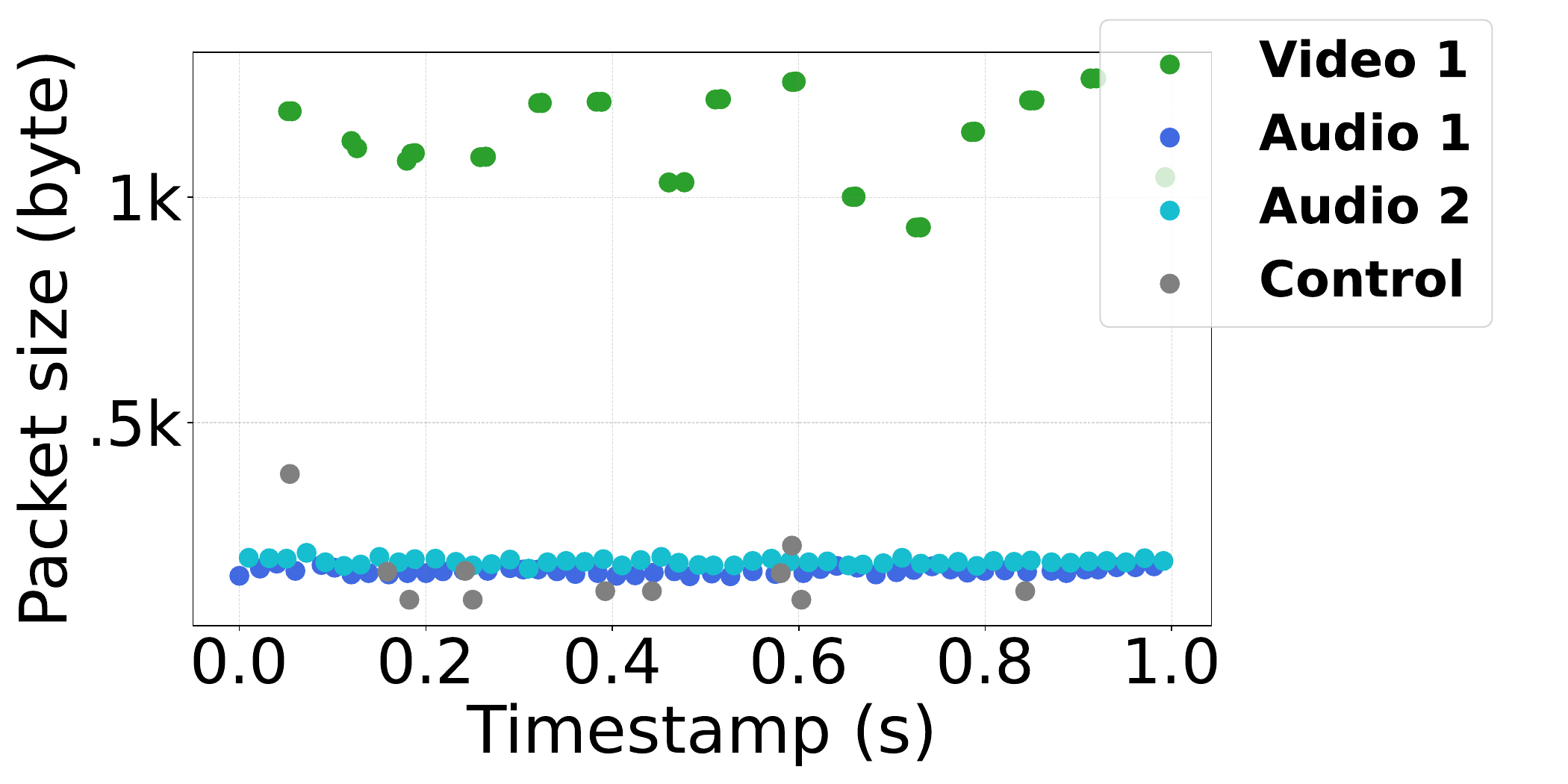}
        \caption{2 audio \& 1 video.}
        \label{fig:example_audio_2_video_1`.pdf.pdf}
    \end{subfigure}
    \hspace{-2mm}
    \begin{subfigure}[b]{0.248\textwidth}
        \includegraphics[width=\linewidth]{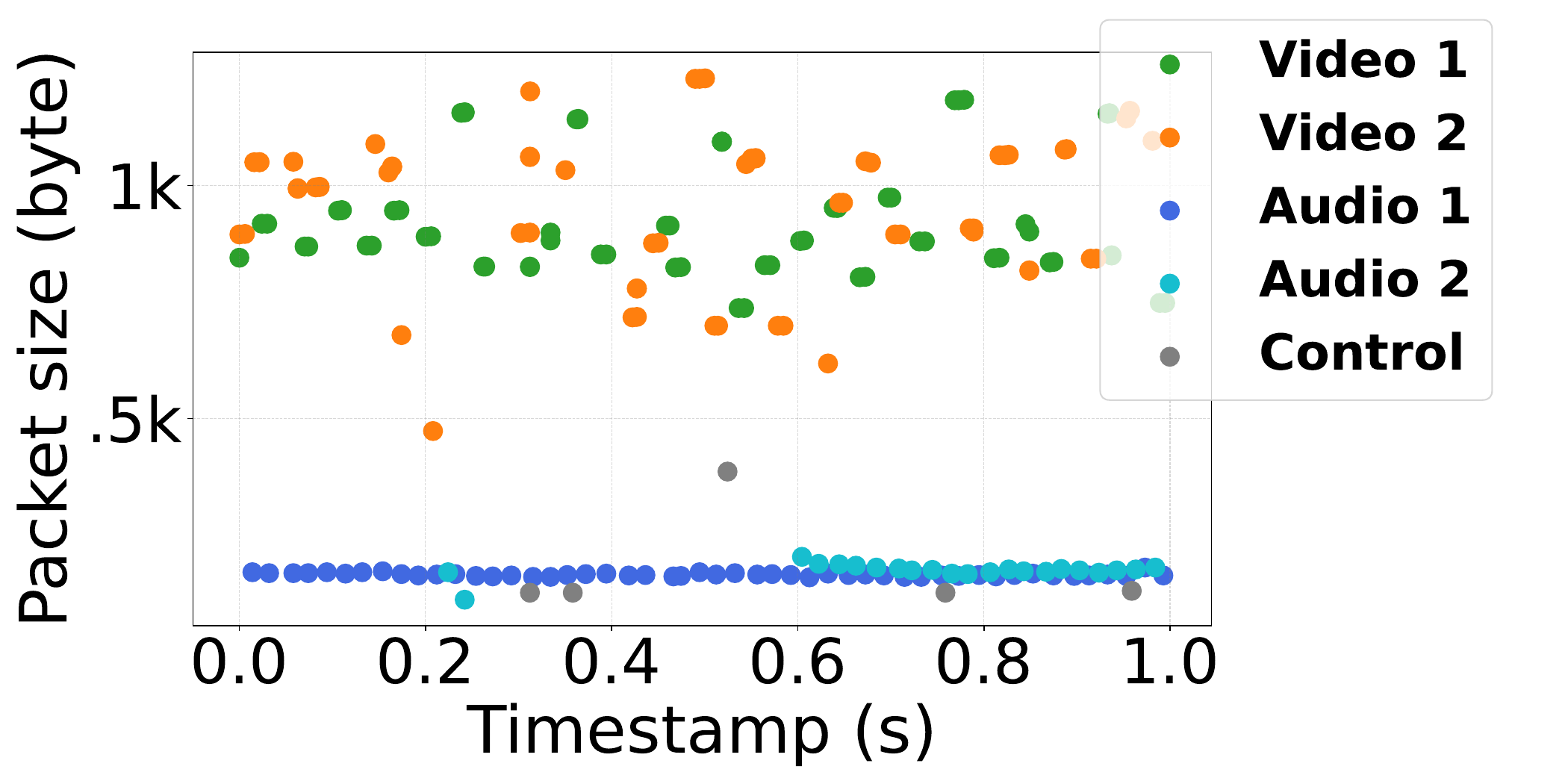}
        \caption{2 audio \& 2 video.}
        \label{fig:example_audio_2_video_2.pdf.pdf}
    \end{subfigure}
    \hspace{-2mm}
    \begin{subfigure}[b]{0.248\textwidth}
        \includegraphics[width=\linewidth]{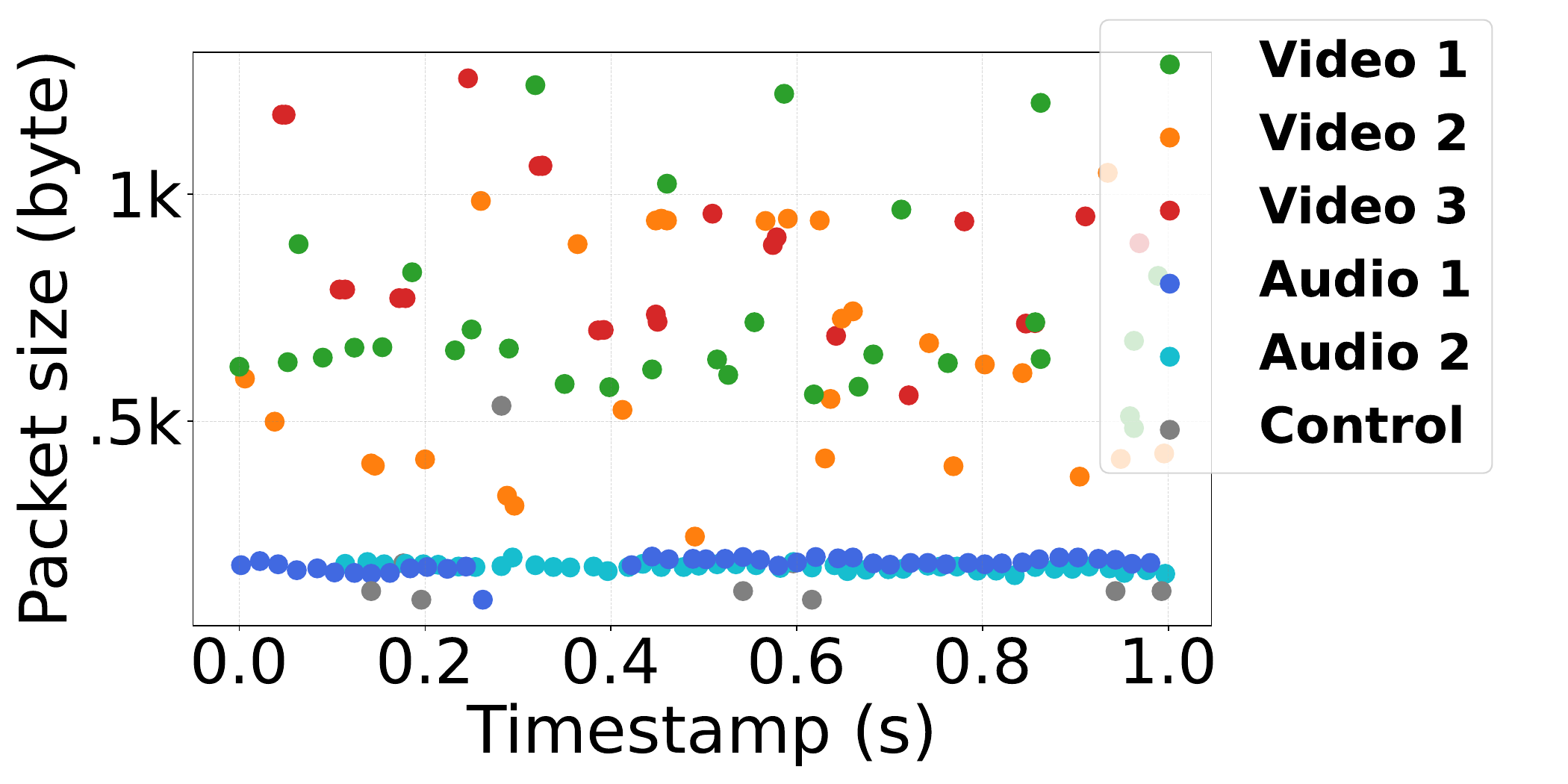}
        \caption{2 audio \& 3 video.}
        \label{fig:example_audio_2_video_3.pdf.pdf}
    \end{subfigure}
    \hspace{-2mm}
    \begin{subfigure}[b]{0.248\textwidth}
        \includegraphics[width=\linewidth]{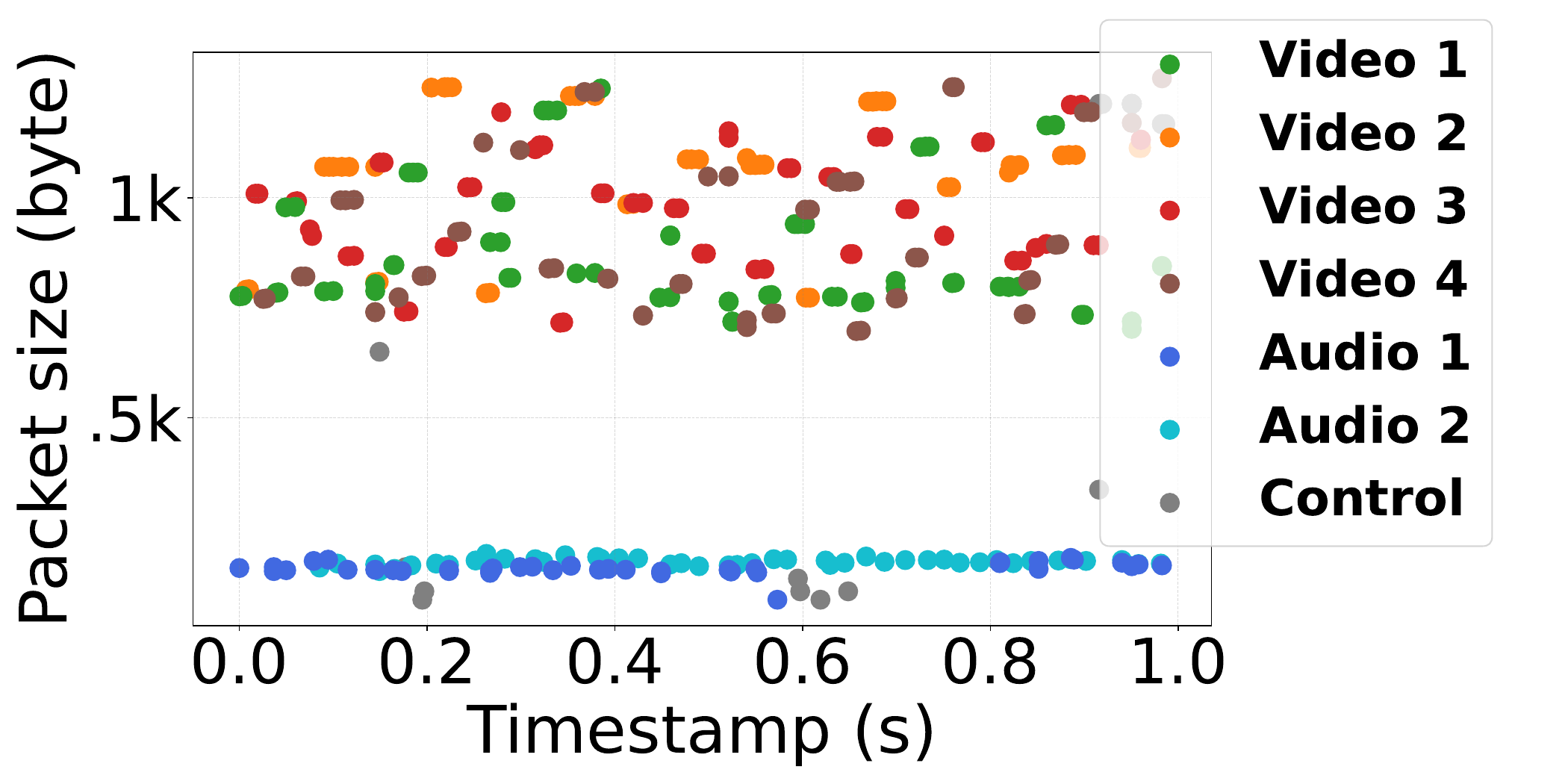}
        \caption{2 audio \& 4 video.}
        \label{fig:example_audio_2_video_4.pdf.pdf}
    \end{subfigure}
    
    \hspace{-1mm}
    \begin{subfigure}[b]{0.248\textwidth}
        \includegraphics[width=\linewidth]{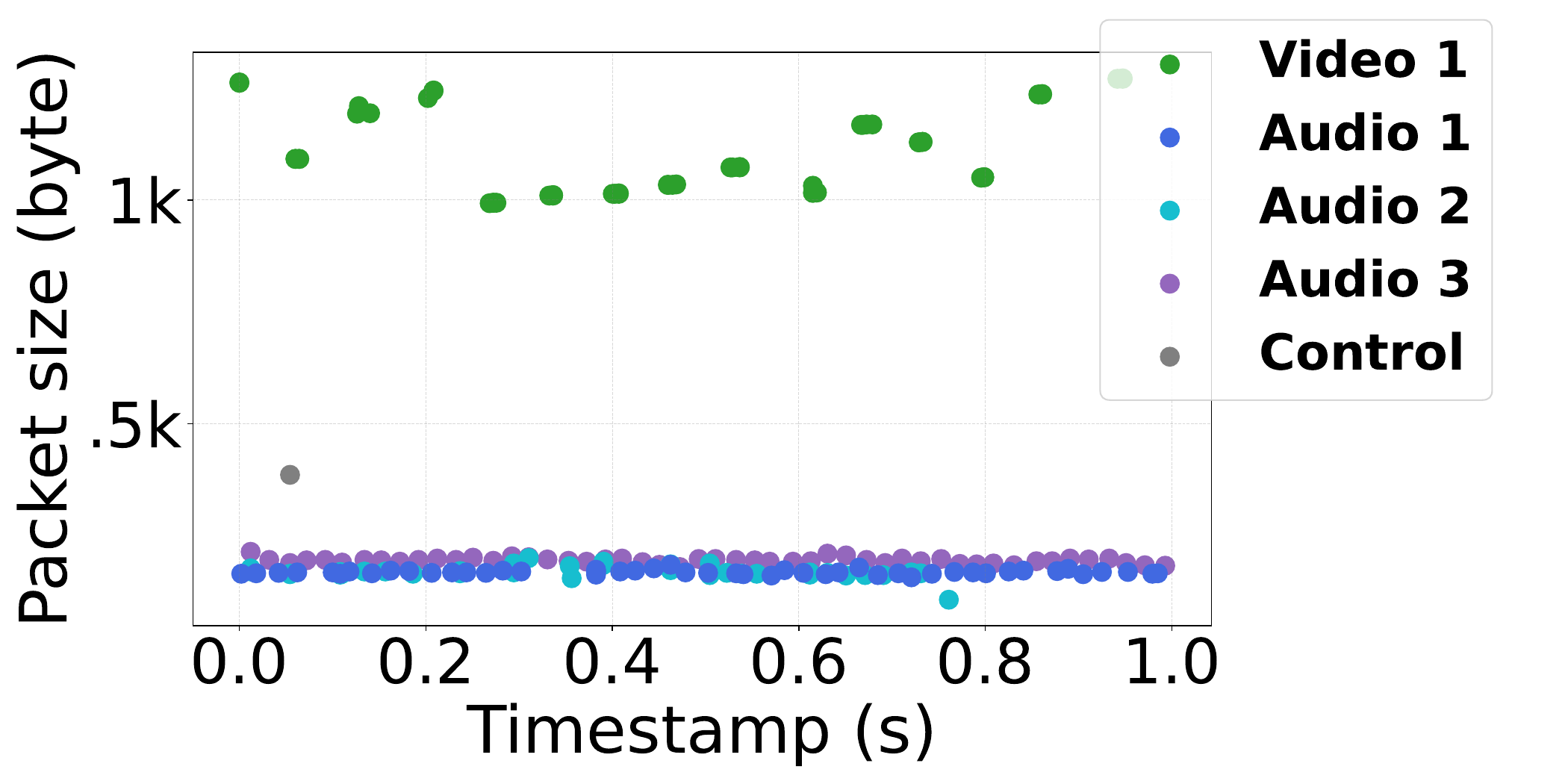}
        \caption{3 audio \& 1 video.}
        \label{fig:example_audio_3_video_1.pdf.pdf}
    \end{subfigure}
    \hspace{-2mm}
    \begin{subfigure}[b]{0.248\textwidth}
        \includegraphics[width=\linewidth]{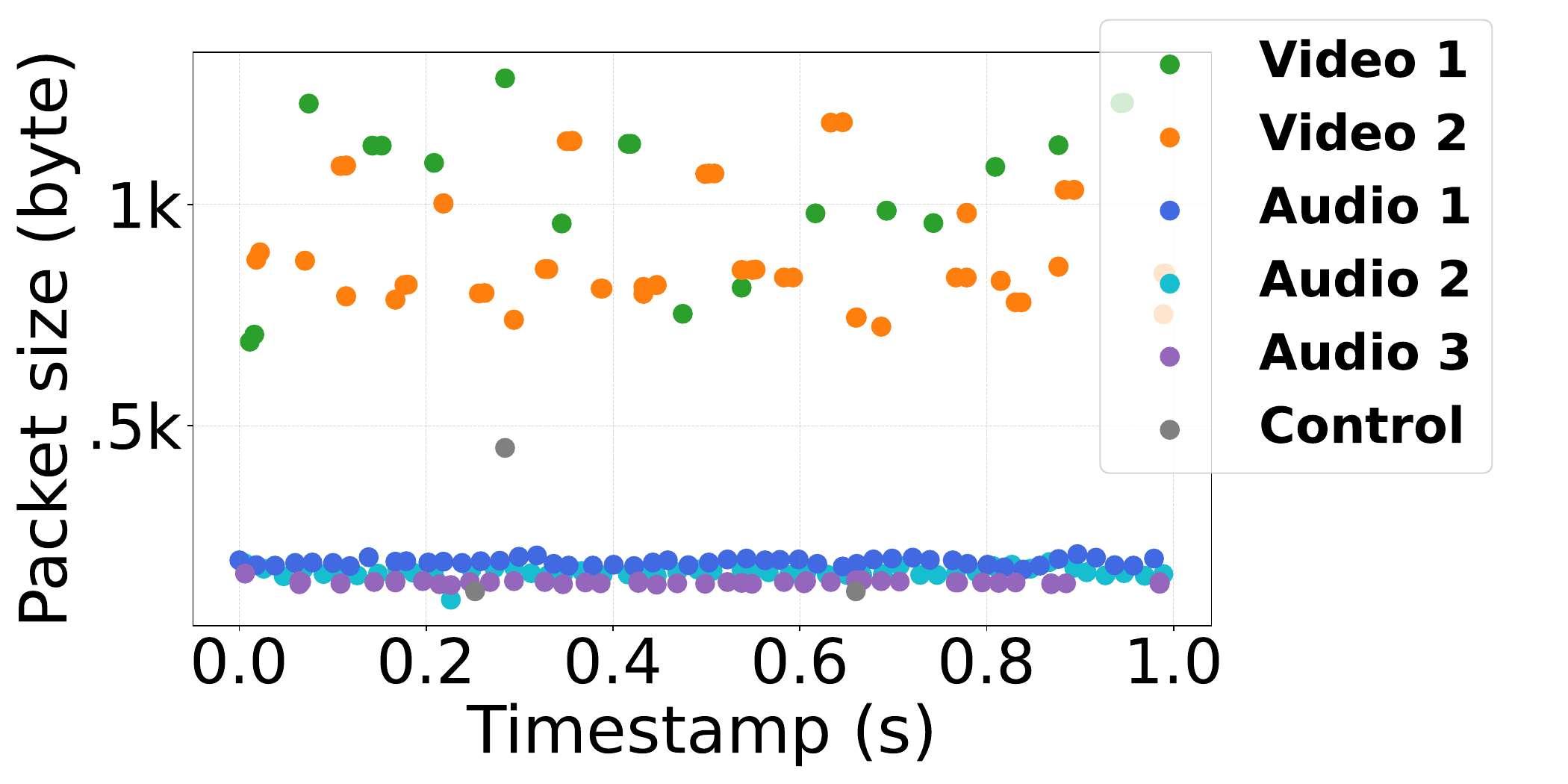}
        \caption{3 audio \& 2 video.}
        \label{fig:example_audio_3_video_2.pdf.pdf}
    \end{subfigure}
    \hspace{-2mm}
    \begin{subfigure}[b]{0.248\textwidth}
        \includegraphics[width=\linewidth]{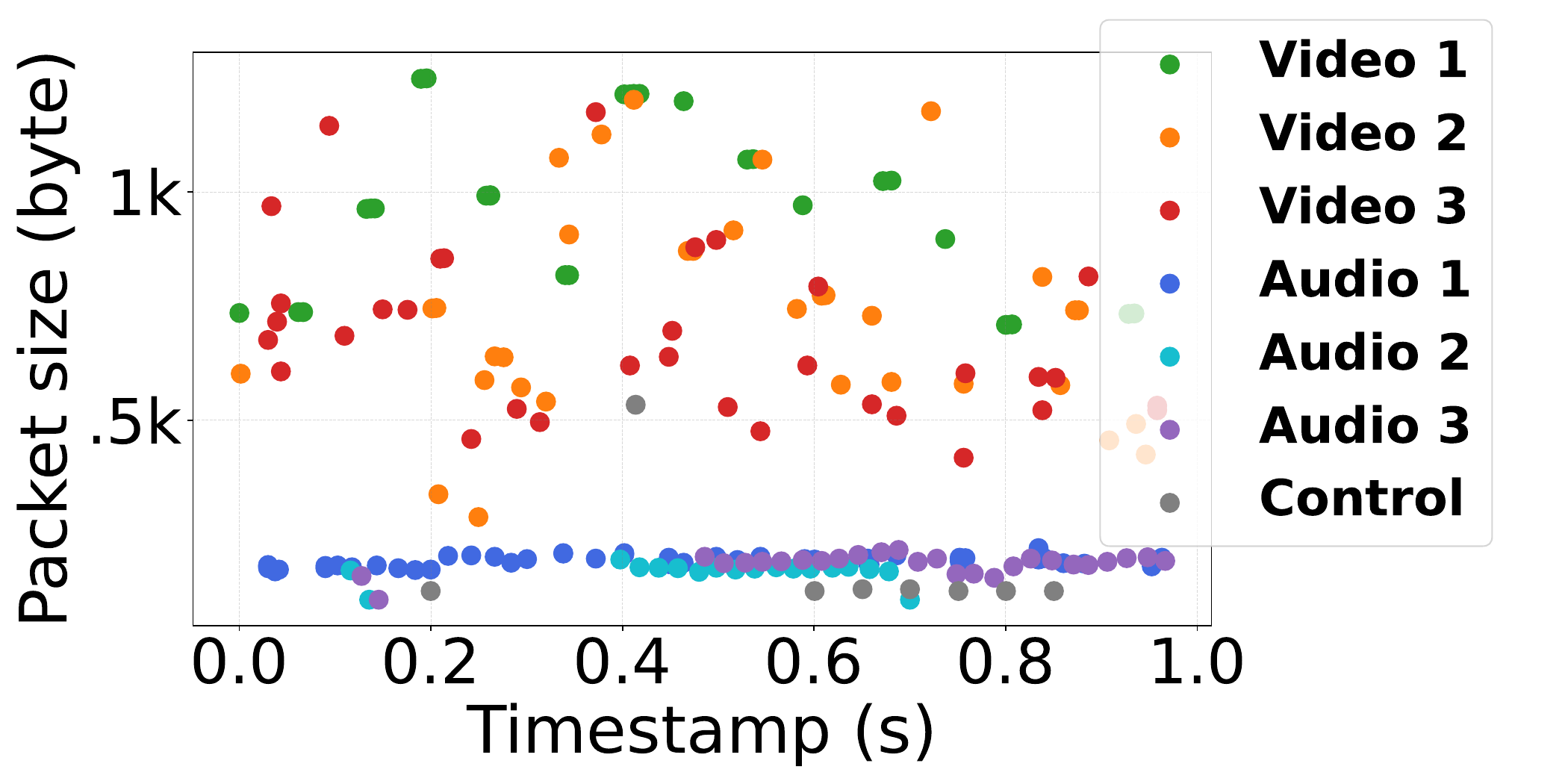}
        \caption{3 audio \& 3 video.}
        \label{fig:example_audio_3_video_3.pdf.pdf}
    \end{subfigure}
    \hspace{-2mm}
    \begin{subfigure}[b]{0.248\textwidth}
        \includegraphics[width=\linewidth]{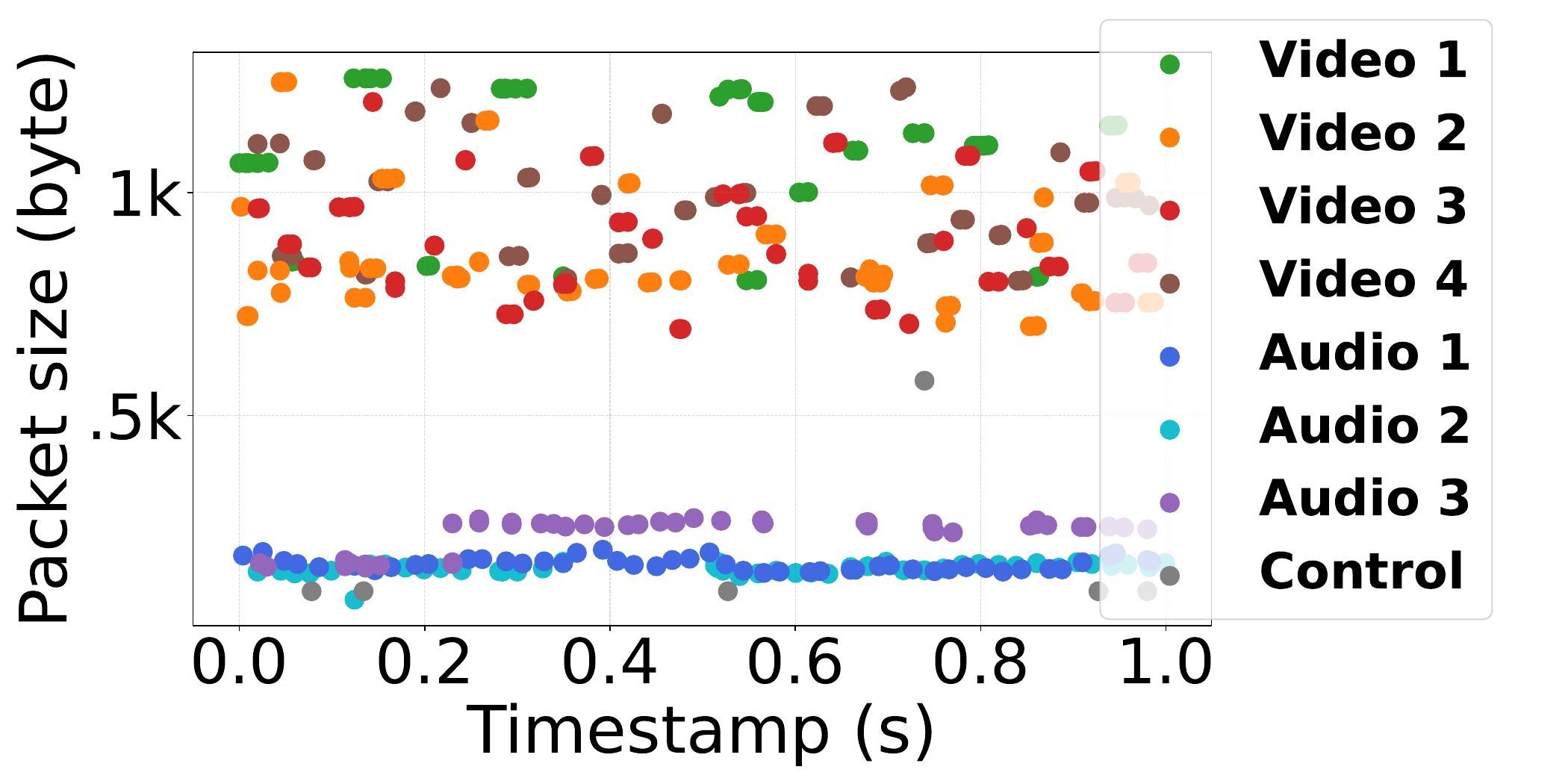}
        \caption{3 audio \& 4 video.}
        \label{fig:example_audio_3_video_4.pdf.pdf}
    \end{subfigure}
    \vspace{-3mm}
    \caption{Downstream packets of streaming flows, one for each Google Meet sessions in a representative one-second interval. The streaming flows (one in each figure) have different numbers of audio channels and video channels at various streaming quality levels. The packets are color-coded by their respective audio, video, or streaming control channels identified by SSRC (synchronization source) ID in the RTP headers.}
    \label{fig:one_second_media_plots}
    \vspace{-4mm}
\end{figure*}

\subsection{Media Streaming Packet Characteristics under Different Channel Status}
\label{sec:media_channels_chars}

After identifying the consistent statistical patterns in the initial STUN packets used for media channel establishment within each conferencing platform (\eg Meet, Zoom and Teams), we further observed distinguishable patterns in the packet sizes and arrival times of subsequent packets (\ie after the channel establishment phase in Fig.~\ref{fig:google_sample_session}) for different numbers and combinations of video and/or audio channels in the streaming flow of a session on a given conferencing platform.

In Fig.~\ref{fig:one_second_media_plots}, we show downstream packets of streaming flows over a one-second interval in representative Google Meet sessions, each with a different number of video and audio channels. Packets are color-coded by channel type, including audio, video, or streaming control. Consistent with the findings from the prior works \cite{no_app_layer,cisco_media_detection_video_qoe_encryption}, it is visually evident that packets belonging to audio channels consistently have smaller packet sizes than those of video channels, while being interspersed with the control packets. As our dataset includes sessions with more than two meeting attendees, which are not available in previous studies, we further observe that the \textbf{density} of audio packets often increases approximately linearly with the number of audio channels. This can be seen by comparing Fig.~\ref{fig:example_audio_1_video_1.pdf.pdf} with Fig.~\ref{fig:example_audio_2_video_1`.pdf.pdf} and Fig.~\ref{fig:example_audio_3_video_1.pdf.pdf}. Therefore, the density of small-sized packets in a flow becomes intuitively important for estimating the number of audio channels, which will be leveraged in our methodology (\S\ref{sec:set-prediction}) for channel identification.

By comparing the figures with different numbers of video channels in a streaming flow, \eg Fig.~\ref{fig:example_audio_1_video_1.pdf.pdf}, Fig.~\ref{fig:example_audio_1_video_2.pdf.pdf}, and Fig.~\ref{fig:example_audio_1_video_3.pdf.pdf}, which correspond to one, two, and three video channels streaming at 30 frame rate per second (FPS), we observe a positive correlation between the density of large-sized video packets and the number of video channels. In addition to the number of video channels, the density of video packets is also determined by the streaming frame rate of each channel. This effect can be observed by comparing the video frames delivered per second in Fig.~\ref{fig:example_audio_1_video_1.pdf.pdf} and Fig.~\ref{fig:example_audio_2_video_1`.pdf.pdf}, which correspond to streaming at 30FPS and 15FPS, respectively. 

\begin{figure}[t!]
    \begin{subfigure}[t]{0.48\columnwidth}
        \centering
        \includegraphics[width=\linewidth]{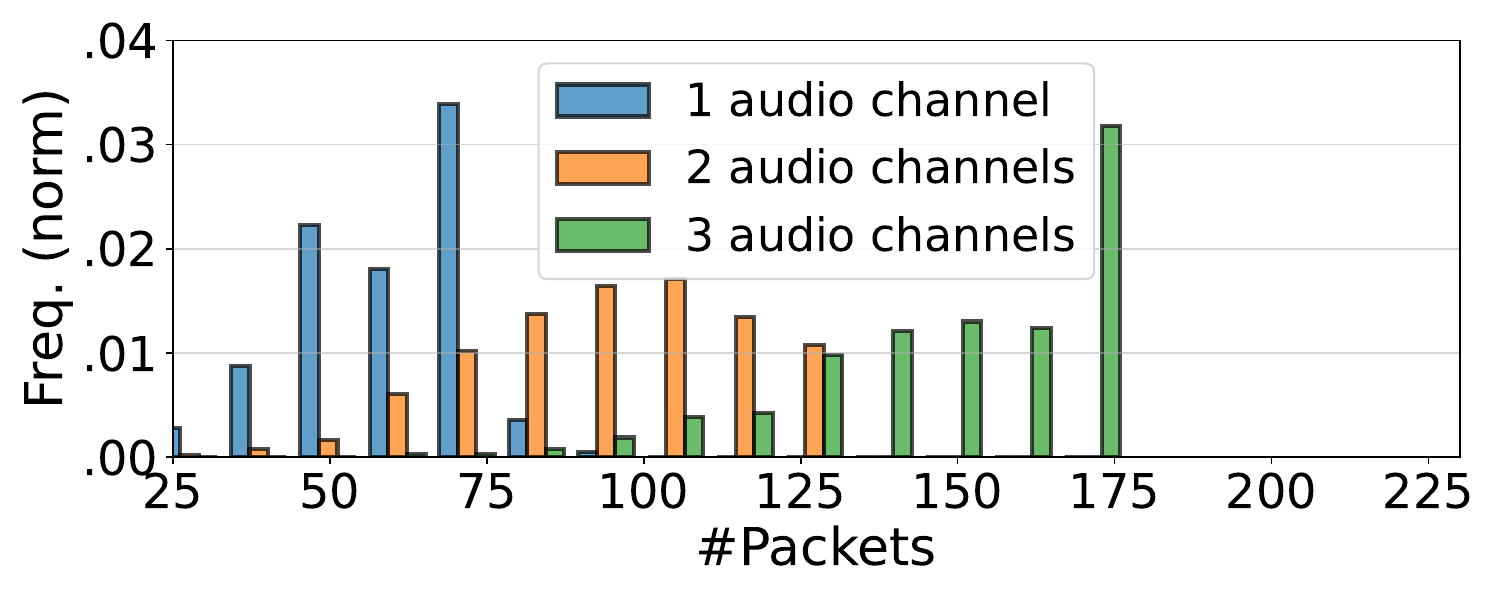}
        \caption{\#audio channels.}
        \label{fig:audio_packet_count_dist}
    \end{subfigure}
    \hspace{3mm}
    \begin{subfigure}[t]{0.48\columnwidth}
        \centering
        \includegraphics[width=\linewidth]{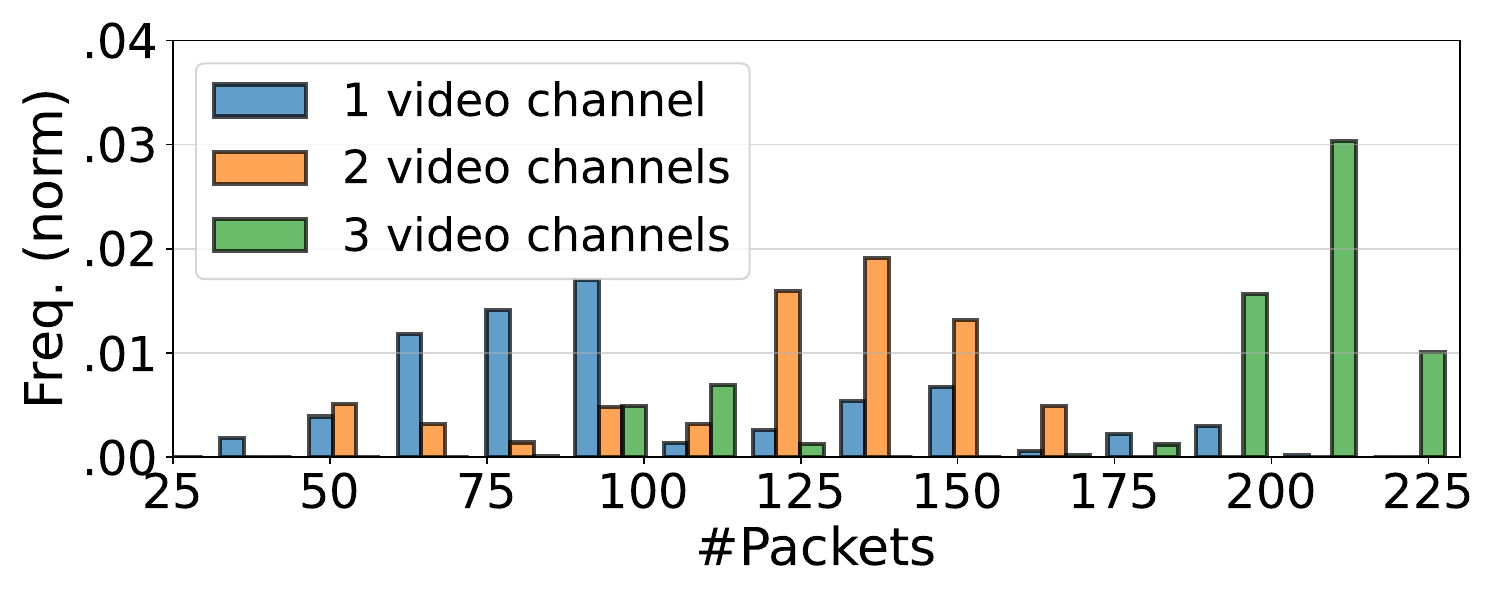}
        \caption{\#video channels in 30FPS.}
        \label{fig:video_packet_count_dist}
    \end{subfigure}
    \vspace{-4mm}
    \caption{Histograms showing the distribution of packet rates in 1-second intervals for numbers of (a) audio and (b) video channels in one streaming flow.}
    \label{fig:audio_video_packet_count_comparison}
    \vspace{-3mm}
\end{figure}

The dual dependence of large-sized packet density on both the number of \textbf{independent} video channels and the streaming frame rate introduces significant \textbf{ambiguity} in inferring these two context factors, rendering aggregated volumetric indicators calculated for each streaming flow such as packet rate and throughput ineffective in measuring the media quality delivered by individual channels multiplexed in a flow, which can independently and dynamically appear, disappear or change at runtime. This challenge is illustrated at a glance in Fig.~\ref{fig:audio_video_packet_count_comparison} by the substantial overlap between the distributions of packet arrival rates corresponding to different numbers of video (Fig.~\ref{fig:video_packet_count_dist}) and audio (Fig.~\ref{fig:audio_packet_count_dist}) channels in streaming flows from our dataset.
As will be discussed later, the other video quality metric, \ie graphic resolution, also affects packet sizes and their density, making the inference of frame rate and resolution challenging when relying on heuristic attributes.

Therefore, to accurately measure video and audio channels together with their respective streaming quality, we adopt unordered set prediction models, which are commonly used to solve statistically complex problems in computer vision, to capture the fine-grained differences in packet distributions caused by varying numbers of active video channels and their media quality metrics.

\subsection{Media Streaming Packets Across Video and Audio Quality Levels}
\label{sec:qoe_char}

Having known the differences in packet characteristics of streaming flows across video conferencing platforms and varying numbers of video and audio channels, we now systematically discuss the impacts introduced by media streaming quality delivered by each video and audio channel.

For real-time video streams, prior works \cite{video_qoe_encrypted_whatsapp,no_app_layer,live_streaming_1,passive_measurement_of_zoom} have identified key quality metrics, including frame rate and graphic resolution. Specifically, for the \textbf{frame rate}, as summarized in \cite{no_app_layer,minzhao_cloud_gaming_1} and also validated by our analysis shown in Fig.~\ref{fig:example_audio_1_video_1.pdf.pdf}, Fig.~\ref{fig:example_audio_1_video_2.pdf.pdf}, and Fig.~\ref{fig:example_audio_1_video_3.pdf.pdf}, a video channel can be abstracted as a sequence of frames, where packets carrying different segments of the same frame appear in clusters in terms of packet sizes and arrival times. However, when a streaming flow carries more than one video channel, such patterns, while still visually distinguishable to some extent, become obscured for deterministic algorithms that attempt to measure frame rate using only packet sizes and arrival times, due to the overlap of packet clusters across different channels.

\begin{figure}[t!]
    \hspace{-2mm}
    \begin{subfigure}[t]{0.3\columnwidth}
        \centering
        \includegraphics[width=\linewidth]{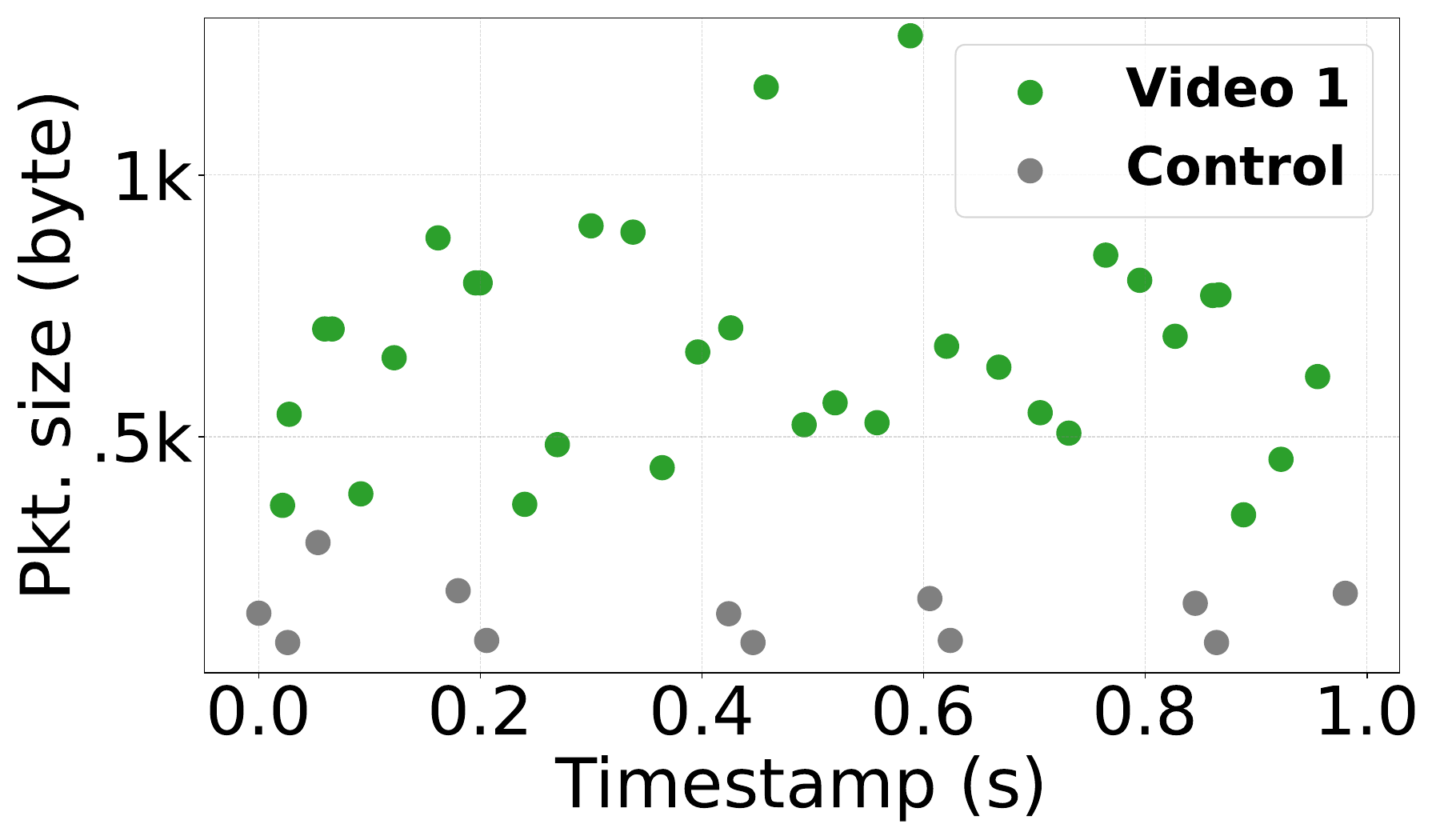}
        \caption{240p.}
        \label{fig:res_low}
    \end{subfigure}
    \begin{subfigure}[t]{0.3\columnwidth}
        \centering
        \includegraphics[width=\linewidth]{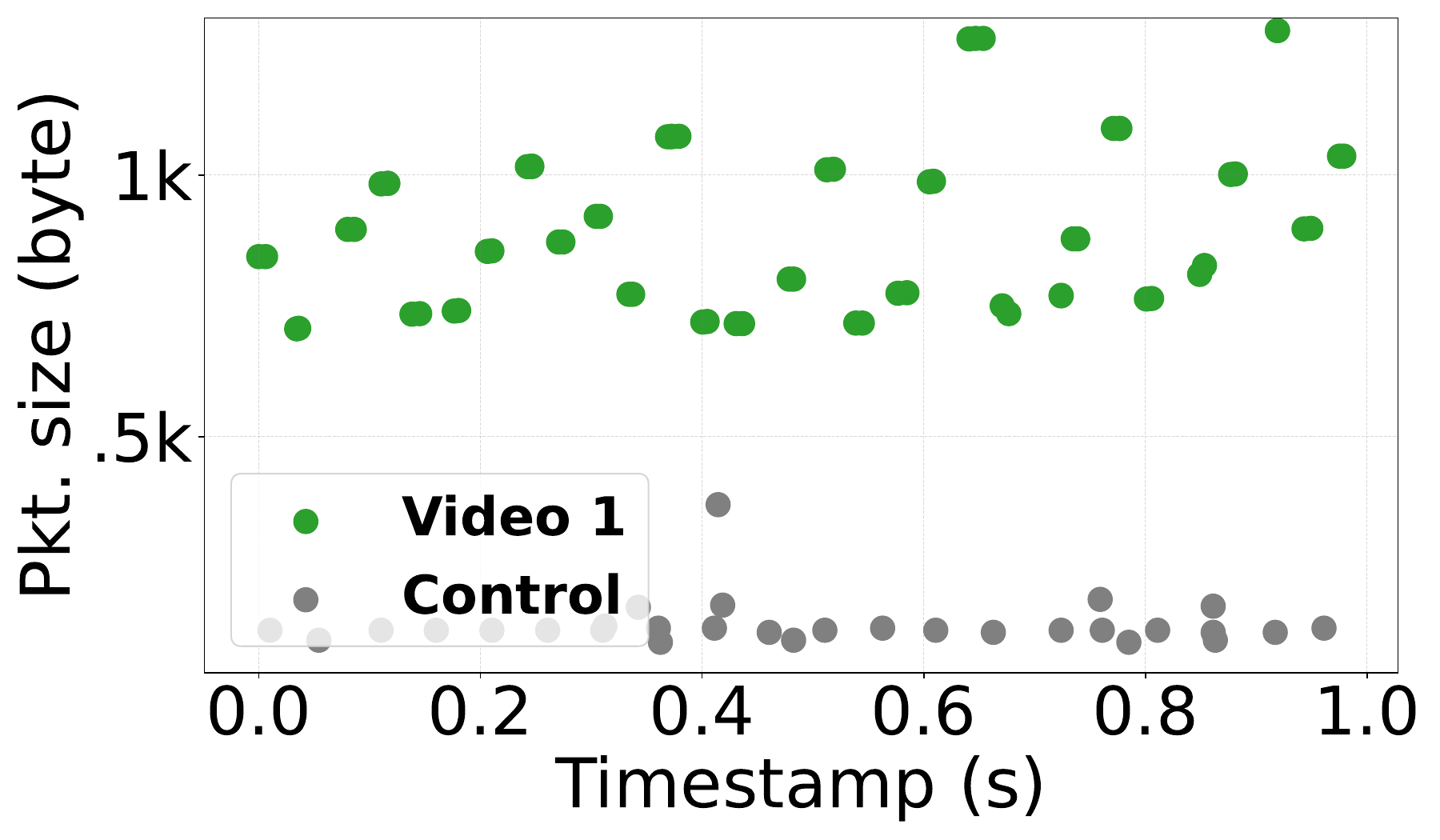}
        \caption{480p.}
        \label{fig:res_medium}
    \end{subfigure}
    \begin{subfigure}[t]{0.3\columnwidth}
        \centering
        \includegraphics[width=\linewidth]{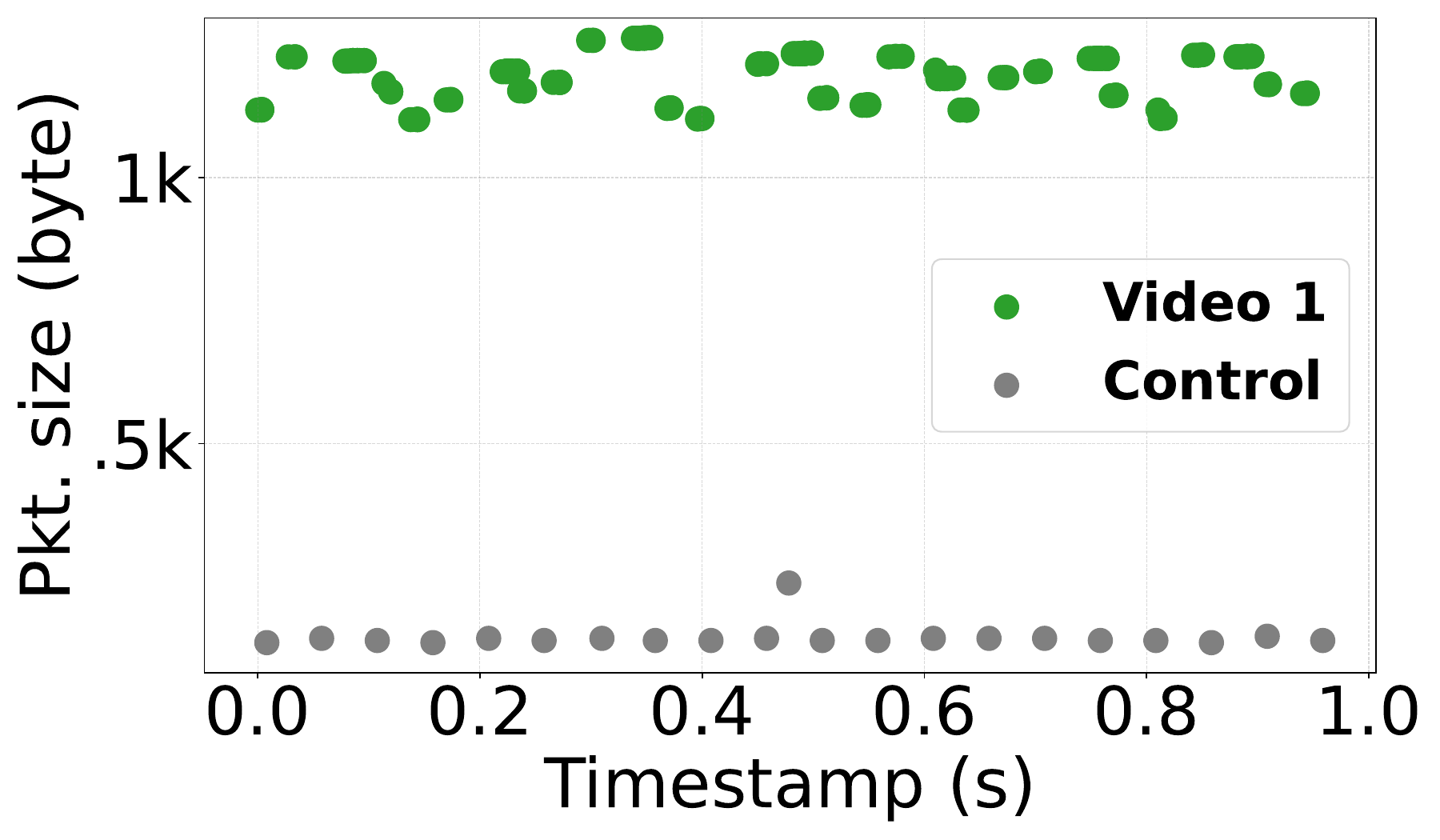}
        \caption{720p.}
        \label{fig:res_high}
    \end{subfigure}
    \vspace{-4mm}
    \caption{Time-series scatter plots showing the downstream packets in 30FPS video channels for (a) 240p, (b) 480p and (c) 720p video resolutions.}
    \label{fig:resolution_compare}
    \vspace{-4mm}
\end{figure}

Regarding the \textbf{graphic resolution} of a video frame delivered by a video channel, it is determined by the volume of data required to encode that frame \cite{minzhao_cloud_gaming_1,cisco_media_detection_video_qoe_encryption}. Video frames with higher graphic resolutions contain more graphical data than those with lower resolutions.
Consequently, since packets in a given video channel tend to have similar sizes due to constraints imposed by the maximum transmission unit (MTU) and RTP payload codec specifications \cite{rfc_for_video_codex_7742}, as empirically observed in our dataset (shown in Fig.~\ref{fig:resolution_compare}) and reported in prior studies \cite{bitrate_frame_scaling_with_res,minzhao_cloud_gaming_1}, the number of packets and their cumulative sizes used to deliver a single video frame generally increase with resolution. However, given the complexity of real-time video streaming in conferencing applications, including codec choices (\eg VP8, VP9, and H.264), compression strategies, and runtime context variations, it is difficult to derive a deterministic rule for inferring graphic resolution solely from packet rate and throughput. Therefore, as will be discussed in \S\ref{sec:real_time_inference}, we adopt set prediction models to infer resolution bands along with other metrics and channel status that collectively contribute to the streaming packet volumetric profiles.

\begin{figure}[t!]
    \hspace{-2mm}
    \begin{subfigure}[t]{0.3\columnwidth}
        \centering
        \includegraphics[width=\linewidth]{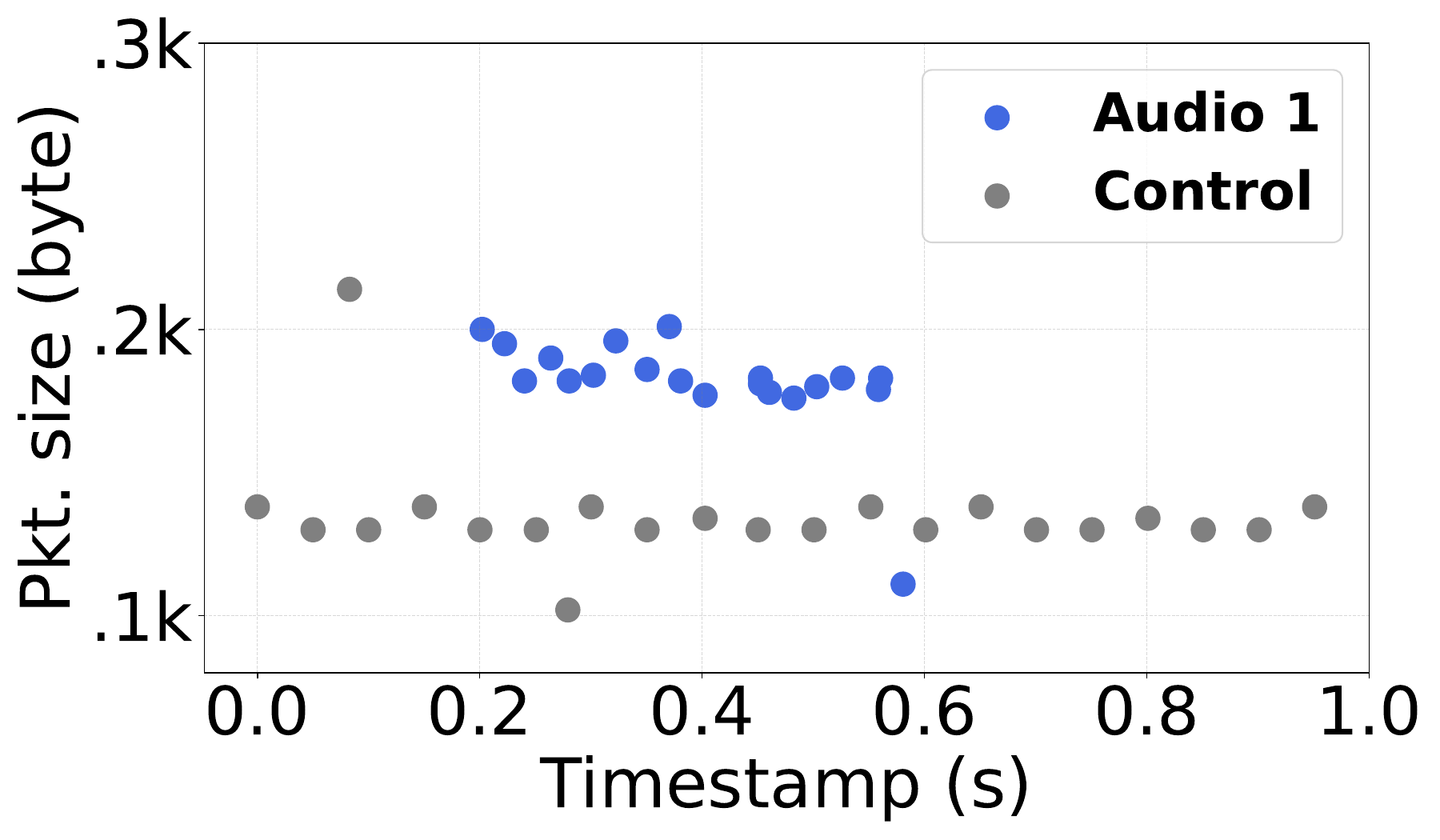}
        \caption{Delayed.}
        \label{fig:audio_low_mcr}
    \end{subfigure}
    \begin{subfigure}[t]{0.3\columnwidth}
        \centering
        \includegraphics[width=\linewidth]{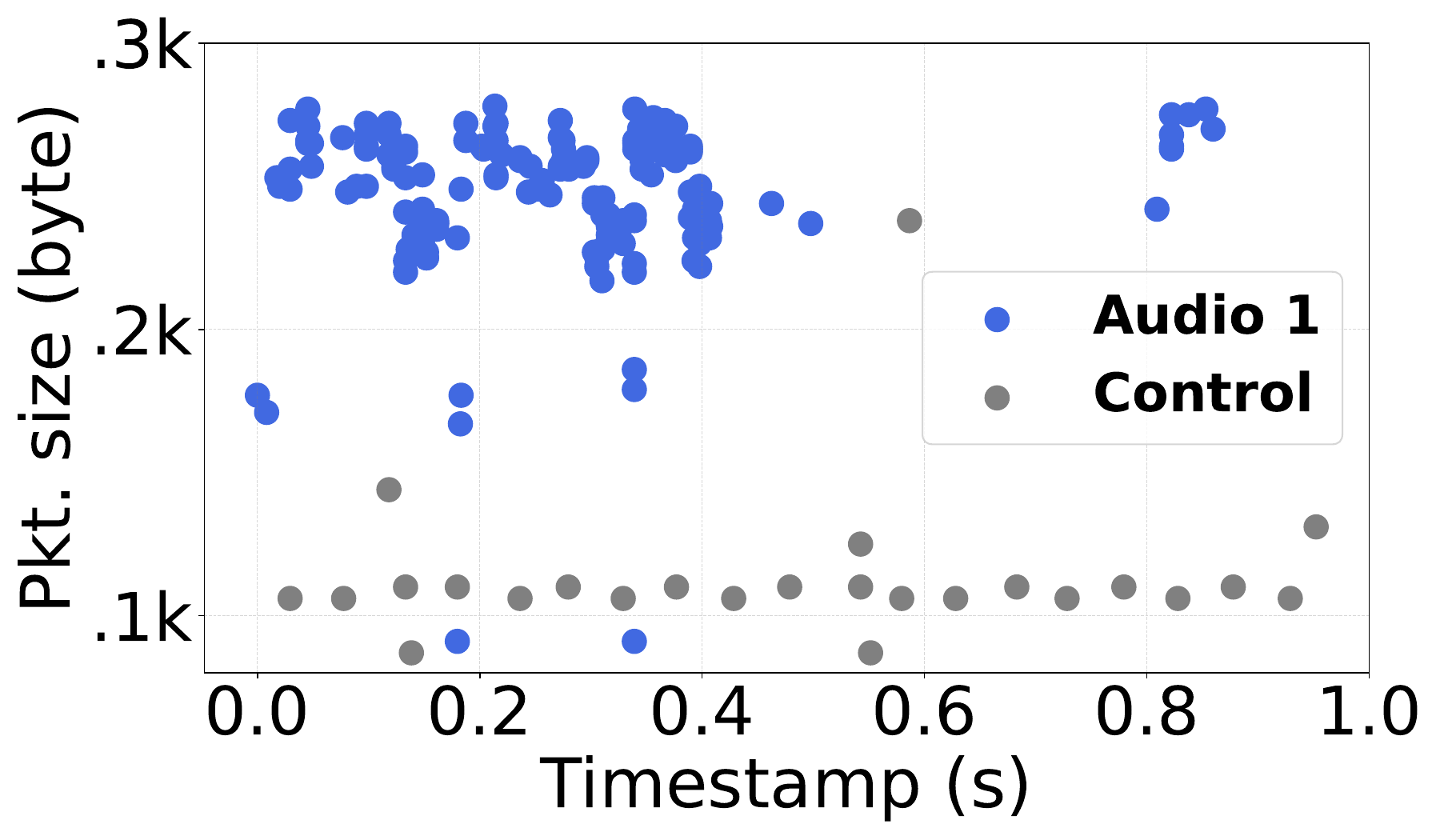}
        \caption{Accelerated.}
        \label{fig:audio_high_mcr}
    \end{subfigure}
    \begin{subfigure}[t]{0.3\columnwidth}
        \centering
        \includegraphics[width=\linewidth]{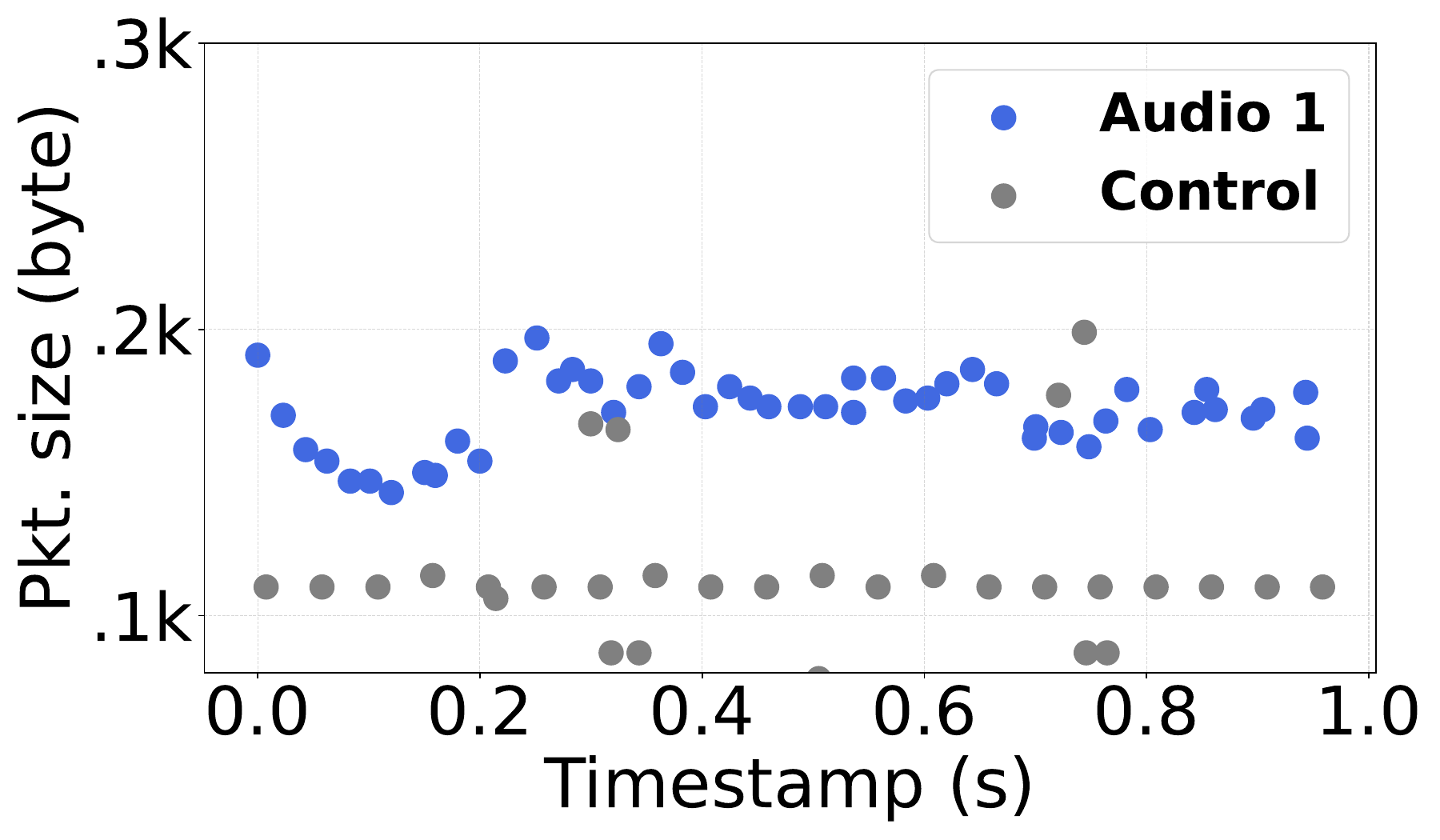}
        \caption{Smooth.}
        \label{fig:audio_good_acr}
    \end{subfigure}
    \vspace{-4mm}
    \caption{Time-series scatter plots showing downstream packets in audio channels for (a) delayed, (b) accelerated, and (c) smooth user experience.}
    \label{fig:audio_mcr_compare}
    \vspace{-4mm}
\end{figure}

As for the media quality of audio streams, we have observed three distinct types of packet distributions, each corresponding to one type of user-perceived audio experience, namely \textbf{delayed}, \textbf{accelerated}, and \textbf{smooth} audio streaming during a time interval, as shown in Fig.~\ref{fig:audio_mcr_compare}. In \textbf{delayed} audio streaming scenarios (Fig.~\ref{fig:audio_low_mcr}), the conference attendee hears slowed or broken speech from other speakers, caused by an insufficient number of audio packets delivered to the client during the interval. In contrast, \textbf{accelerated} audio streaming delivers accumulated audio packets that were not successfully transmitted earlier due to network congestion, resulting in abnormally high packet arrival densities, as shown in Fig.~\ref{fig:audio_high_mcr}, compared to \textbf{smooth} audio streaming with satisfactory user experience. As will be discussed in \S\ref{sec:set-prediction}, we use a metric named audio coverage ratio (ACR), to characterize the media streaming quality for audio channels.

\section{Real-Time Network Traffic Analysis for Conferencing User Experience Measurement}\label{sec:real_time_inference}

Inspired by the packet volumetric profiles of conferencing streaming flows (\S\ref{sec:traffic_characteristics}), we have developed and evaluated a real-time traffic analysis method capable of classifying real-time conferencing streaming flows by their contexts (\ie platforms and multiplexed media channels) and precisely measuring fine-grained media streaming quality of each channel. An overview of the methodology is presented in \S\ref{subsec:methodOverview}, with its two inference modules for platform classification and channel-level QoE measurement discussed in \S\ref{sec:platform_classification_method} and \S\ref{sec:set-prediction}, respectively. A system prototype has been evaluated in the lab with satisfactory performance (\S\ref{sec:evaluation}).

\subsection{Methodology Overview}\label{subsec:methodOverview}

Our traffic analysis method takes real-time packet streams of candidate (UDP in our implementation) flows filtered from mirrored network traffic and measure media streaming quality of video and audio channels in each conferencing flow on known platforms including Meet, Teams, and Zoom. The method is extensible to other platforms such as Webex, FaceTime, and WhatApp that use standard real-time media streaming mechanisms, as it precisely captures the generalizable patterns in packet streams determined by multiplexed video and audio channels with their respective quality metrics in a conferencing streaming flow. As discussed in \S\ref{sec:traffic_characteristics}, each platform has its own implementation details that impact the actual values of volumetric metrics. Therefore, as will be demonstrated soon, platform-specific models are expected to be trained on the respective ground-truth datasets for the best performance that can be achieved.

\begin{figure*}[t!]
    \centering
    \includegraphics[width=\linewidth]{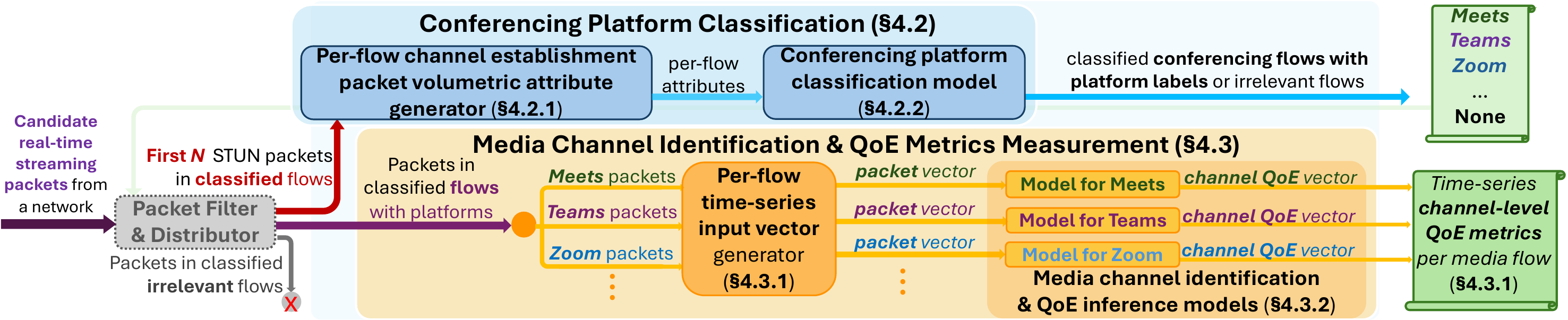}
    \vspace{-5mm}
    \caption{The abstract view of our real-time network traffic analysis method to classify video conferencing flows, identify multiplexed media channels, and measure media quality metrics from real-time streaming packets.}
    \label{fig:conf_overview}
    \vspace{-3mm}
\end{figure*}

The precise measurement of streaming quality at the granularity of individual media channels is achieved through two successive modules, visually illustrated as the top blue and bottom orange boxes in Fig.~\ref{fig:conf_overview}, respectively.
The first module, to be discussed in \S\ref{sec:platform_classification_method}, classifies the conferencing platform of real-time streaming flows by analyzing the first $N$ packets of channel establishment (\ie STUN) packets. As discussed in \S\ref{sec:traffic_characteristics}, STUN packets always appear before packets carrying media content, ensuring that no media packet is missed by the subsequent media quality measurement module when the system is properly engineered.
Streaming flows classified as belonging to one of the conferencing platforms of interest are then tracked by the respective matching criteria in the packet filter, so that media packets of the classified flows are continuously forwarded to the second module (\S\ref{sec:set-prediction}) and processed as time-series vectors by the platform-specific channel-level media quality measurement model.

\subsection{Platform Classification} 
\label{sec:platform_classification_method}
The first inference module in our traffic analysis pipeline classifies conferencing platforms of streaming flows by processing volumetric attributes derived from packets for media channel establishment. As discussed in \S\ref{sec:traffic_characteristics}, although video conferencing sessions share a common volumetric pattern in their streaming flows, they exhibit numerical variations due to the implementation options taken by different platforms. Therefore, having the platform classified within the establishment phase of a streaming flow enables accurate and real-time inference of the subsequent media quality.

\subsubsection{Volumetric Attributes of Channel Establishment Packets}

As observed in \S\ref{stun_characterization}, STUN packets used for media channel establishment exhibit platform-specific volumetric characteristics in terms of packet sizes and inter-arrival times, determined by implementation details such as usernames, identifiers, and specialized STUN attributes. To capture these volumetric patterns, we systematically define and evaluate 39 attributes as candidate inputs for the conferencing platform classifier. 
Specifically, each attribute is named in the format of {\em{direction\_metric\_stat}} with the following definition. For the {\em{direction}}, we consider the direction of packets being described by an attribute as bidirectional {\em{bi}}, upstream {\em{up}}, and downstream {\em{down}}. The {\em{metric}} represents basic volumetric metric of a packet, including packet count {\em{pkt}} (\ie always 1 for one packet), packet size {\em{ps}}, and inter-arrival time {\em{iat}}. Since an attribute is meant to describe the first \textit{N} STUN packets of each real-time streaming flow, the {\em{stat}} describes the statistical functions (\eg {\em{sum}} or {\em{mean}}) that aggregate all \textit{N} packets for the specific packet direction and volumetric metric.

\begin{figure}[t!]
  \centering
  \begin{subfigure}[b]{0.95\linewidth}
    \centering
    \includegraphics[width=\linewidth]{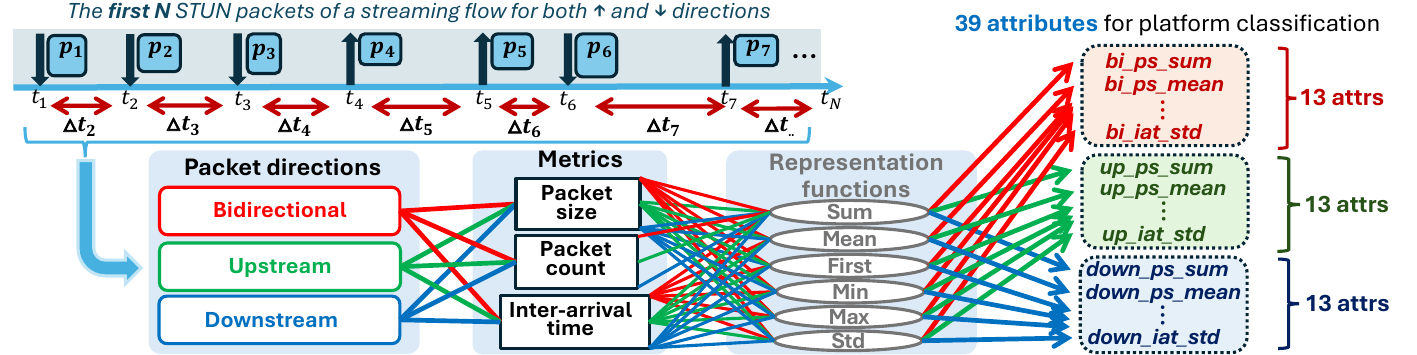}
    \caption{Attributes.}
    \label{fig:stun_features_all}
  \end{subfigure}
  \begin{subfigure}[b]{0.95\linewidth}
    \centering
    \includegraphics[width=\linewidth]{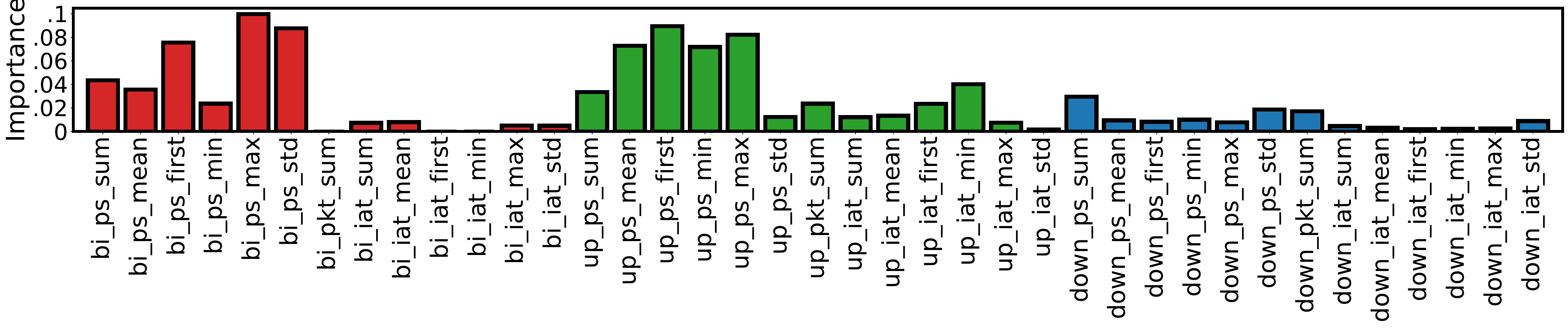}
    \caption{Importance.}
    \label{fig:stun_feature_importance}
  \end{subfigure}
  \vspace{-4mm}
  \caption{Volumetric attributes from channel establishment (STUN) packets in a conference streaming flow and their importance in platform classification.}
  \label{fig:attribute_platform}
  \vspace{-5mm}
\end{figure}

As shown in Fig.~\ref{fig:stun_features_all}, our volumetric attributes describe the STUN packets arriving in the first \textit{\textbf{N}} packets of each real-time streaming flow which cover packet size, packet count, and inter-arrival time for all, upstream, and downstream packets. They are represented with commonly used statistical functions as fixed-length attribute vectors to be consumed by machine learning classifiers.
The parameter \textbf{\textit{N}} affects the responsiveness and accuracy of the subsequent classification, which is selected as 4 packets for balanced performance after our parameter tuning from 1 to 64 packets.

We evaluated the 39 attributes to determine their predictive power for platform-specific media flow classification using a Random Forest-based feature importance analysis \cite{random_forest_feature_selection}. The normalized importance of each attribute is shown in Fig.~\ref{fig:stun_feature_importance}. Three attributes ({\em{bi\_iat\_first}}, {\em{bi\_iat\_min}} and {\em{bi\_pkt\_sum}}) are found to have nearly zero importance, indicating that they exhibit almost no statistical differences across the labels (\ie \textit{Zoom}, \textit{Meet}, \textit{Teams}, and \textit{None}) of real-time streaming flows. These attributes are therefore excluded from our inference.

\subsubsection{Conferencing Platform Classification Models}

In our classification pipeline, the 36 attributes (excluding the three with nearly zero importance) extracted from the first \textit{N} (=4) packets of a media streaming flow are first processed to filter out candidate flows that do not belong to the known video conferencing platforms considered in this paper, by labeling them as \textit{None}. This is achieved using a lightweight distance-based method \cite{distance_based_ood} that is commonly adopted in the machine learning community for out-of-distribution (OOD) detection and is described in Appendix~\ref{Appendix:evaluation}.

The candidate flow is then processed by a standard multiclass machine learning model that classifies it as \textit{Meet}, \textit{Teams}, or \textit{Zoom}. We trained models using five common algorithms including Random Forest (RF), Gradient Boosting (GB),
K-Nearest Neighbors (KNN), Multilayer Perceptron (MLP), and Logistic Regression (LR) with variations in their model parameters. We evaluated these models using $k$-fold cross validation ($k=5$), with the performance of the best model under each algorithm reported in Table~\ref{tab:results_combined_new}, as shown in the blue color. Among them, we selected a Random Forest model with a maximum depth of 5 and 300 estimators as the classifier in our pipeline. This Random Forest configuration is obtained via a grid search over both hyperparameters.

\subsection{Media Channel Identification for Channel-level QoE Measurement}
\label{sec:set-prediction}

The classified real-time streaming flows are then forwarded to the corresponding QoE inference module for each conferencing platform. 
For every unit interval, this module continuously makes independent inference on the number of concurrently active video and audio channels in each flow and estimates their respective media quality. 
It leverages transformer-based set prediction models to capture relative patterns in packet distributions (\ie unordered sets), enabling the identification of a dynamically changing number of media channels. This approach overcomes the limitations of prior works \cite{no_app_layer,bits_paper_compare_media,cisco_media_detection_video_qoe_encryption}, which are restricted to static scenarios, \ie two-participant meetings with single audio and video channel in a streaming flow.

\subsubsection{Input and Output}

Following state-of-the-art practice in developing transformer-based set prediction models \cite{DETR, DETR_medical, PointSetTransformer}, for the array of downstream packets $\{p_1, p_2, .. , p_T\}$ belonging to each real-time streaming flow $f$ during a unit time interval $\Delta T$, we extract packet sizes (LEN) and inter-arrival times (IAT) as $x_t = \bigl(\mathrm{LEN}(p_t),\ \mathrm{IAT}(p_t)\bigr)$
to form the input vector $\mathcal{X}_{f,\Delta T} = (x_1, x_2, \dots, x_T)$,
which captures the volumetric characteristics of packet streams with dynamic temporal patterns. 
Therefore, the sequence of packet sizes and their inter-arrival times of a flow in each unit time interval is the input of the inference module to identify each concurrently active media channel in the flow and to estimate their respective QoE metrics.

The output of our inference module consists of an unfixed number (\ie cardinality $N$) of independent slots, each representing an active audio or video media channel in the streaming flow for the current inference interval.

For video quality, we use standard metrics including resolution ($Res$) and frame rate ($F$), which affect the volumetric patterns of a corresponding video channel. 
Resolutions are commonly defined categorically (\eg 240p, 480p, 720p, and 1080p) rather than numerically. From our analysis, video resolution is directly determined by the number of packets per frame (PPF) as a higher resolution requires more bytes to be delivered for each frame and the size of each packet is often capped at a constant value. We therefore use the numerical metrics $PPF$ to indicate the graphic resolution of each video channel. 

\begin{wrapfigure}{l}{0.42\columnwidth}
    \centering
    \vspace{-4mm}
    \begin{subfigure}[b]{0.2\columnwidth}
        \centering
        \includegraphics[width=\linewidth]{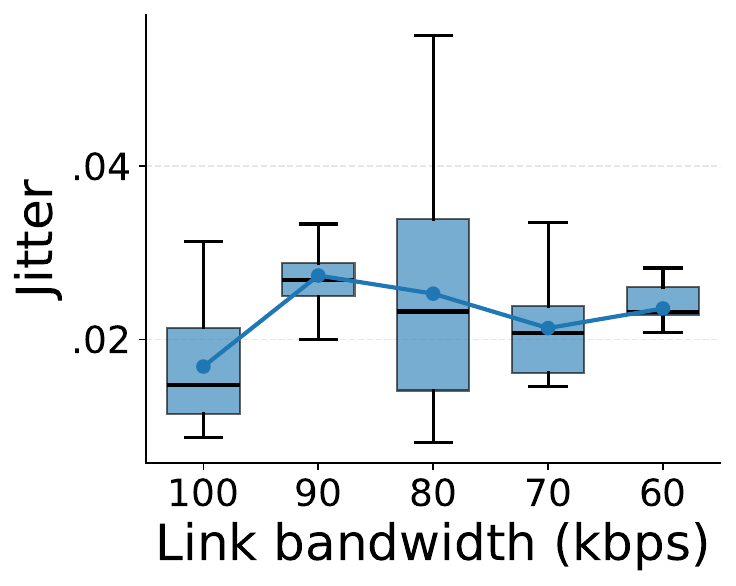}
        \caption{Jitter.}
        \label{fig:jitter_boxplot}
    \end{subfigure}
    \hfill
    \begin{subfigure}[b]{0.2\columnwidth}
        \centering
        \includegraphics[width=\linewidth]{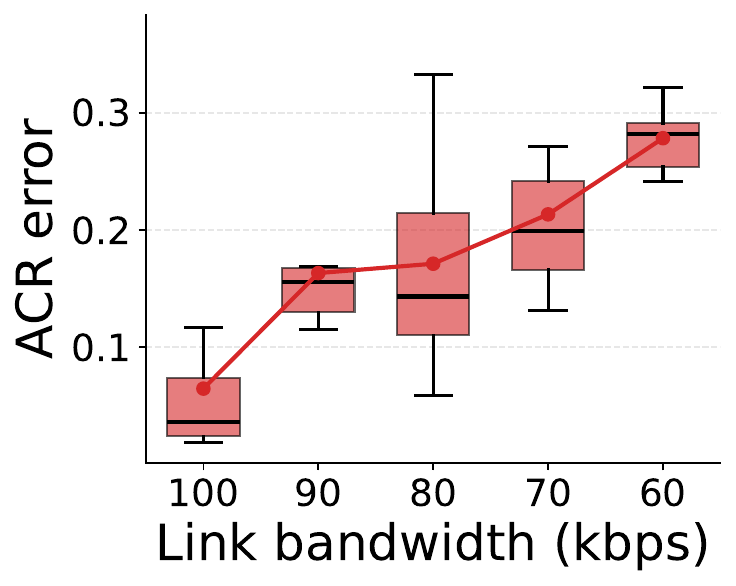}
        \caption{ACR error.}
        \label{fig:acr_boxplot}
    \end{subfigure}
    \vspace{-3mm}
    \caption{ACR error consistently increases as audio quality degrades with limited bandwidth, while jitter shows no clear trend.}
    \label{fig:acr_vs_jitter_data}
    \vspace{-5mm}
\end{wrapfigure}
For audio quality, in prior work, jitter of audio streaming packets has been commonly used to quantify the quality of audio streams since conferencing audio is generally a constant bit rate stream \cite{VOIP_metrics, qoe_mouth_to_ear}. However, with the implementation of adaptive de-jitter buffer algorithms at the receiver and the existence of discontinuous transmission and silence suppression, this commonly used metric has become an unreliable indicator of user-perceived audio quality, since short-term inter-arrival variation is increasingly absorbed before it reaches the decoder. We therefore define \textbf{audio coverage ratio} ($ACR$) that directly describes the fraction of audio data received by the receiver in a unit-time window without being biased by the variations of inter-arrival times of individual audio packets.  
The value of ACR directly reflects the three types of audio quality including delayed, smooth, and accelerated with its value smaller than 1, close to 1, and larger than 1. The ground-truth value of ACR can be directly calculated from unencrypted RTP timestamps and estimated from volumetric characteristics of audio packet streams by our method.
We conduct controlled experiments to demonstrate the effectiveness of using ACR for audio quality rather than jitter. The link bandwidth of the receiver of audio streams is controlled during the experiments and the audio quality received are annotated by the participants.
Specifically, by progressively constraining the bandwidth from 100 kbps down to 60 kbps across 80 sessions, we introduced audio degradation in an increasing trend. 
The full packet trace is captured to compute jitter and ACR, and the received audio is separately recorded at the receiver for subjective evaluation. Fig.~\ref{fig:acr_vs_jitter_data} shows that ACR error increases consistently and monotonically as bandwidth decreases. It effectively reflects the degradation in audio quality perceived by participants. As for the jitter, it shows no clear trend when bandwidth degrades and exhibit similar distributions across the bandwidth ranges. Therefore, in the rest of this work, we use ACR as a robust metric to indicate audio quality.

After knowing the expected output from our method, including media type of each streaming channel multiplexed in a conferencing flow and their respective video/audio quality metrics, which collectively determine the volumetric patterns of packet clusters, we now define the output vector space $\mathcal{L}_{f,\Delta T}$ of our inference module as $\mathcal{L}_{f,\Delta T} = \bigl\{ (m_i, Res_i, F_i,\mathrm{ACR}_i) \bigr\}_{i=1}^N$, where $N$ is the number of active media channels; $m_i \in \{\mathrm{audio}, \mathrm{video}\}$ denotes the media channel type; $Res_i$ is the indicator of resolution for video channel, namely packet per frame (PPF); $F_i$ is the frame rate for video channel; and $\mathrm{ACR}_i$ is the audio coverage ratio for audio channel.

For each streaming flow, our transformer-based set prediction models provide a mapping from the input vector space to the output vector space for each time interval $\Delta T$, \ie $\mathcal{X}_{f,\Delta T} \;\longrightarrow\; \mathcal{L}_{f,\Delta T}$. The details in training and inference mapping are provided in Appendix~\S\ref{appendix:set_pred_train_detail} for interested readers.

\subsubsection{Transformer-based Set Prediction (Inference) Model}

The set prediction model \cite{DETR} employs a transformer-based architecture with tunable hyperparameters to accommodate problem-specific requirements in computational overhead and inference performance. We develop a single model to jointly identify active media channels in a flow and estimate their respective quality metrics, leveraging the complementary nature of these two objectives in shaping packet distributions. As will be demonstrated in \S\ref{sec:evaluation}, this design choice achieves high accuracy with low model redundancy in efficient real-time inference. 
The transformer-based model also outperforms alternatives such as LSTM and GRU (Appendix~\S\ref{appendix:ablation}) by jointly considering accuracy and time consumption.

\textbf{Model specification:}
In addition to the model size $K$, measured by the number of parameters, the set prediction model requires specifying the maximum number of unique output slots $M$ (\ie concurrently active video and audio channels) that the model can identify.
During model training with our ground-truth dataset, following standard practice, the training procedure first performs bipartite matching between ground-truth labels and model output slots using the Hungarian algorithm, and then computes the loss function. The loss function uses a hyperparameter (\ie loss weight $\lambda$) to balance the objectives of media channel identification and media channel quality estimation. The training process is described in Appendix~\ref{appendix:set_pred_train_detail} for interested readers.

\begin{figure*}[t!]
\hspace{-4mm}
\begin{subfigure}{0.245\textwidth}
    \includegraphics[width=\linewidth]{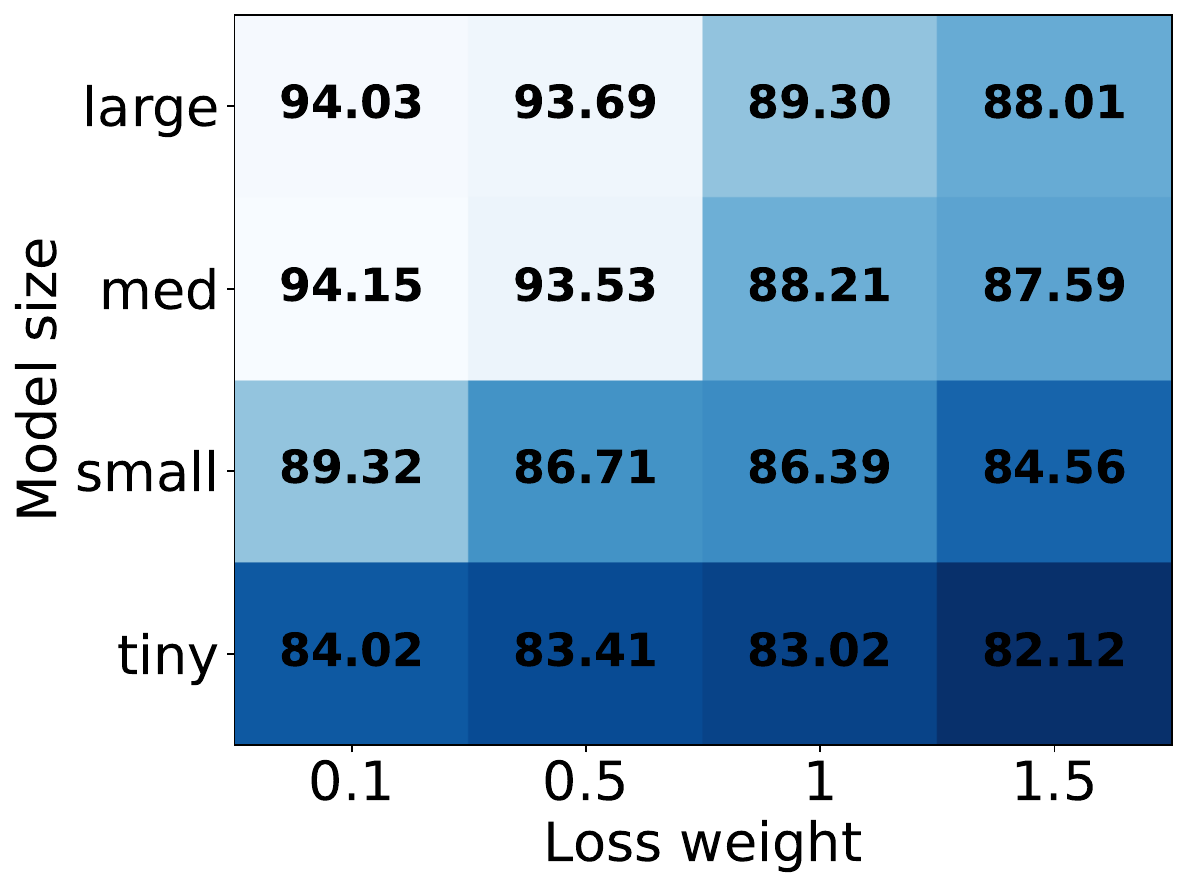}
    \caption{Media chan. (F1 in \%).}
\end{subfigure}
\hspace{-2.1mm}
\begin{subfigure}{0.245\textwidth}
    \includegraphics[width=\linewidth]{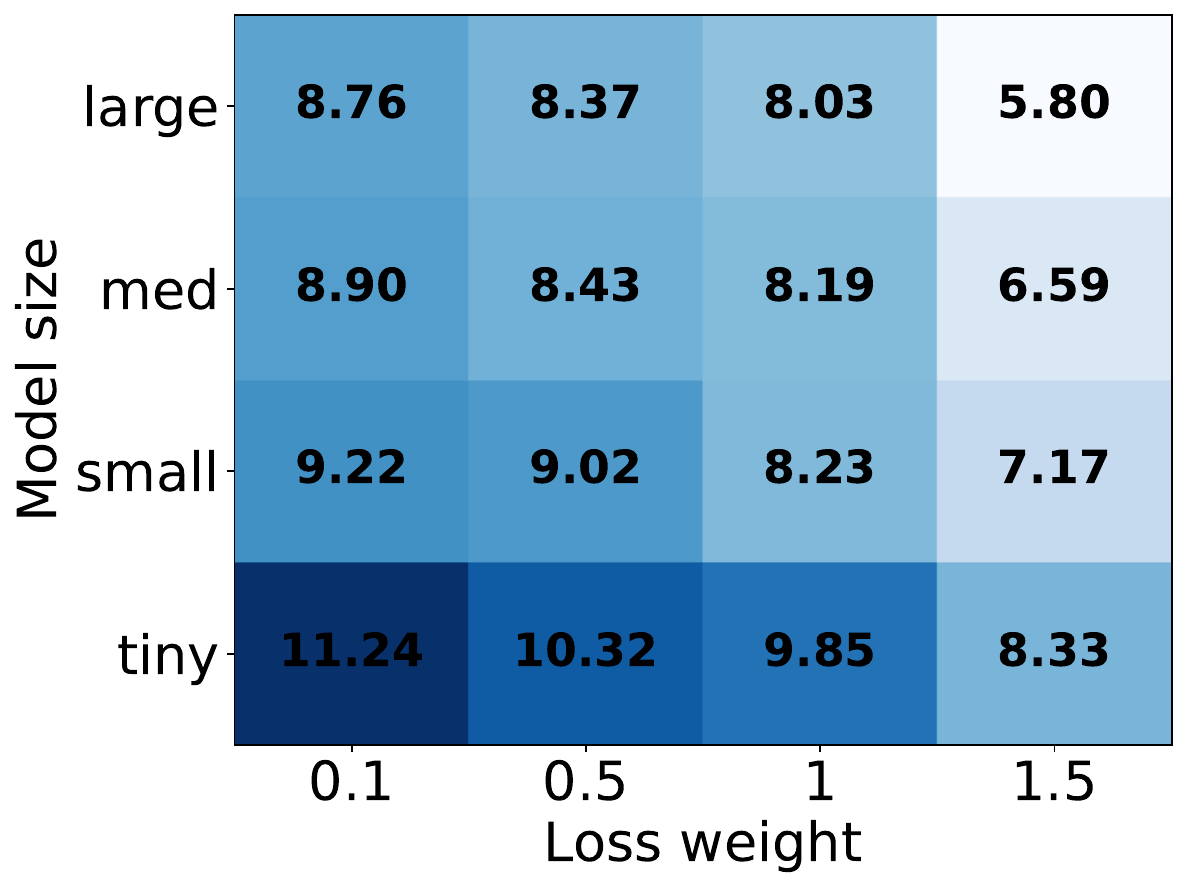}
    \caption{Frame rate (MAPE).}
\end{subfigure}
\hspace{-2.1mm}
\begin{subfigure}{0.245\textwidth}
    \includegraphics[width=\linewidth]{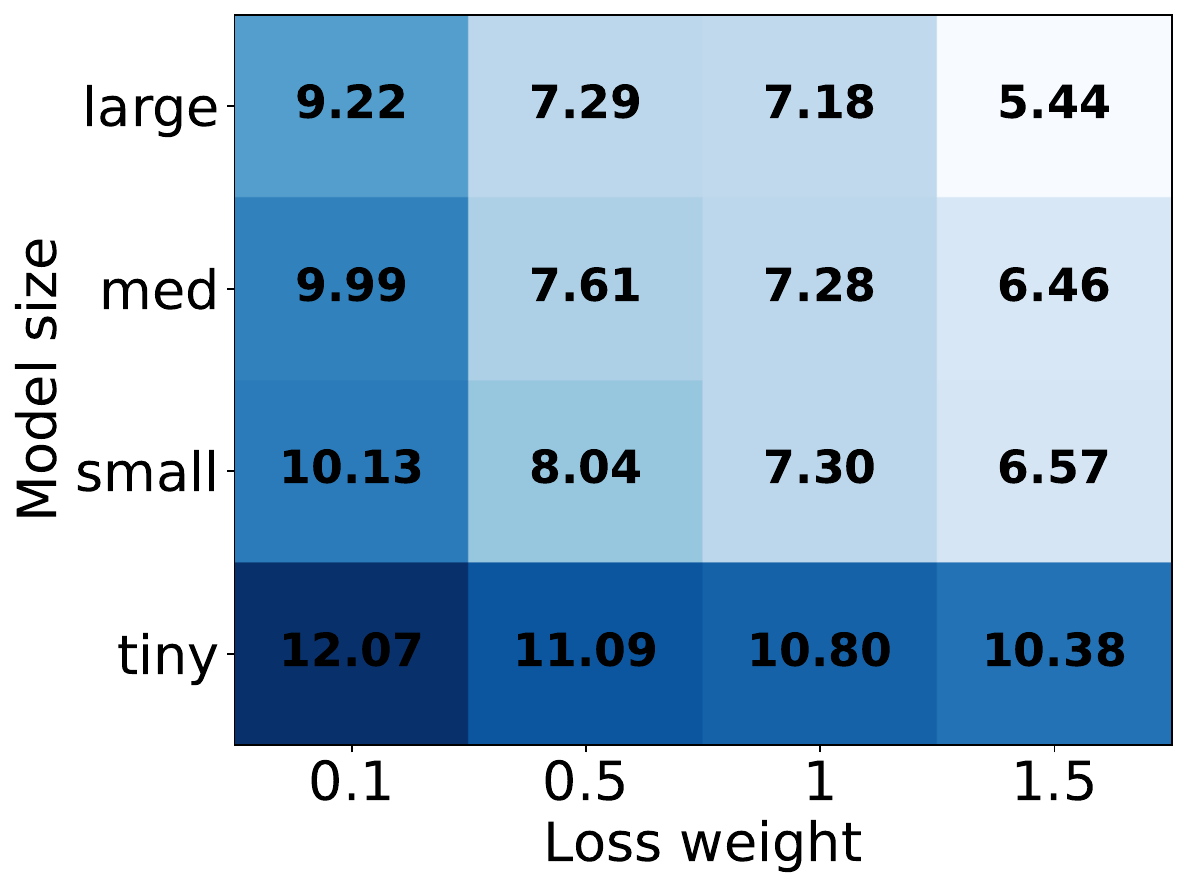}
    \caption{Resolution (MAPE).}
\end{subfigure}
\hspace{-2.1mm}
\begin{subfigure}{0.245\textwidth}
    \includegraphics[width=\linewidth]{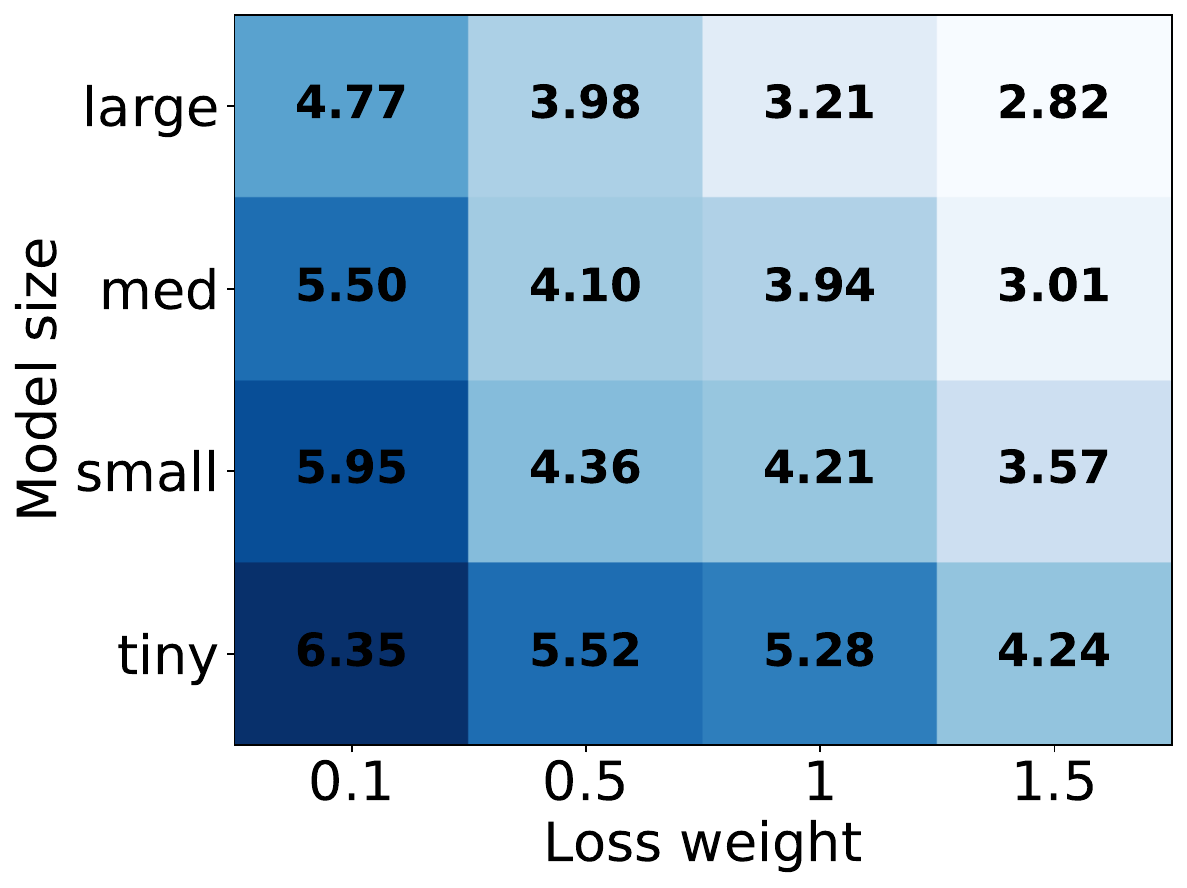}
    \caption{ACR (MAPE).}
\end{subfigure}
\vspace{-4mm}
\caption{Tuning hyperparameters (model size $K$ and loss weight $\lambda$) of the transformer-based model that infers (a) media channel, (b) frame rate, (c) resolution, and (d) audio coverage ratio for \textit{Google Meets} sessions.}
\label{fig:hyperparam_heatmaps_meet}
\vspace{-4mm}
\end{figure*}

\textbf{Hyperparameter tuning:}
As discussed above, the set prediction model is tuned using three key hyperparameters, namely model size $K$, maximum number of output slots $M$, and loss weight $\lambda$.

For the three inference models, each specialized for a specific video conferencing platform, the maximum number of output slots $M$ is set to 10 for all three platforms, corresponding to the largest number of concurrently active channels we empirically observed in a one-second interval of a streaming flow for conferencing sessions. Beyond these limits, channels may be combined for multiple meeting attendees. We further validate that models trained with smaller/larger values of $M$ (\eg 8, 10, 12, 14, and 16) do not produce improved accuracy.

As for $K$ that determines the model complexity (and computational cost) and $\lambda$ that determines the level of model fitting, the performance of trained models for Google Meet with representative combinations of these two parameters is shown in Fig.~\ref{fig:hyperparam_heatmaps_meet}. We report results for four inference objectives including channel identification accuracy, and the mean absolute percentage error (MAPE) of frame rate, resolution, and audio coverage ratio, respectively. The other two models for Teams and Zoom are tuned in the similar way.

We observed that increasing the model size improves performance only marginally beyond the medium size of 0.15M parameters, with negligible gain when scaling to the large size of 0.2M parameters, indicating early performance saturation. Jointly considering the inference accuracy and computational cost, we selected 0.15M (\ie medium) parameters and a loss weight $\lambda$ of 0.5 for all three models.
As for the inference interval $\Delta T$, we experimented with values from 0.5 to 10 seconds and found that 1 second is the best balance between accuracy and inference granularity.

\subsection{Prototype Evaluation}
\label{sec:evaluation}

\begin{wraptable}{l}{0.6\columnwidth} 
  \centering
  \vspace{-4.5mm}
  \caption{Datasets used in training and evaluation of platform classification and channel-level media quality measurement models.}
  \vspace{-3mm}
  \label{tab:evaluation}
  \resizebox{\linewidth}{!}{
  \begin{tabular}{l cc cc cc cc}
    \toprule
    & \multicolumn{2}{c}{\textbf{\#Sessions}} & \multicolumn{2}{c}{\textbf{\#Intervals}} & \multicolumn{2}{c}{\textbf{Video Channels}} & \multicolumn{2}{c}{\textbf{Audio Channels}} \\
    \cmidrule(lr){2-3} \cmidrule(lr){4-5} \cmidrule(lr){6-7} \cmidrule(lr){8-9}
    & \textbf{Train.} & \textbf{Eval.} & \textbf{Train.} & \textbf{Eval.} & \textbf{Train.} & \textbf{Eval.} & \textbf{Train.} & \textbf{Eval.} \\
    \midrule
    Meet  & 430  & 301  & 47481  & 22767 & 64408  & 38285 & 52377  & 23195 \\
    Teams & 451  & 345  & 62929  & 29415 & 71793  & 33592 & 23872  & 11934 \\
    Zoom  & 532  & 366  & 48544  & 39774 & 50580  & 25037 & 29745  & 45027 \\
    \midrule
    \textbf{Total} & 1413 & 1012 & 158954 & 91956 & 186781 & 96914 & 105994 & 80156 \\
    \bottomrule
  \end{tabular}}
  \vspace{-3mm}
\end{wraptable}
We integrate all trained modules with their selected parameters and implement a prototype on a commodity server and a programmable switch that processes real-time network traffic mirrored from our university campus. Using testing sessions that are independently collected from our training sessions, we systematically evaluate the inference performance of the prototype in platform classification, media channel identification, and media quality measurement for real-time conference streaming flows. 
To train and evaluate our channel-level media quality measurement module, we use our ground-truth dataset discussed in \S\ref{subsec:labDataset} and complement it with non-media start-up sessions for platform classification as described in Appendix~\ref{Appendix:evaluation}. Conferencing sessions in the dataset are separated for training and testing purposes with similar fraction of sessions by different numbers of participants. This separation is consistently applied for all evaluations in this work. The numbers of one-second intervals and the total counts of individual video and audio streaming channels used for training and evaluation are reported in Table~\ref{tab:evaluation}.
The results of our method are summarized in the first row of Table~\ref{tab:results_combined_new}.

\begin{table*}[t!]
  \centering
  \small
  \caption{Evaluation of our method against baselines including ML models (other than RF) for platform classification; and straightforward extensions of prior encryption-agnostic methods with various ML models for media channel identification and QoE metrics estimation.}
  \vspace{-3mm}
  \label{tab:results_combined_new}
  \setlength{\tabcolsep}{3pt}
  \resizebox{0.99\columnwidth}{!}{%
  \begin{tabular}{ll ccc ccc ccc}
    \toprule
    & & \multicolumn{3}{c}{\textbf{Platform Classification}} & \multicolumn{3}{c}{\textbf{Media Channel Ident. (F1)}} & \multicolumn{3}{c}{\textbf{Estimation of QoE Metrics (MAPE)}} \\
    \cmidrule(lr){3-5} \cmidrule(lr){6-8} \cmidrule(lr){9-11}
    & & Precision & Recall & Macro F1 & \textbf{Video} & \textbf{Audio} & \textbf{Idle} & \textbf{Resolution} (PPF) & \textbf{Frame rate} (FPS) & \textbf{Audio quality} (ACR) \\
    \midrule

    \multirow{6}{*}{\textbf{Meet}}
      & \textbf{Ours}            & 99.7\% & 100.0\% & 99.8\% & 94.5\% & 90.6\% & 98.7\% & 7.6$\pm$2.3\% & 8.4$\pm$4.2\% & 4.1$\pm$0.8\% \\
      & RF            & -- & -- & -- & \textcolor{Brown}{95.9\%} & \textcolor{Brown}{86.8\%} & \textcolor{Brown}{98.5\%} & \textcolor{Purple}{18.2$\pm$26.1\%} & \textcolor{Purple}{19.4$\pm$18.7\%} & \textcolor{Purple}{38.5$\pm$49.9\%} \\
      & GB            & \textcolor{blue}{99.7\%} & \textcolor{blue}{99.7\%} & \textcolor{blue}{99.7\%} & \textcolor{Brown}{94.0\%} & \textcolor{Brown}{85.3\%} & \textcolor{Brown}{98.5\%} & \textcolor{Purple}{24.3$\pm$28.8\%} & \textcolor{Purple}{23.7$\pm$19.1\%} & \textcolor{Purple}{50.8$\pm$51.5\%} \\
      & LR     & \textcolor{blue}{95.6\%} & \textcolor{blue}{96.9\%} & \textcolor{blue}{96.3\%} & \textcolor{Brown}{93.9\%} & \textcolor{Brown}{77.1\%} & \textcolor{Brown}{97.9\%} & \textcolor{Purple}{39.7$\pm$35.0\%} & \textcolor{Purple}{40.9$\pm$19.9\%} & \textcolor{Purple}{101.2$\pm$51.6\%} \\
      & $k$-NN        & \textcolor{blue}{98.0\%} & \textcolor{blue}{99.7\%} & \textcolor{blue}{98.8\%} & \textcolor{Brown}{93.7\%} & \textcolor{Brown}{84.8\%} & \textcolor{Brown}{98.2\%} & \textcolor{Purple}{17.6$\pm$27.0\%} & \textcolor{Purple}{14.9$\pm$21.0\%} & \textcolor{Purple}{35.0$\pm$53.2\%} \\
      & MLP           & \textcolor{blue}{92.7\%} & \textcolor{blue}{91.1\%} & \textcolor{blue}{91.9\%} & \textcolor{Brown}{92.0\%} & \textcolor{Brown}{85.9\%} & \textcolor{Brown}{98.3\%} & \textcolor{Purple}{20.5$\pm$28.2\%} & \textcolor{Purple}{16.0$\pm$18.3\%} & \textcolor{Purple}{56.6$\pm$50.0\%} \\
    \midrule

    \multirow{6}{*}{\textbf{Teams}}
      & \textbf{Ours}            & 100.0\% & 99.1\% & 99.5\% & 91.8\% & 92.2\% & 98.5\% & 7.3$\pm$3.2\% & 7.6$\pm$5.2\% & 3.3$\pm$1.9\% \\
      & RF            & -- & -- & -- & \textcolor{Brown}{89.5\%} & \textcolor{Brown}{90.0\%} & \textcolor{Brown}{98.7\%} & \textcolor{Purple}{47.4$\pm$48.7\%} & \textcolor{Purple}{31.8$\pm$41.5\%} & \textcolor{Purple}{39.0$\pm$76.5\%} \\
      & GB            & \textcolor{blue}{100.0\%} & \textcolor{blue}{100.0\%} & \textcolor{blue}{100.0\%} & \textcolor{Brown}{89.0\%} & \textcolor{Brown}{88.4\%} & \textcolor{Brown}{98.7\%} & \textcolor{Purple}{52.1$\pm$43.1\%} & \textcolor{Purple}{38.5$\pm$38.1\%} & \textcolor{Purple}{49.8$\pm$78.3\%} \\
      & LR     & \textcolor{blue}{98.6\%} & \textcolor{blue}{98.6\%} & \textcolor{blue}{98.6\%} & \textcolor{Brown}{85.5\%} & \textcolor{Brown}{74.3\%} & \textcolor{Brown}{98.5\%} & \textcolor{Purple}{53.9$\pm$42.7\%} & \textcolor{Purple}{47.4$\pm$41.6\%} & \textcolor{Purple}{111.2$\pm$85.8\%} \\
      & $k$-NN        & \textcolor{blue}{99.5\%} & \textcolor{blue}{97.2\%} & \textcolor{blue}{98.4\%} & \textcolor{Brown}{87.2\%} & \textcolor{Brown}{84.1\%} & \textcolor{Brown}{98.5\%} & \textcolor{Purple}{51.8$\pm$55.3\%} & \textcolor{Purple}{34.5$\pm$45.8\%} & \textcolor{Purple}{44.2$\pm$83.8\%} \\
      & MLP           & \textcolor{blue}{97.6\%} & \textcolor{blue}{94.5\%} & \textcolor{blue}{96.0\%} & \textcolor{Brown}{88.0\%} & \textcolor{Brown}{87.2\%} & \textcolor{Brown}{98.6\%} & \textcolor{Purple}{52.8$\pm$46.6\%} & \textcolor{Purple}{34.4$\pm$39.1\%} & \textcolor{Purple}{64.7$\pm$76.4\%} \\
    \midrule

    \multirow{6}{*}{\textbf{Zoom}}
      & \textbf{Ours}          & 99.4\% & 99.7\% & 99.6\% & 98.1\% & 98.7\% & 98.4\% & 5.6$\pm$0.9\% & 4.4$\pm$2.1\% & 2.3$\pm$0.3\% \\
      & RF            & -- & -- & -- & \textcolor{Brown}{99.2\%} & \textcolor{Brown}{98.2\%} & \textcolor{Brown}{99.7\%} & \textcolor{Purple}{16.5$\pm$18.6\%} & \textcolor{Purple}{10.3$\pm$34.5\%} & \textcolor{Purple}{5.7$\pm$22.1\%} \\
      & GB            & \textcolor{blue}{99.1\%} & \textcolor{blue}{99.2\%} & \textcolor{blue}{99.1\%} & \textcolor{Brown}{99.0\%} & \textcolor{Brown}{98.1\%} & \textcolor{Brown}{99.7\%} & \textcolor{Purple}{17.9$\pm$18.8\%} & \textcolor{Purple}{11.5$\pm$36.0\%} & \textcolor{Purple}{8.3$\pm$24.9\%} \\
      & LR     & \textcolor{blue}{97.5\%} & \textcolor{blue}{96.4\%} & \textcolor{blue}{96.9\%} & \textcolor{Brown}{98.9\%} & \textcolor{Brown}{97.8\%} & \textcolor{Brown}{99.7\%} & \textcolor{Purple}{29.9$\pm$22.4\%} & \textcolor{Purple}{24.1$\pm$47.2\%} & \textcolor{Purple}{36.4$\pm$55.0\%} \\
      & $k$-NN        & \textcolor{blue}{98.9\%} & \textcolor{blue}{98.9\%} & \textcolor{blue}{98.9\%} & \textcolor{Brown}{99.1\%} & \textcolor{Brown}{98.0\%} & \textcolor{Brown}{99.7\%} & \textcolor{Purple}{17.2$\pm$19.7\%} & \textcolor{Purple}{11.1$\pm$36.4\%} & \textcolor{Purple}{7.0$\pm$25.1\%} \\
      & MLP           & \textcolor{blue}{91.9\%} & \textcolor{blue}{95.0\%} & \textcolor{blue}{93.4\%} & \textcolor{Brown}{99.2\%} & \textcolor{Brown}{98.1\%} & \textcolor{Brown}{99.7\%} & \textcolor{Purple}{16.7$\pm$17.7\%} & \textcolor{Purple}{10.7$\pm$35.4\%} & \textcolor{Purple}{11.2$\pm$29.4\%} \\

    \bottomrule
  \end{tabular}
  }
\end{table*}

\subsubsection{Platform Classification} 
For this task, we report standard metrics including precision, recall, and macro F1. Our prototype achieved high accuracy and macro F1 scores (\ie above 99\%) in classifying streaming flows of the three included platforms, demonstrating strong performance in classifying media streaming flows belonging to the three known platforms seen during training stage or irrelevant applications. The precision for classifying conferencing flows from all three platforms are above 99\%, indicating non-conferencing streaming flows are rarely identified as conferencing flows, and the platforms are almost always correctly labeled. As further discussed in Appendix~\S\ref{appendix:genericClassificationMethod}, our method that uses well articulated attributes from the first $N$ (\ie 4) STUN packets of each streaming flow outperforms prior generic flow classification methods.

\subsubsection{Media Channel Identification and QoE Metrics Inference}\label{subsubsec:eval}
\begin{figure}[t!]
\begin{subfigure}[t]{0.3\columnwidth}
\centering
\includegraphics[width=\linewidth]{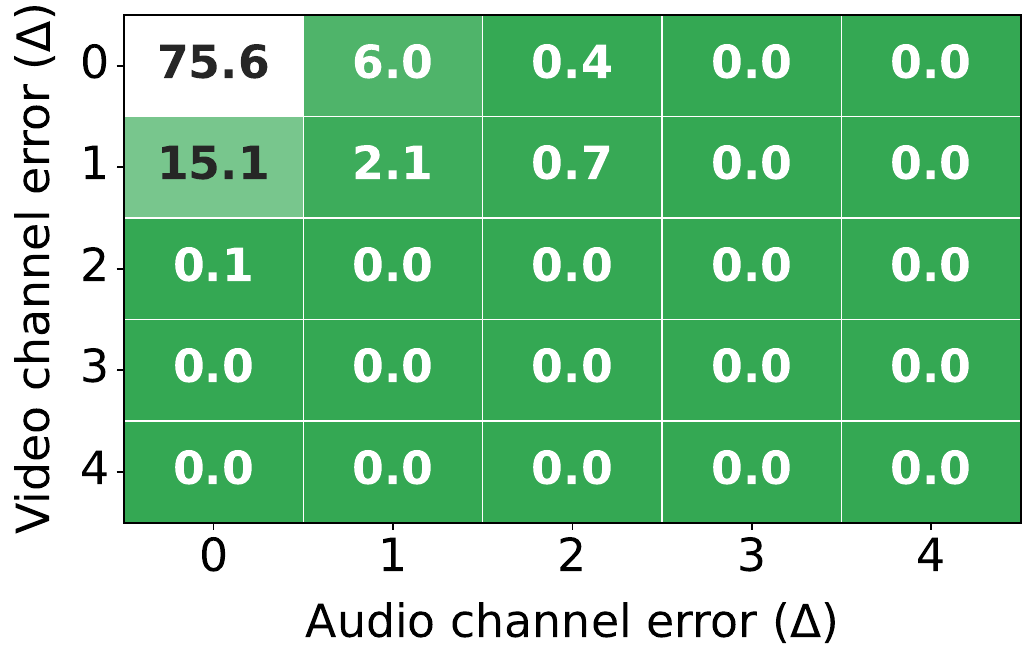}
\caption{Meet.}
\label{fig:meet_num_media_error}
\end{subfigure}
\begin{subfigure}[t]{0.3\columnwidth}
\includegraphics[width=\linewidth]{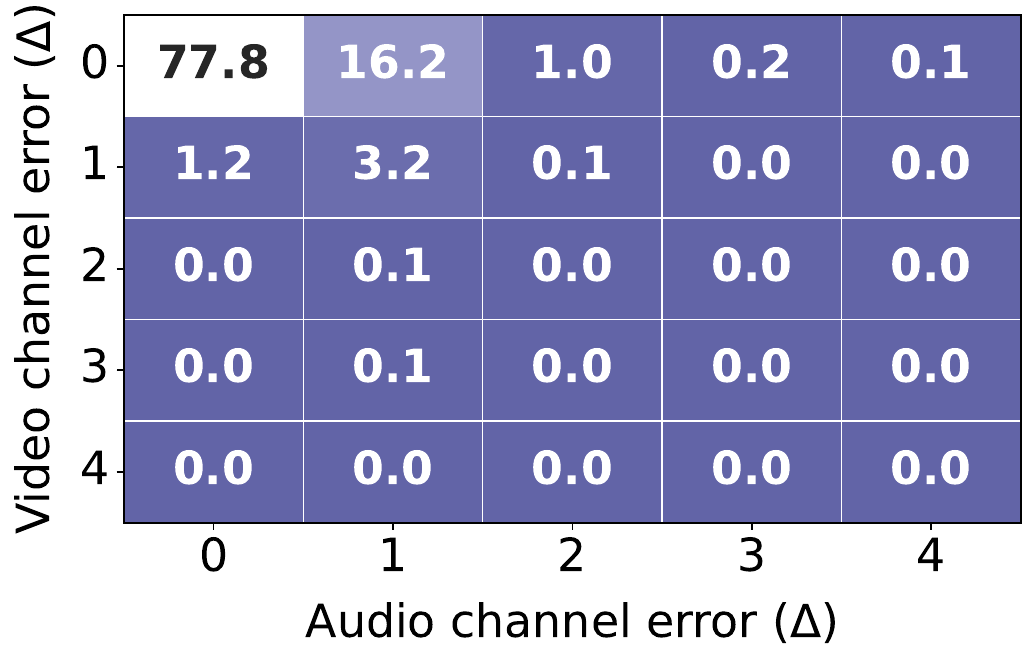}
\caption{Teams.}
\label{fig:teams_num_media_error}
\end{subfigure}
\begin{subfigure}[t]{0.3\columnwidth}
\includegraphics[width=\linewidth]{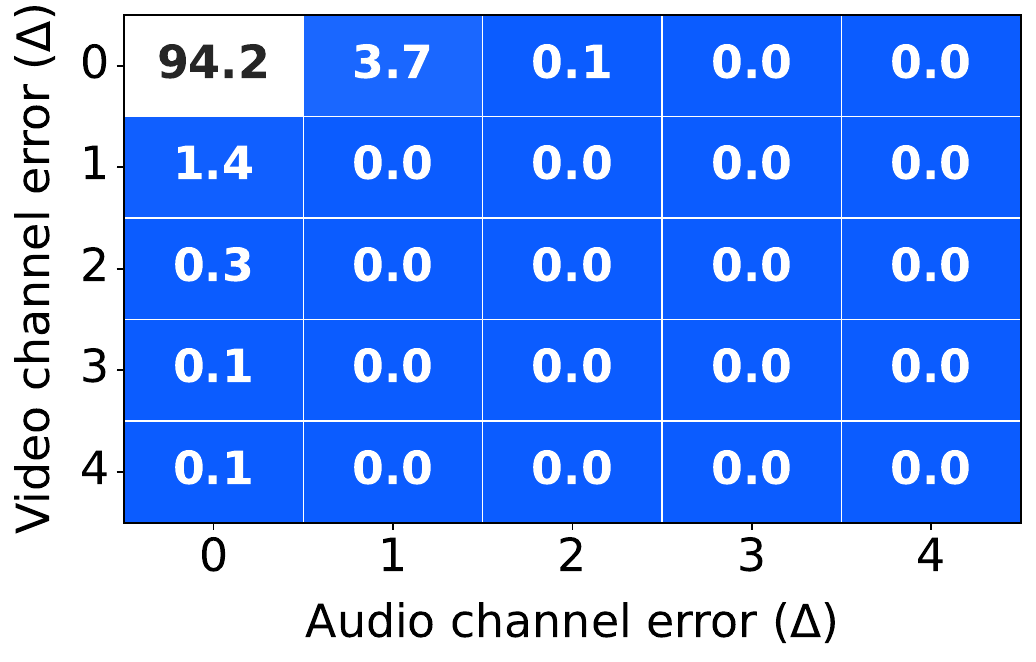}
\caption{Zoom.}
\label{fig:zoom_num_media_error}
\end{subfigure}
\vspace{-4mm}
\caption{The number of media channel identification errors in a streaming flow for (a) Google Meet, (b) MS Teams and (c) Zoom per one-second interval.}
\label{fig:num_media_error}
\vspace{-4mm}
\end{figure}

For each classified real-time streaming flow belonging to a known conferencing platform, our system continuously identifies video, audio, and non-media (\ie control packets without video or audio) channels on a per-second basis, the performance of which is described by macro F1 scores in Table~\ref{tab:results_combined_new}. Across the per-second intervals of the testing sessions, our system demonstrates strong performance on all three platforms with macro F1 scores exceeding 90\% as reported in the ``Media Channel Ident.'' columns of Table~\ref{tab:results_combined_new} with the respective values color-coded as brown.
Noting that as discussed in \S\ref{subsec:labDataset}, all test sessions contain events including participants joining, leaving and toggling video and audio, so the inference intervals reported in Table~\ref{tab:results_combined_new} have already considered these realistic changes.
As shown in Fig.~\ref{fig:num_media_error}, we analyze the number of channels per flow that are incorrectly identified and observe that the majority of errors are minor. Specifically, 98.8\%, and 98.4\% and 99.3\%, of the testing intervals for Meet, Teams, and Zoom, respectively, involve the misidentification of at most only a single video and audio channel. Cases with more than two misidentified channels are rare. 

For each identified media channel, the media quality metrics, namely frame rate and resolution for video, or audio coverage ratio for audio, are estimated on a per-second basis. {In Table~\ref{tab:results_combined_new}, we report the mean absolute percentage error (MAPE) values with their standard deviations among all counted intervals, which are color-coded in purple.} Our system achieved highly accurate inference for all three QoE metrics. 

\textbf{Comparison with Baselines:} We compare our set prediction model against straightforward extensions of prior methods on two-participant meetings that use standard ML classifiers to produce fixed order outputs on the two objectives in identifying media channels and estimating their respective QoE metrics. The results are shown in Table~\ref{tab:results_combined_new}. The baseline classifiers are developed on a fixed set of volumetric statistics computed over the same one-second interval as used in prior work \cite{no_app_layer, cisco_media_detection_video_qoe_encryption, video_qoe_encrypted_whatsapp}. 
To ensure fair comparisons, these baseline methods used training and testing datasets that are identical to those used by our inference models. For consistency, the hyperparameters of baseline methods are tuned and selected for the combinations achieving the best macro F1 scores.
As shown in Table~\ref{tab:results_combined_new}, the baselines perform comparably to our method on media channel identification, but fall short on QoE metric estimation that exhibit complex packet cluster profiles and cannot be precisely captured using aggregated volumetric attributes on a fixed output array. Our set prediction model methodologically avoids the problem by matching unfixed order of packet clusters than using aggregated attributes on fixed output arrays, resulting in consistently better QoE estimation across all three platforms.

\textbf{Additional Evaluation Results:} In Appendix~\S\ref{appendix:additionalEval}, we provide evaluation results that demonstrate various performance aspects of our method comparing with other methods, including generic flow classification methods for platform classification (\S\ref{appendix:genericClassificationMethod}), prior encryption-agnostic video conferencing traffic analysis methods for estimating video frame rate in two-participant sessions (\S\ref{appendix:prior_work_comparison}), ablation options for the transformer-based set prediction design and the joint learning objective for channel identification and QoE estimation (\S\ref{appendix:ablation}), and generalization across various factors (\S\ref{appendix:generalization}).

\subsubsection{Impact of the Number of Participants}\label{subsubsec:impactParticipant}

\begin{wraptable}{l}{0.56\columnwidth}
\vspace{-4mm}
  \centering
  \small
  \caption{Evaluation of our channel identification and QoE metrics measurement module for sessions with different number of attendees \#N.}
    \vspace{-3mm}
  \label{tab:provider_participants_results}
  \setlength{\tabcolsep}{3pt}
  \resizebox{\linewidth}{!}{%
  \begin{tabular}{ll ccccc}
    \toprule
    & \textbf{\#N} & \textbf{Accur. (\%)} & \textbf{F1 (\%)} & \textbf{PPF (MAPE)} & \textbf{FPS (MAPE)} & \textbf{ACR (MAPE)} \\
    \midrule

    \multirow{4}{*}{\textbf{Meet}}
      & 2 & 95.15 & 95.04 & 4.14$\pm$1.51\% & 5.17$\pm$3.34\% & 3.05$\pm$0.72\% \\
      & 3 & 98.10 & 97.01 & 7.03$\pm$3.94\% & 8.58$\pm$4.15\% & 5.23$\pm$1.35\% \\
      & 4 & 95.55 & 94.39 & 8.24$\pm$4.05\% & 9.36$\pm$4.28\% & 3.54$\pm$0.54\% \\
      & 5 & 93.08 & 92.18 & 7.48$\pm$3.97\% & 8.53$\pm$3.83\% & 4.17$\pm$0.48\% \\
    \midrule

    \multirow{4}{*}{\textbf{Teams}}
      & 2 & 97.22 & 90.35 & 8.82$\pm$3.95\% & 7.64$\pm$1.95\% & 2.02$\pm$0.53\% \\
      & 3 & 96.29 & 89.39 & 5.08$\pm$2.26\% & 5.90$\pm$2.71\% & 3.62$\pm$3.97\% \\
      & 4 & 95.01 & 89.02 & 6.10$\pm$2.15\% & 8.20$\pm$2.13\% & 4.27$\pm$3.32\% \\
      & 5 & 96.29 & 89.54 & 7.77$\pm$3.63\% & 7.66$\pm$3.54\% & 4.75$\pm$1.23\% \\
    \midrule

    \multirow{4}{*}{\textbf{Zoom}}
      & 2 & 99.52 & 97.82 & 4.22$\pm$0.75\% & 4.01$\pm$2.13\% & 2.26$\pm$0.51\% \\
      & 3 & 99.38 & 99.10 & 4.03$\pm$0.61\% & 4.30$\pm$3.19\% & 2.55$\pm$0.32\% \\
      & 4 & 99.40 & 99.30 & 5.65$\pm$0.99\% & 5.48$\pm$2.21\% & 1.75$\pm$0.26\% \\
      & 5 & 98.07 & 95.11 & 6.23$\pm$1.20\% & 5.24$\pm$3.15\% & 2.72$\pm$0.45\% \\
    \bottomrule
  \end{tabular}
  }
  \vspace{-4mm}
\end{wraptable}

Prior volumetric-based network traffic analysis methods for video conferencing applications are primarily applicable to two-participant meetings, which have at most one single video and one single audio channel with distinctive packet profiles at flow level. Our system addresses this limitation by employing a transformer-based set prediction model to distinguish packet groups (\ie media channels) with non-deterministic boundaries.
To further understand the performance of our method for conferencing sessions with more than two participants, we break down the performance metrics by the number of participants, ranging from two to five, as shown in Table~\ref{tab:provider_participants_results}. 
It is evident from the table that our method achieves strong inference performance not only for two-participant scenarios but also for the most complex five-participant sessions in our dataset. This robustness is attributed to the transformer-based set prediction model, which is capable of recognizing and enumerating unbounded patterns without being noticeably biased by the limited number of participants present in the training dataset.
In \S\ref{subsec:streamingContext}, we will demonstrate that our method can reliably detect larger numbers (\eg 10) of concurrently active video and audio channels within a single streaming flow, well beyond the scale captured in our training dataset.

\section{Measuring Video Conferencing in a Large University Campus}\label{sec:CampusDeployment}

As an in-the-wild measurement study, we operate our prototype on commodity hardware, including an Intel Tofino 2 programmable switch for packet filtering and distribution, an Ubuntu server equipped with dual processor 16-core Intel Xeon 2.10GHz CPU, 64GB RAM, and two 10Gbps NICs for packet processing, and an AI inference device configured with NVIDIA GeForce RTX 4070 GPU, Intel Core i7-13700HX CPU and 32GB RAM. The packet processing modules implemented using DPDK framework on the server produce per-flow attributes and packet vectors, which are continuously published to a NATS messaging channel for the inference models to subscribe.
Guided by our ethics approval (Appendix~\S\ref{appendix:ethics}), we discuss our measurement results from a four-month deployment (\S\ref{subsec:deploymentOverview}) that covers insights into streaming contexts (\S\ref{subsec:streamingContext}) and media quality (\S\ref{subsec:userExperience}).

\subsection{Overall Usage across Platforms}\label{subsec:deploymentOverview}
We report measured insights into video conferencing sessions on three major platforms (Meet, Teams, and Zoom) during work hours (9am to 5pm) over a four-month period from 18 Nov 2025 to 20 Mar 2026. In total, 1.022M media streaming flows across the three platforms that streamed 634TB of data corresponding to 534.94K hours of video conferencing activity are classified.

\begin{figure}[t!]
    \centering
    \begin{subfigure}[t]{0.28\columnwidth}
        \centering
        \includegraphics[width=\linewidth]{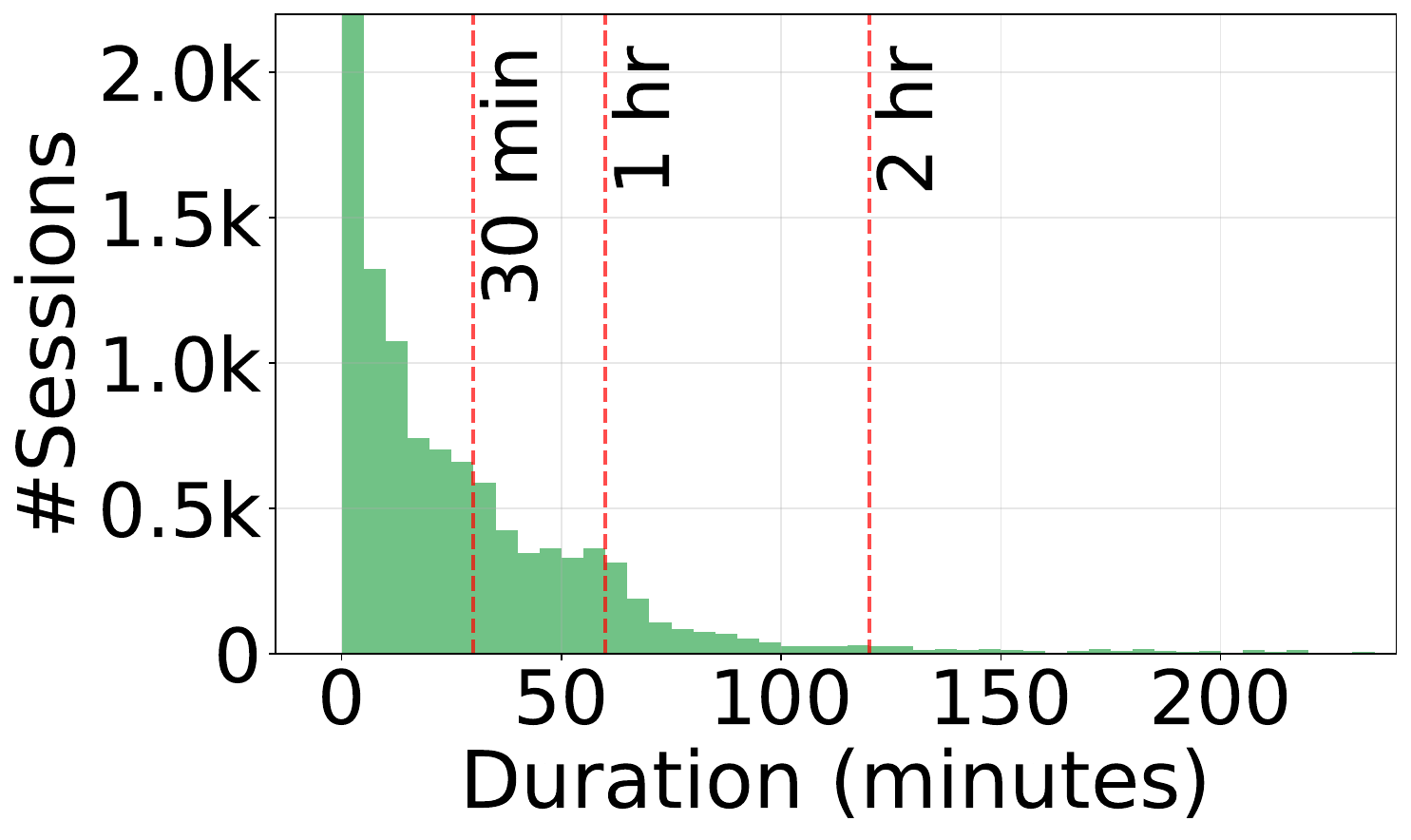}
        \caption{Durations -- Meet.}
        \label{fig:deployment_meet_session_duration}
    \end{subfigure}
    \begin{subfigure}[t]{0.65\columnwidth}
        \centering
        \includegraphics[width=\linewidth]{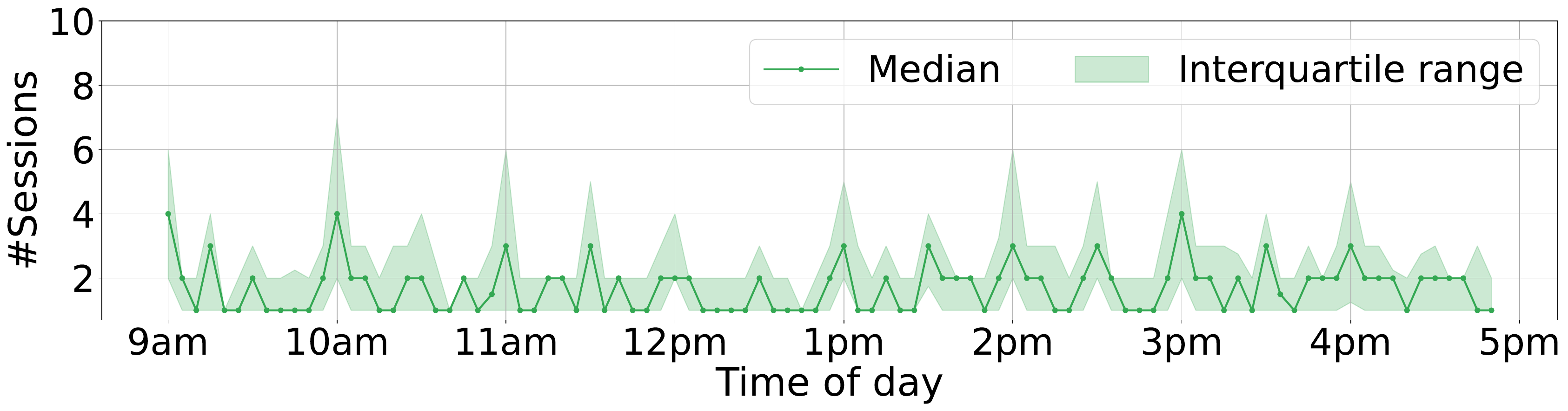}
        \caption{Active sessions -- Meet.}
        \label{fig:deployment_meet_session_period}
    \end{subfigure}
    
    \vspace{2mm}
    
    \begin{subfigure}[t]{0.28\columnwidth}
        \centering
        \includegraphics[width=\linewidth]{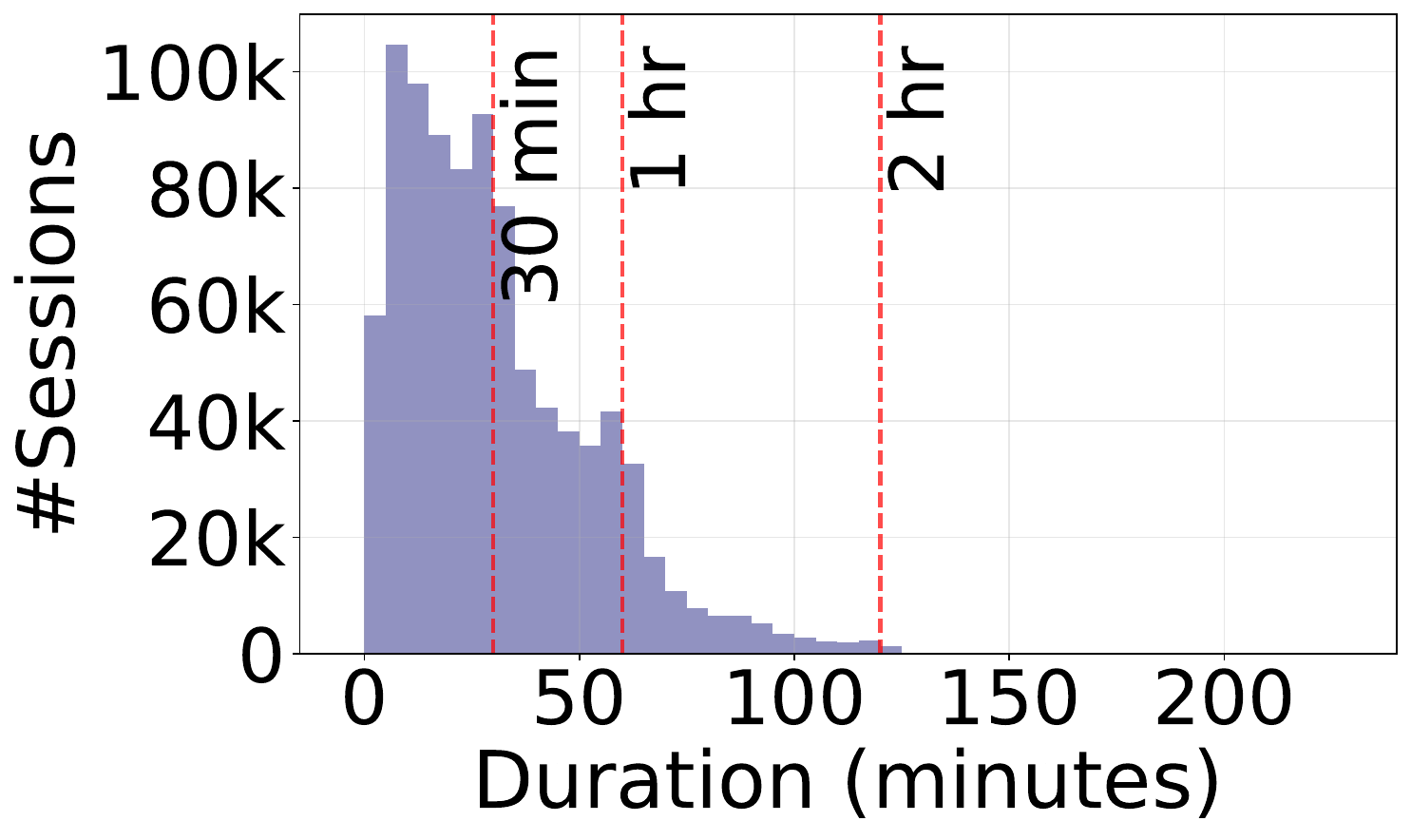}
        \caption{Durations -- Teams.}
        \label{fig:deployment_teams_session_duration}
    \end{subfigure}
    \begin{subfigure}[t]{0.65\columnwidth}
        \centering
        \includegraphics[width=\linewidth]{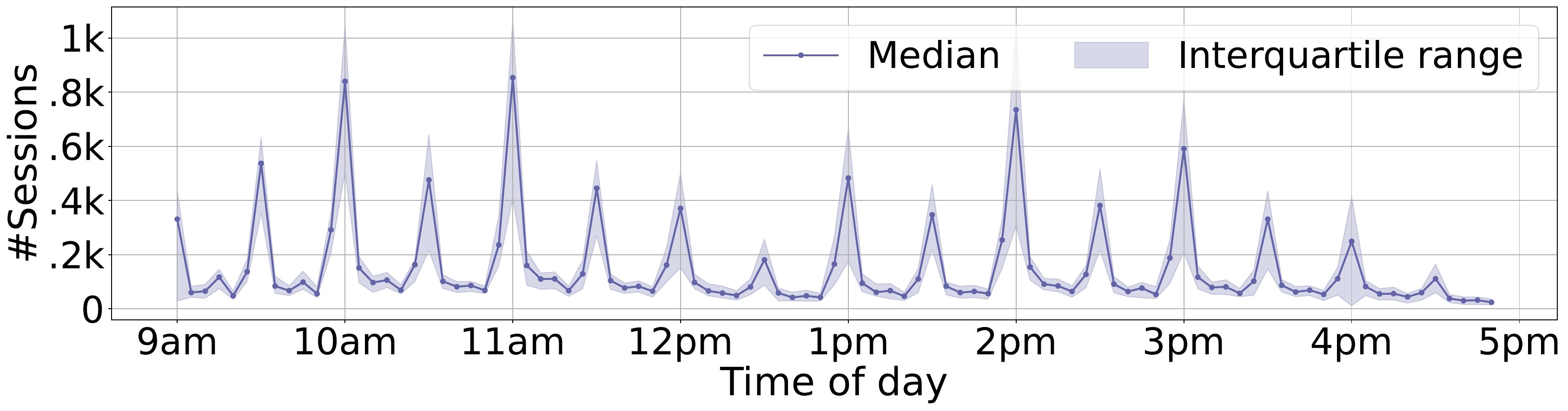}
        \caption{Active sessions -- Teams.}
        \label{fig:deployment_teams_session_period}
    \end{subfigure}
    \vspace{2mm}
    \begin{subfigure}[t]{0.28\columnwidth}
        \centering
        \includegraphics[width=\linewidth]{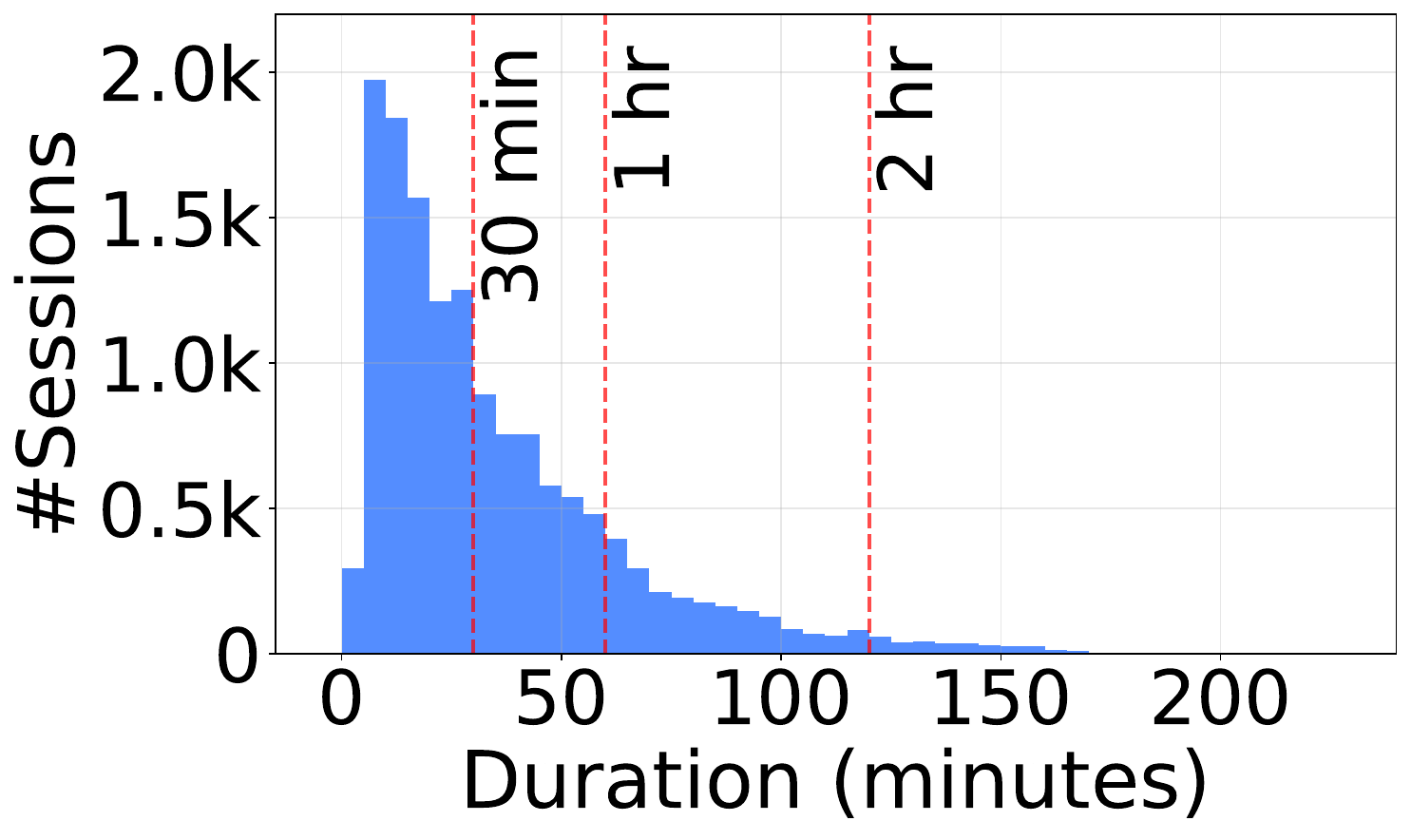}
        \caption{Durations -- Zoom.}
        \label{fig:deployment_zoom_session_duration}
    \end{subfigure}
    \begin{subfigure}[t]{0.65\columnwidth}
        \centering
        \includegraphics[width=\linewidth]{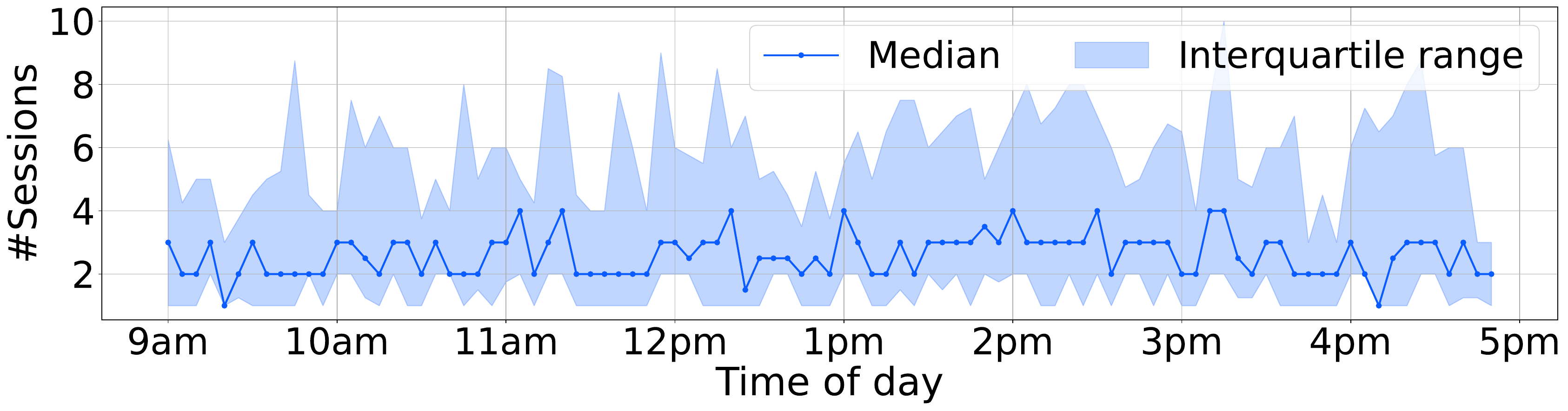}
        \caption{Active sessions -- Zoom.}
        \label{fig:deployment_zoom_session_period}
    \end{subfigure}
    \caption{Comparison of session durations and active sessions across platforms.}
\label{fig:deployment_sessions_duration_and_periods}
\vspace{-3mm}
\end{figure}

\textbf{Platform popularity and session durations:} Many enterprises including our university use Microsoft Teams as their official conferencing platform. This is consistent with our results, which show that the number of sessions on Teams accounts for over 96\% of all video conferencing activities, while the other two platforms (Meet and Zoom) are also used by staff and students contributing to equally minor fractions compared to Teams in terms of their number of sessions.
The durations of video conferencing sessions on the three platforms are shown as histograms in Fig.~\ref{fig:deployment_meet_session_duration}, \ref{fig:deployment_teams_session_duration} and  \ref{fig:deployment_zoom_session_duration} for Meet, Teams, and Zoom, respectively. Clearly, almost all conferencing sessions on our campus last less than two hours with very few exceptions observed on Meet extending to up to four hours. Meet and Zoom meetings are predominantly short with less than 15 minutes, whereas Teams sessions exhibit two dominant duration cutoffs at 30 minutes and 1 hour.

\textbf{Periodicity in concurrently active sessions:} In addition to overall usage statistics, visibility into periodicity is important for network and IT operators in capacity planning. We show the number of concurrently active sessions per five-minute interval during work hours on workdays in Fig.~\ref{fig:deployment_sessions_duration_and_periods} that reports the median values and interquartile ranges. Meet and Zoom, which are used more casually on campus, do not exhibit clear patterns, as indicated by their seemingly irregular median values and large interquartile ranges. In contrast, despite the high number of concurrently active sessions, Teams (Fig.~\ref{fig:deployment_teams_session_period}) shows strong (\ie predictable) half-hour periodicity with very narrow interquartile ranges. In addition, peak hours are observed at 10am, 11am, 2pm, and 3pm, which aligns with typical university timetables.

\begin{figure}[t!]
    \centering
    \begin{subfigure}[t]{0.28\columnwidth}
        \centering
        \includegraphics[width=\linewidth]{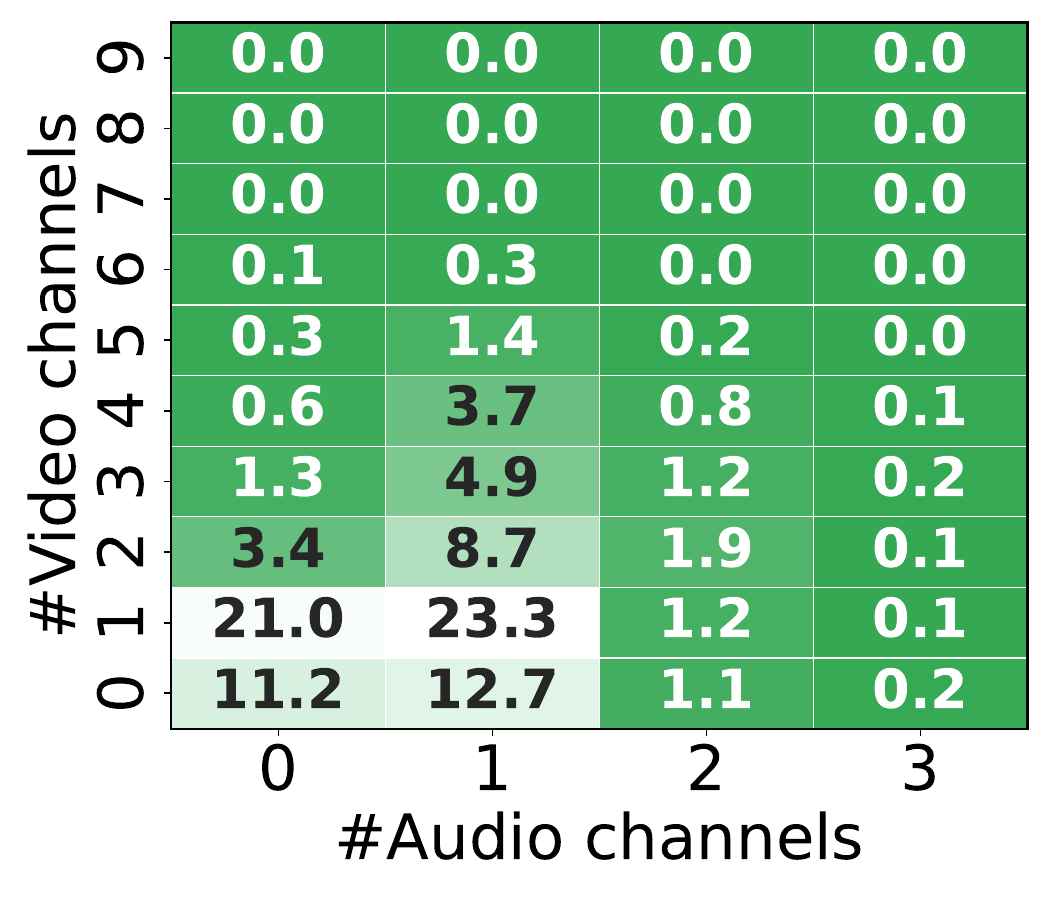}
        \caption{Meet.}
        \label{fig:meet_dep_chan_dist}
    \end{subfigure}
    \begin{subfigure}[t]{0.28\columnwidth}
        \centering
        \includegraphics[width=\linewidth]{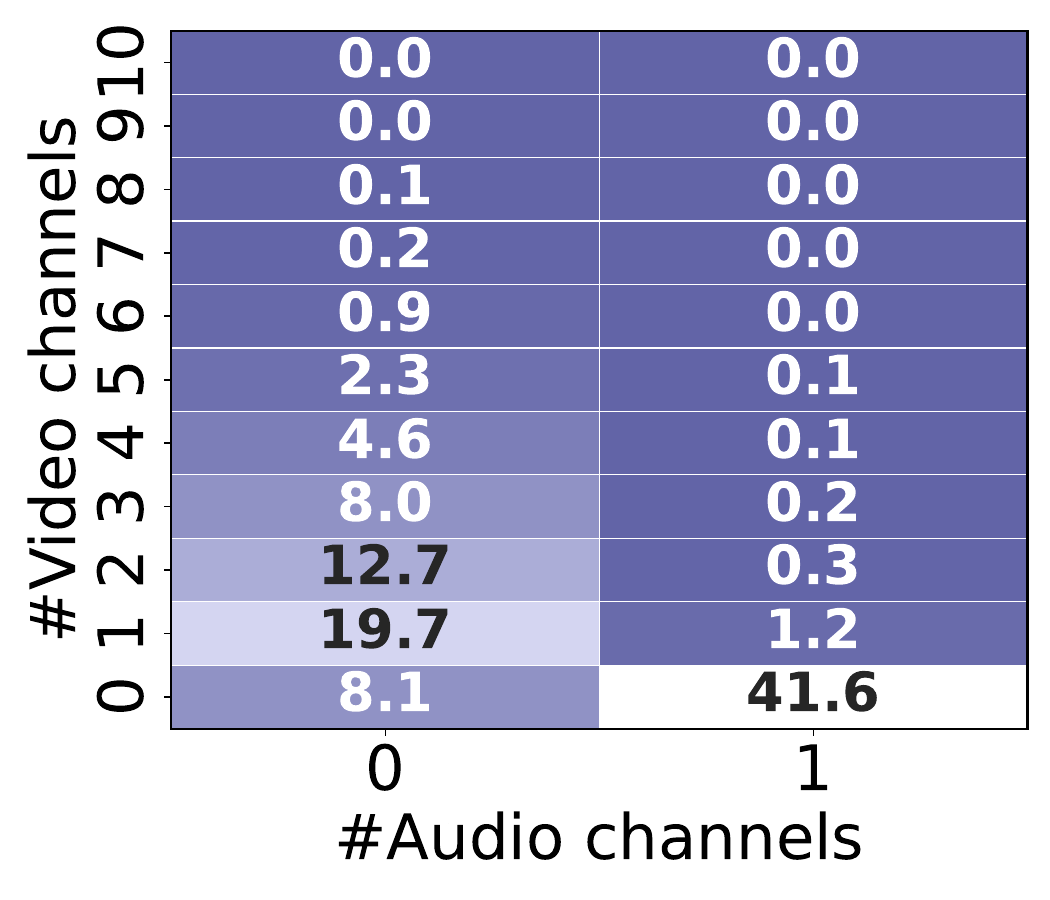}
        \caption{Teams.}
        \label{fig:teams_dep_chan_dist}
    \end{subfigure}
    \begin{subfigure}[t]{0.28\columnwidth}
        \centering
        \includegraphics[width=\linewidth]{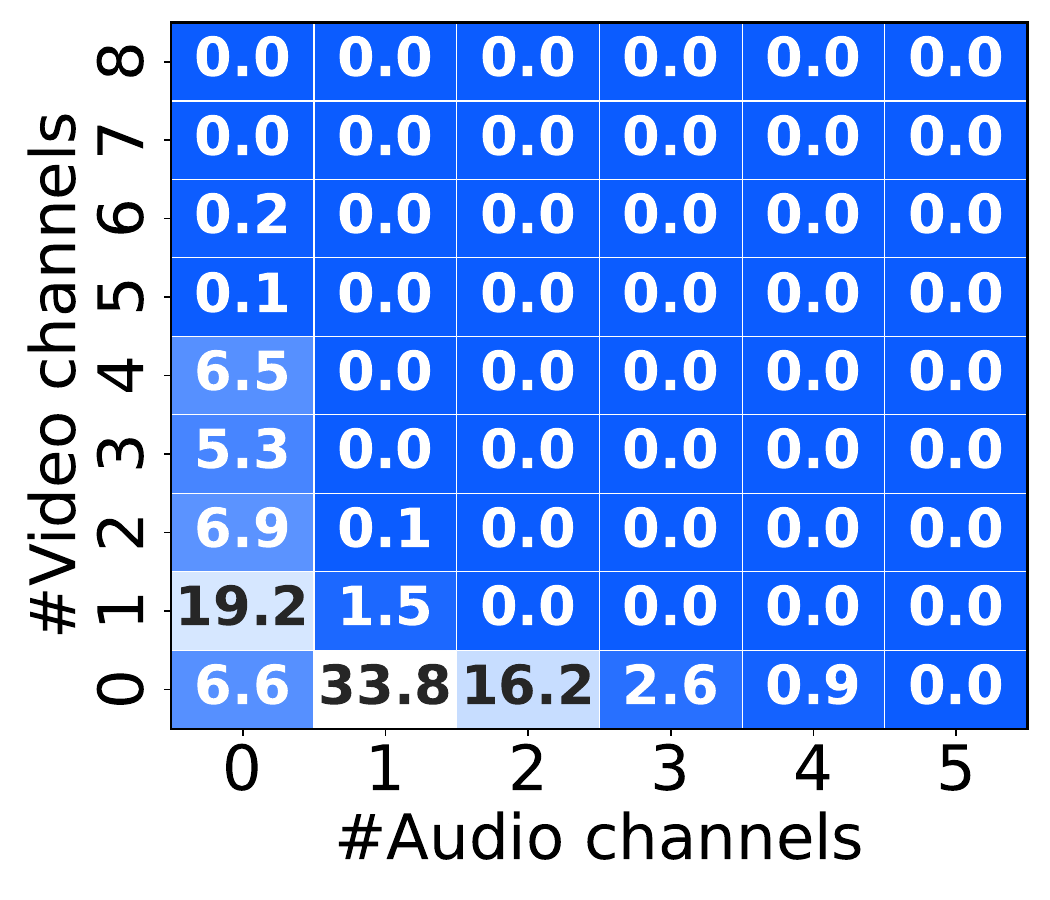}
        \caption{Zoom.}
        \label{fig:zoom_dep_chan_dist}
    \end{subfigure}
    \vspace{-3mm}
    \caption{Distribution of the numbers of concurrently active video and audio channels per streaming flow measured every second. The value in each cell indicates the number of 1-second intervals for the cell as a percentage of all measured intervals.}
    \label{fig:dep_chan_dist}
    \vspace{-4mm}
\end{figure}

\subsection{Media Streaming Channels}\label{subsec:streamingContext}
Our system identifies every video and audio channel multiplexed in a real-time conference streaming flow as the prerequisite for channel-level media quality measurement, which is the first in the literature. Before diving into the measured media quality in \S\ref{subsec:userExperience}, as a curiosity-driven analysis, we now discuss our empirically observed difference in multiplexing video and audio channels into streaming flows by the three conferencing platforms.

Each streaming flow can carry multiple video and/or audio channels, depending on the number and status of meeting participants and platform-specific implementations. For example, based on our ground-truth analysis in \S\ref{sec:traffic_characteristics}, Microsoft Teams uses one video channel per participant with video or screen sharing enabled, but only a single audio channel for all participants. In contrast, Meet and Zoom multiplex audio streams from different participants.

In our collected results, each data point corresponds to a one-second interval of a streaming flow. We compute the number of data points for each possible combination of video and audio channels and report their percentage values rounded to one decimal place in Fig.~\ref{fig:dep_chan_dist} for the three platforms. Note that value ``0.0'' indicates a very small fraction below 0.05\% rather than an absolute zero.

Apart from intervals (less than 10\%) with an idle status with zero active video and audio channel when no participant speaks or turns on a camera or screen sharing during that second, approximately half of the meeting intervals across all three platforms involve one or zero participants, as indicated by the percentage values in Fig.~\ref{fig:dep_chan_dist} for cells with one or zero video channels. Unsurprisingly, our measurement results show that Teams sessions can have up to 10 active video channels (\ie participants with video enabled), reflecting its professional use in large meetings. Meet and Zoom sessions, both have up to 8 active video channels corresponding to participants with video or screen sharing enabled.

\subsection{Media Quality at Channel Level}\label{subsec:userExperience}

With video and/or audio channels multiplexed within a streaming flow being identified, our system is able to precisely measure the corresponding video and audio quality, particularly for streaming flows with complex contexts, such as those carrying more than one active video channel \ie meetings with more than two participants turning on video or screen sharing simultaneously.

\begin{figure}[t!]
\centering
\begin{subfigure}{0.9\columnwidth}
    \centering
    \includegraphics[width=\linewidth]{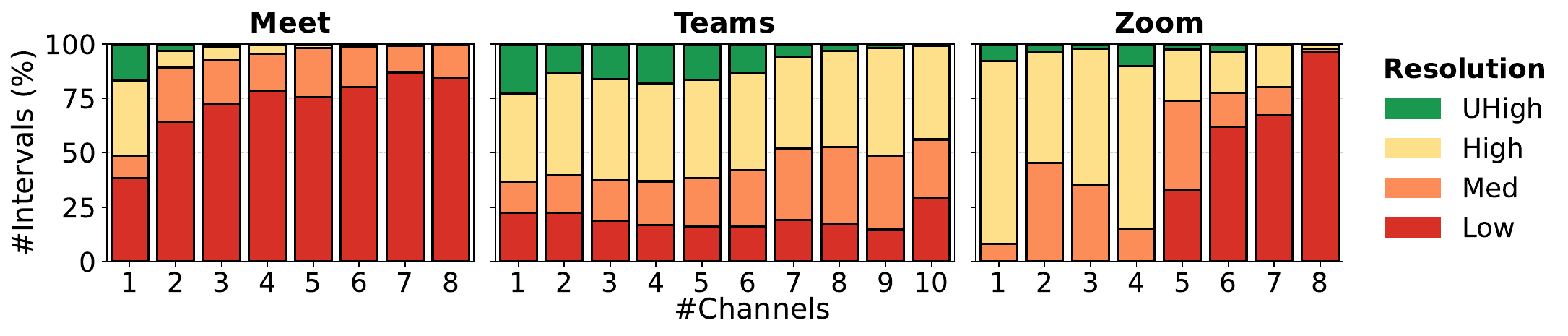}
    \caption{Resolution.}
    \label{fig:dep_res_chan}
\end{subfigure}
\begin{subfigure}{0.9\columnwidth}
    \centering
    \includegraphics[width=\linewidth]{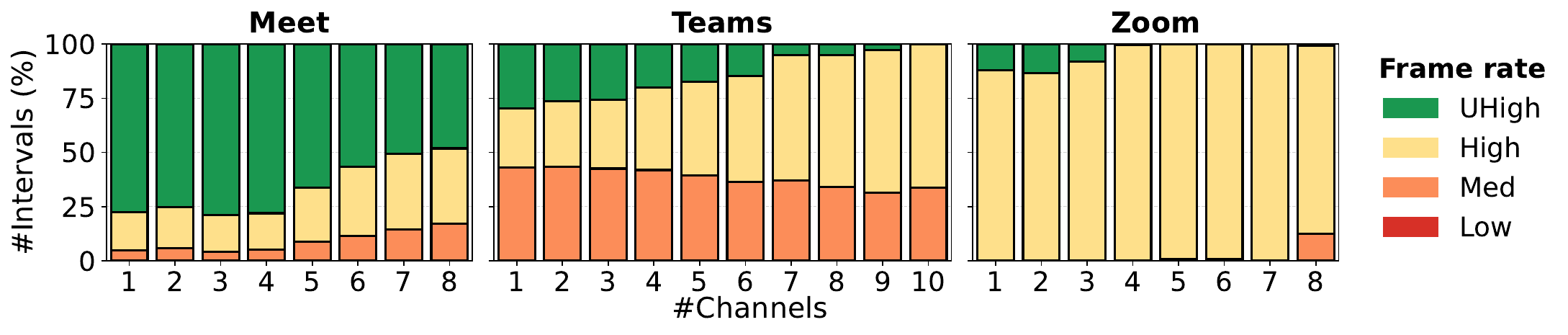}
    \caption{Frame rate.}
    \label{fig:dep_fps_chan}
\end{subfigure}
\begin{subfigure}{0.9\columnwidth}
    \centering
    \includegraphics[width=\linewidth]{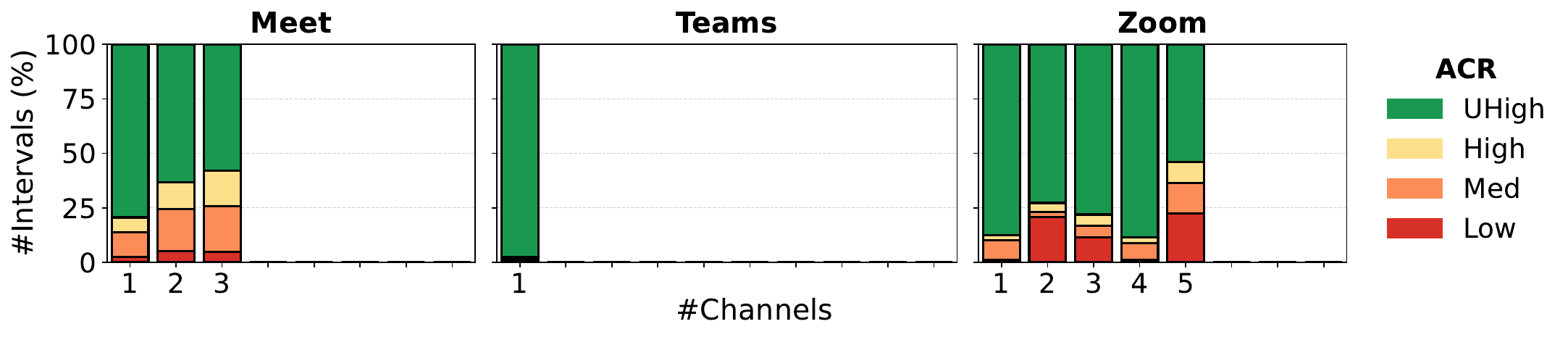}
    \caption{Audio coverage ratio.}
    \label{fig:dep_arc_chan}
\end{subfigure}
\vspace{-3mm}
\caption{Distributions of (a) video resolution, (b) frame rate and (c) audio coverage ratio with the numbers of concurrently active video/audio channels in the streaming flow on Meet, Teams and Zoom platforms.}
\label{fig:dep_chan_quality}
\vspace{-5mm}
\end{figure}

For simplicity, we map the raw values of each metric into four categorical levels ranging from ``Low'' to ``Ultra-high''. Specifically, for video resolution, 240p, 480p, 720p, and $\geq$1080p are mapped to ``Low'', ``Medium'', ``High'', and ``Ultra-high'', respectively. For frame rate, the four levels correspond to the ranges $[0,8]$FPS, $(8,15]$FPS, $(15,25]$FPS, and $(25,\infty)$FPS. The audio coverage ratio metric is similarly divided into four levels based on the absolute difference from the optimal value of 1, with ranges of $(0.4,\infty)$, $(0.2,0.4]$, $(0.1,0.2]$, and $[0,0.1]$ from ``Low'' to ``Ultra-high''.

We show the percentage distributions of categorical media quality for video and audio across all measured one-second intervals on the three platforms in Fig.~\ref{fig:dep_chan_quality}. The distributions are further broken down by the number of video or audio channels multiplexed within each streaming flow, which is uniquely enabled by our channel-level measurement.

One observation from our measurements that is generalizable to all three platforms is that multiplexing a larger number of channels of the same type within a conferencing streaming flow often corresponds to a lower likelihood of achieving ultra-high (green) media quality. As the number of channels increases, the green bars become shorter across all three metrics. 
Notably, this trend becomes very obvious for the video streaming quality of Zoom sessions. Specifically, most of the video resolutions are high or medium when the number of channels in a session is smaller than five, while the fraction of low quality sessions increase drastically when the number of channels increases. For the sessions with eight channels, almost all of them are with low video quality.

When comparing media quality across the three platforms, Teams outperforms the other two, with the majority (over 50\%) of its intervals exhibiting high or ultra-high video quality in both resolution and frame rate. Interestingly, as shown in Fig.~\ref{fig:dep_fps_chan}, the frame rate of Teams sessions is often lower when fewer video channels are active. When correlated with Fig.~\ref{fig:dep_res_chan}, this suggests that higher graphic resolutions are more preferred rather than frame rate by Teams in smaller meetings. In addition, the audio quality of Teams always delivered by a single audio channel is highly prioritized as indicated by the nearly full-height green bar in Fig.~\ref{fig:dep_arc_chan}.

\begin{figure}[t!]
    \centering
    
    \begin{subfigure}[t]{0.3\columnwidth}
        \centering
        \includegraphics[width=\linewidth]{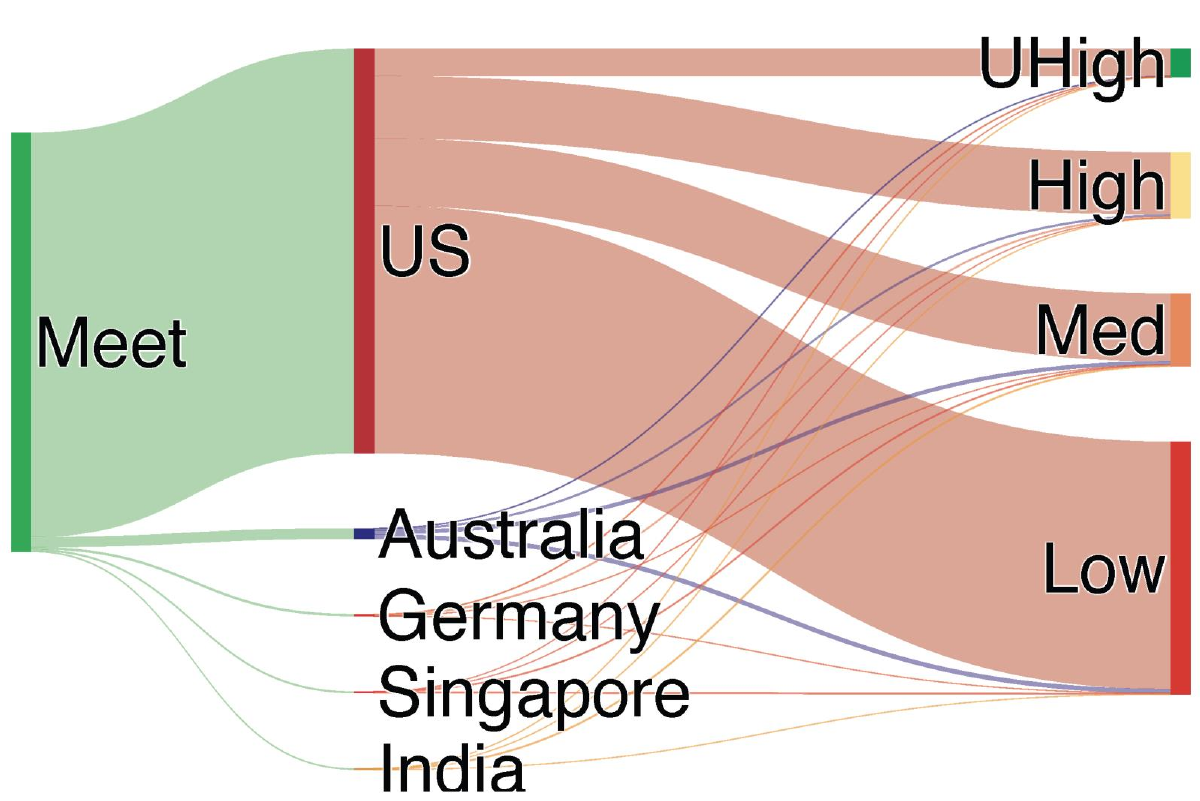}
        \caption{Meet}
        \label{fig:sankey_meet_res}
    \end{subfigure}
    \begin{subfigure}[t]{0.3\columnwidth}
        \centering
        \includegraphics[width=\linewidth]{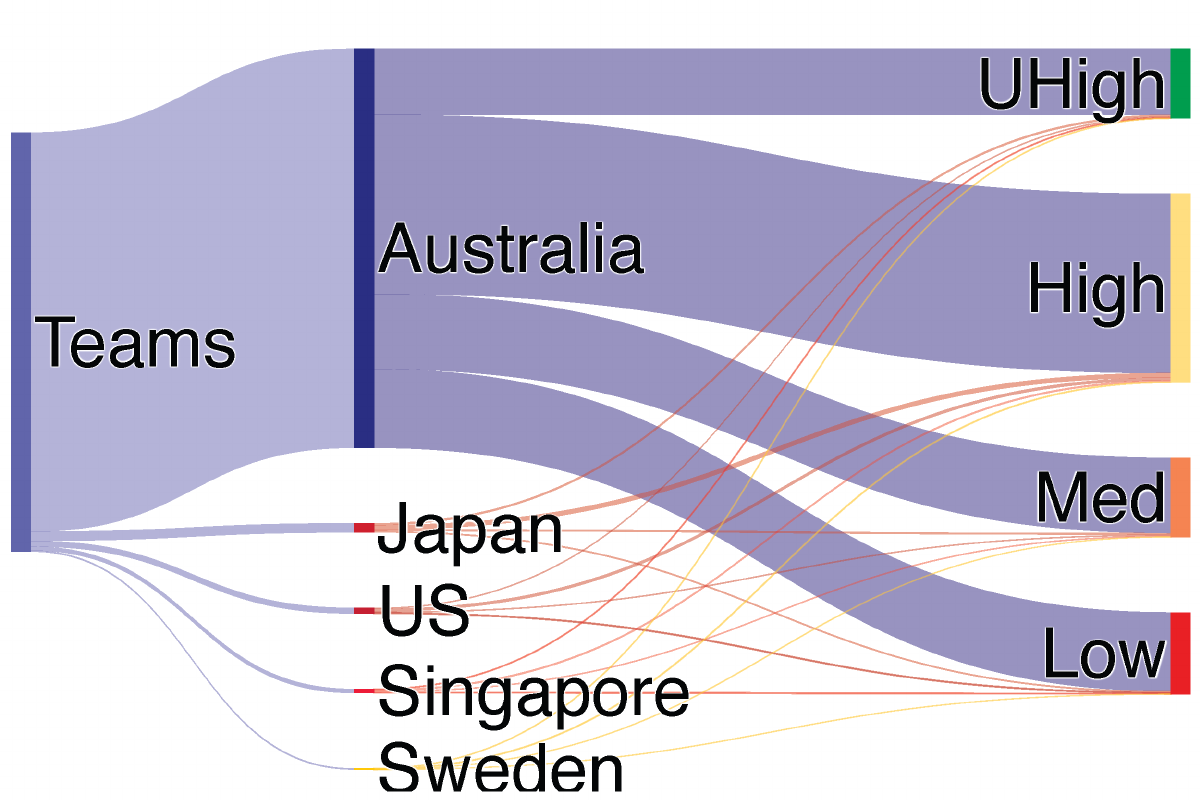}
        \caption{Teams}
        \label{fig:sankey_teams_res}
    \end{subfigure}
    \begin{subfigure}[t]{0.3\columnwidth}
        \centering
        \includegraphics[width=\linewidth]{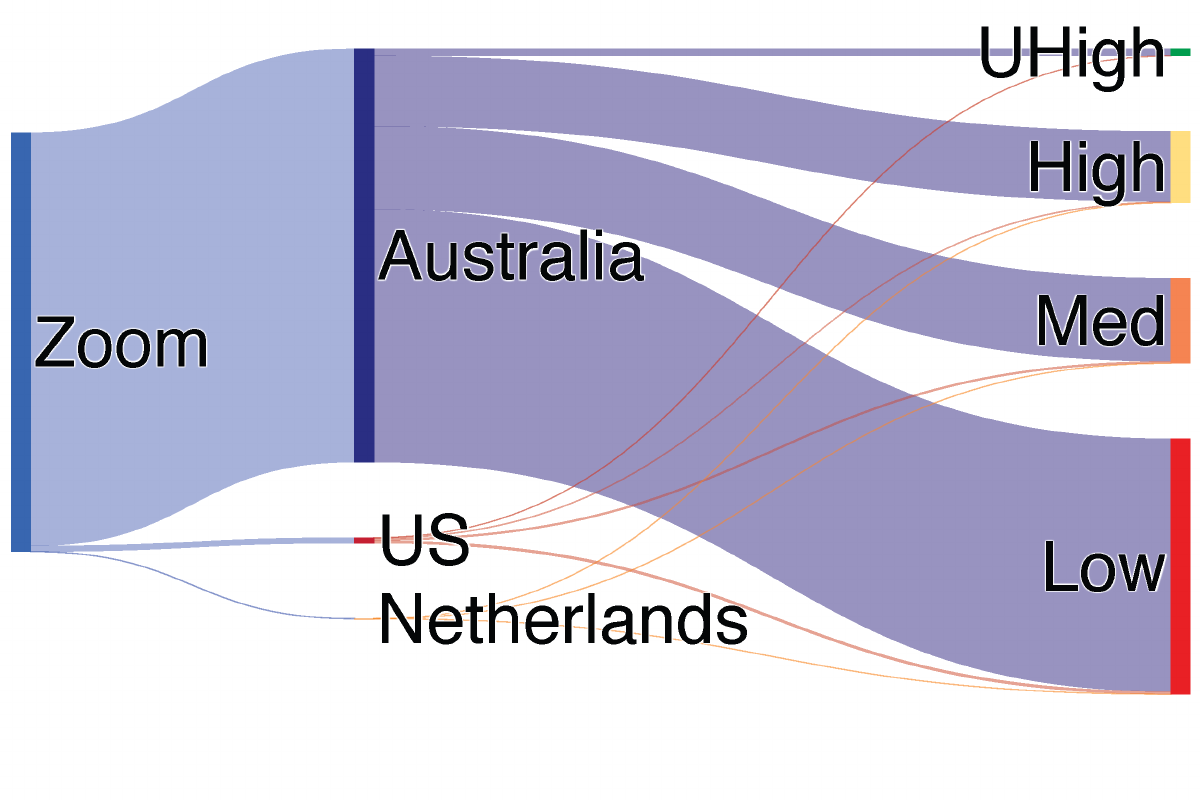}
        \caption{Zoom}
        \label{fig:sankey_zoom_res}
    \end{subfigure}
    \vspace{-3mm}
    \caption{Video resolution from servers in various countries.}
    \label{fig:sanky_res}
    \vspace{-5mm}
\end{figure}

\begin{figure}[t!]
    \centering
    \begin{subfigure}[t]{0.3\columnwidth}
        \centering
        \includegraphics[width=\linewidth]{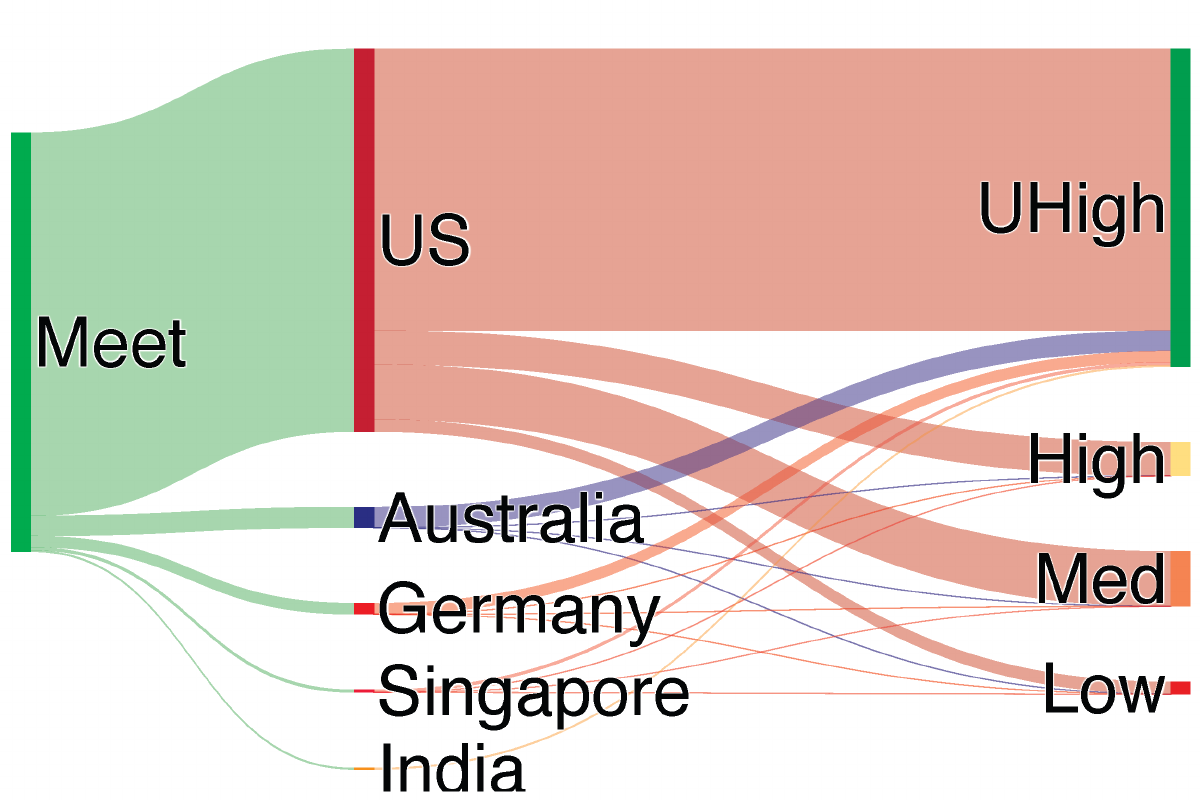}
        \caption{Meet}
        \label{fig:sankey_meet_acr}
    \end{subfigure}
    \begin{subfigure}[t]{0.3\columnwidth}
        \centering
        \includegraphics[width=\linewidth]{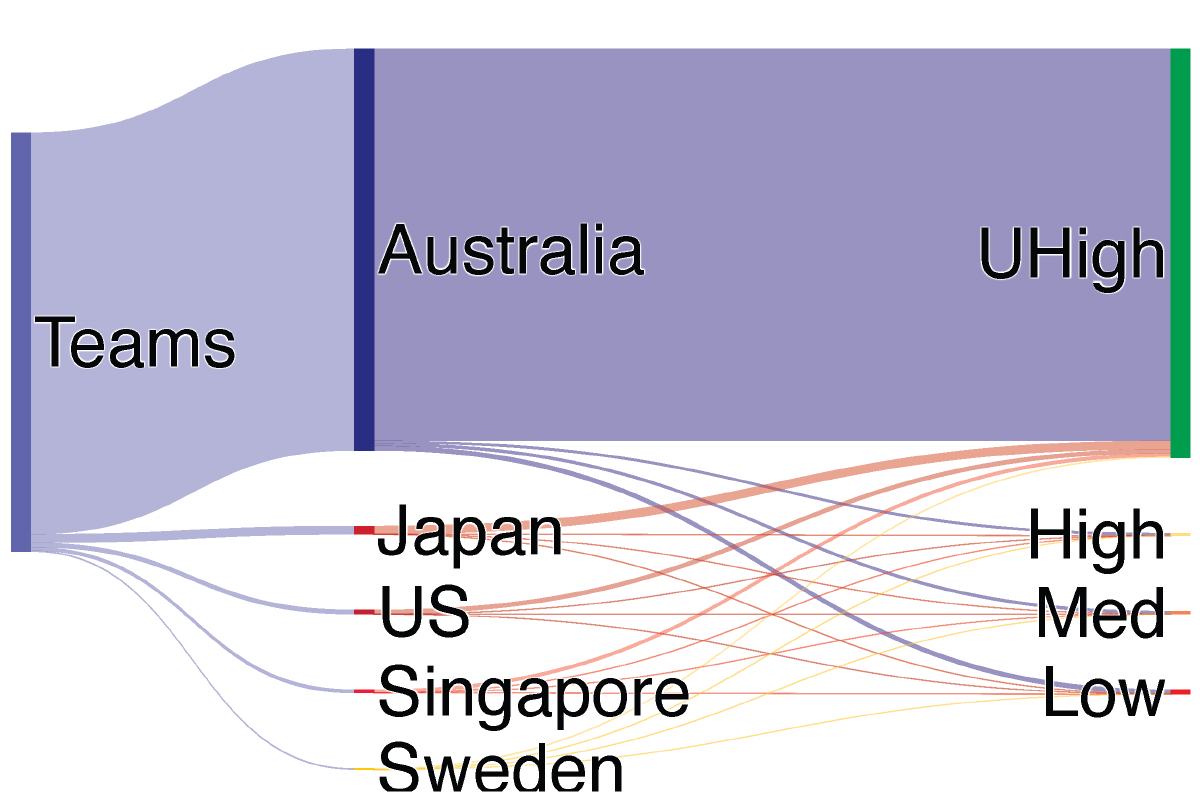}
        \caption{Teams}
        \label{fig:sankey_teams_acr}
    \end{subfigure}
    \begin{subfigure}[t]{0.3\columnwidth}
        \centering
        \includegraphics[width=\linewidth]{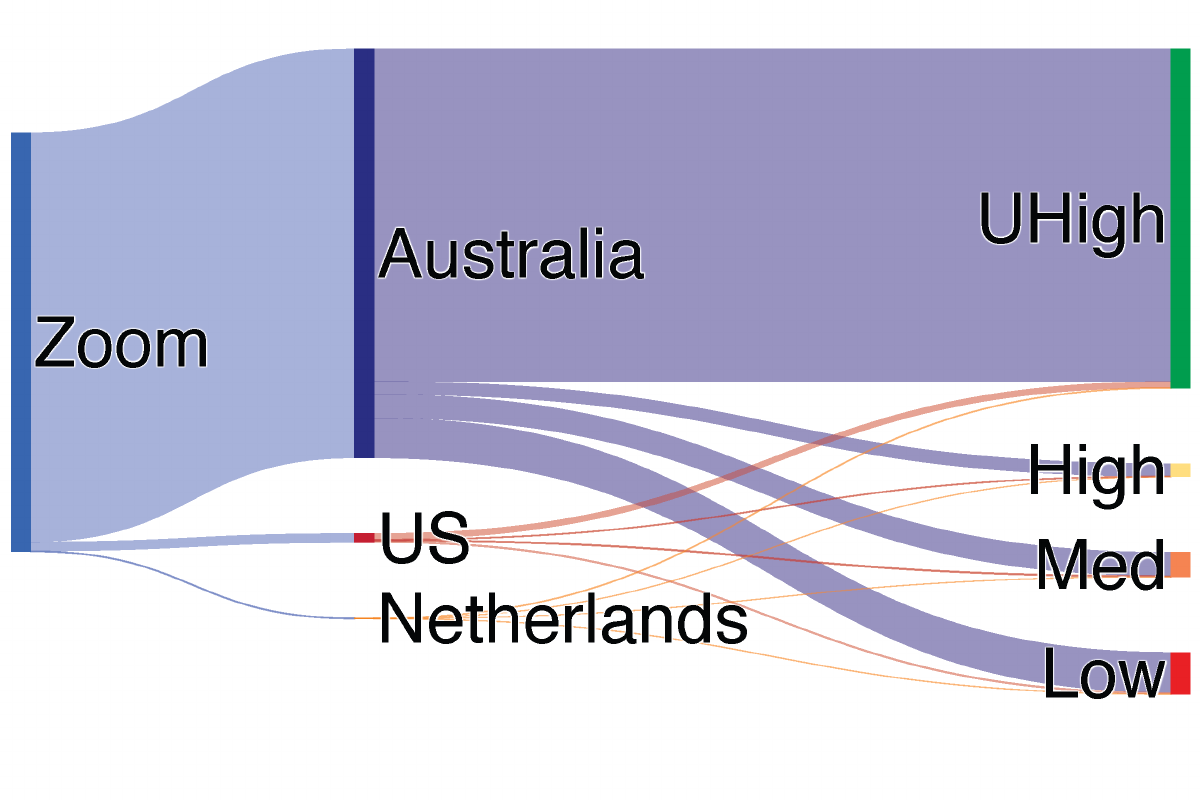}
        \caption{Zoom}
        \label{fig:sankey_zoom_acr}
    \end{subfigure}
    \vspace{-3mm}
    \caption{Audio quality (ACR) from servers in various countries.}
    \label{fig:sanky_acr}
    \vspace{-3mm}
\end{figure}

Our real-time measurement of media streaming quality in conferencing sessions provides precise visibility for network operators and organizational IT departments, which can be highly valuable for daily network management, especially when combined with network segmentation and metadata.
As an example, we group the quality of video and audio streams by the proxy servers. Fig.~\ref{fig:sanky_res} (resolution) and Fig.~\ref{fig:sanky_acr} (audio coverage ratio) shows this analysis at the country level. It can be seen that Google Meet sessions from our campus are mostly served by servers in the U.S., whereas Teams and Zoom are predominantly hosted by local servers. The majority of Meet sessions hosted by the U.S servers are not having good video quality, interestingly, this observation is also applicable for local Zoom servers. Considering the most important metric (\ie audio quality) for an online meeting, Teams sessions that are nearly all from local servers are quite optimized with ultra-high quality, whereas other quality levels are mostly contributed by overseas servers. Four local Zoom server IPs all under the same AS are frequently mapped to sessions with low and medium quality, requiring further investigation for the issues in placement and routing. 

\begin{figure}[t!]
    \includegraphics[width=\columnwidth]{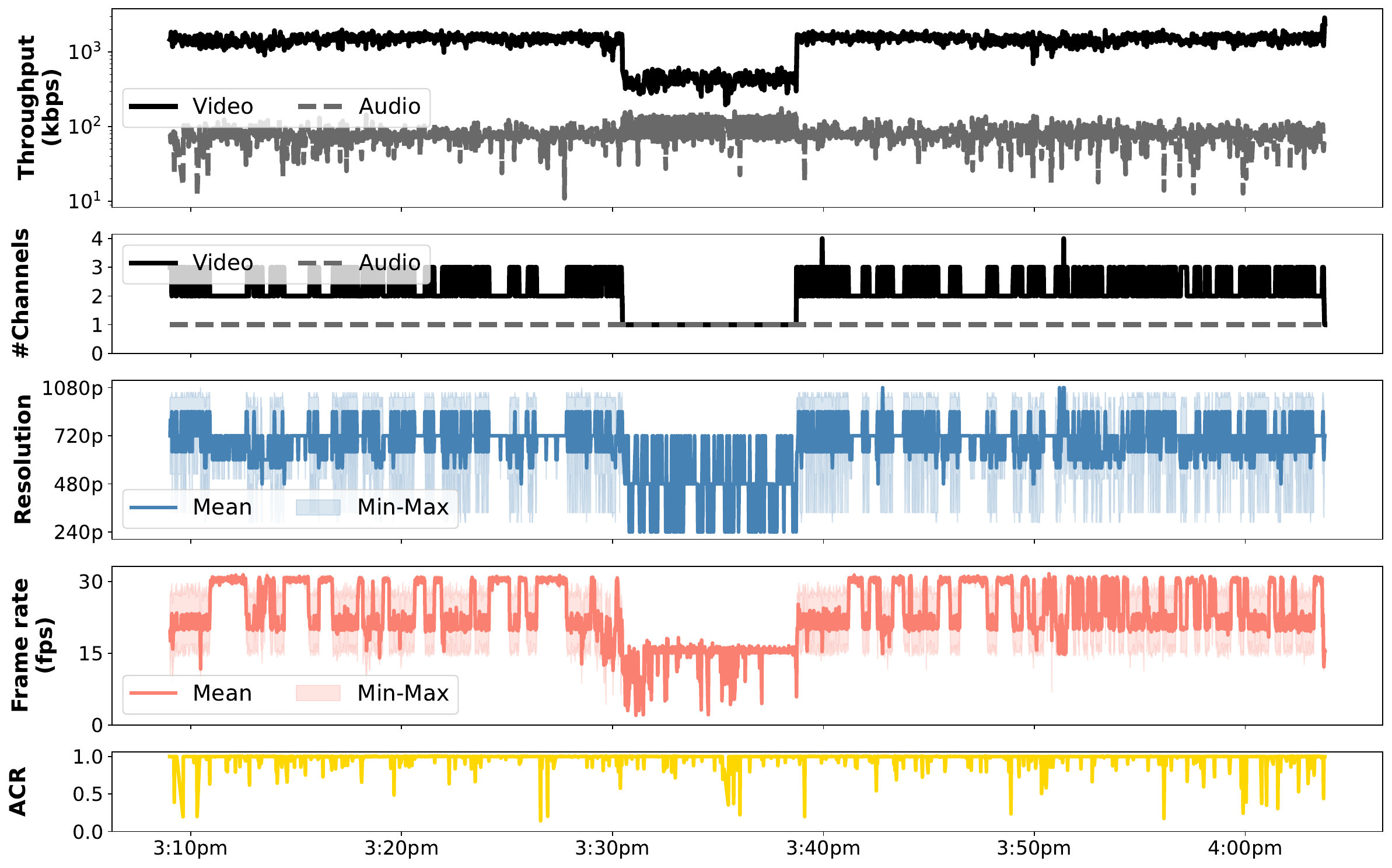}
    \vspace{-2mm}
    \caption{An example drill-down analysis showing QoE variations during a Teams conferencing session.}
    \label{fig:deploy_example}
    \vspace{-5mm}
\end{figure}

\textbf{An example drill-down analysis:} Our system produces descriptive contexts in time-series for each conferencing session. When coupled with network QoS metrics, this enables drill-down analysis of streaming quality issues as observed from the network.
As an example, Fig.~\ref{fig:deploy_example} shows the time-series data points generated by our system for a one-hour Teams session attended by one of the authors on campus and captured by our deployment. The data points include throughput, the number of concurrently active channels, and media quality metrics measured at one-second intervals.
Since more than one video channel is often present in this session, we report the mean, minimum, and maximum values for the two video quality metrics.

There are two to four video channels concurrently active due to attendees turning their videos on or off or starting and finishing screen sharing. An exception occurs during the period from 3:30pm to 3:40pm when the number of active video channels drops to one. During this interval, both video quality metrics (resolution and frame rate) also drop significantly from 720p–1080p to 240p-720p and from 15-30FPS to below 15FPS, respectively. The throughput of both audio and video traffic becomes more volatile.
The audio quality was also momentarily disrupted given the measured audio coverage ratio (ACR) dropped from nearly 1 to around 0.5. A plausible explanation is that network conditions during this 10-minute interval were degraded, thereby noticeably impacting the media quality perceived by meeting attendees. As confirmed by the author who attended the meeting, to ensure the continuity, all attendees except the current presenter were asked to turn off their videos to conserve bandwidth.

\section{Conclusion}
We presented a traffic analysis method for real-time measurement of user experience in video conferencing using only packet volumetric characteristics, agnostic to the full encryption of streaming packet headers. We began with a systematic traffic characterization of video conferencing flows on three major platforms, considering streaming contexts such as the number of multiplexed video and audio channels and their media quality. Driven by these insights, we developed a system that uses machine learning models using volumetric attributes from channel establishment packets for platform classification and set prediction models on packet volumetric vectors for precise measurement of video and audio quality per media channel. We evaluated a prototype and discussed deployment insights from our campus network for capacity planning and troubleshooting.

\section*{Acknowledgments}
We thank our anonymous shepherd and the reviewers for their comprehensive and insightful feedback. 
We thank our Masters Project students Zimo Li, Hanqin Tang, Yuchuan Tan, Hanyue Yu and Ruichen Zhang, who participated in the lab dataset collection.

\bibliographystyle{ACM-Reference-Format}
\bibliography{reference}

\appendix

\section{Ethics}\label{appendix:ethics}
We have obtained ethical clearance from our university ethics board (UNSW Human Research Ethics Advisory Panel approval number HC211007) that allows us to analyze campus traffic for Internet applications including video conferencing without being privy to user identities such as ID numbers and names. In our campus deployment, insights into video conferencing sessions were reported in an aggregated manner, preserving anonymity rather than identifying specific  users. In our analysis, no attempt was made to associate our analysis results with personal identities.

\section{Dataset Availability}\label{appendix:datasetAvailability}
To collect ground-truth traffic traces of video conferencing sessions, we recruited five student volunteers (their names will be acknowledged in the Acknowledgment) participated in our data collection with their device setup covering popular options such as Windows and macOS as visually shown in Fig.~\ref{fig:labSetup}. 
As for the meeting software, Google Meet has no native application and was accessed by all participants via Google Chrome browser version 140.0.7339.81. For Teams, three users used its native application and two users used Google Chrome browser.
For Zoom that has fully adopted encryption for its real-time streaming (RTP) headers, following the best practice from prior work such as \cite{passive_measurement_of_zoom}, we built a web client with the official Zoom Video SDK for Web version 2.2.12 that allows us to access the streaming information in the RTP headers before encryption. 
Aiming for data collection under realistic network conditions, the participants joined meetings from different access networks such as from home, lab, campus, and cafe. The collected sessions covers all seven days of week and 10am to 11pm of day.

Our collected traffic traces with their in-session context labels in CSV files as described in \S\ref{subsec:labDataset}, are publicly shared via our university cloud drive. The link to the cloud drive folder, together with the link to a collection of supplementary preprocessing scripts in a GitHub repository, are available on our academic website \cite{lyu_dataset} under the ``Video conferencing'' category.

\section{Training and Inference Details of the Set Prediction Models}
\label{appendix:set_pred_train_detail}

We discuss the details of the training and inference of the set prediction models for channel identification and media quality inference of a classified conferencing flow per inference interval.

As described in \S~\ref{sec:set-prediction}, the model is expected to produce an output channel vector $\mathcal{L}_{f,\Delta T}$ for a given flow $f$ over a time interval $\Delta T$ by processing the input packet vector $\mathcal{X}_{f,\Delta T}$. Specifically, the output channel vector is an unordered set with its cardinality $N$ indicating the number of concurrently active media channels, which can vary due to attendee activities and make fixed-dimensional output models unsuitable. As a common practice \cite{DETR}, to accommodate the variations in cardinality, our models are structured with fixed $M$ elements in the channel vector indicating the maximum number of concurrent channels a trained model can handle.
For each channel, the output vector contains its media type, video resolution, frame rate and audio coverage ratio.

\textbf{Training:} During training, a ground-truth data point can contain $N$ (with $N \leq M$) active channels. We pad the label set with dummy ``\textit{none}'' elements to make the size equal to the model output size $M$. In order to match the label and the model output, we perform bipartite matching using the Hungarian algorithm, followed by loss computation on the optimal match. This training process is standard practice for transformer-based set prediction models \cite{DETR}.
Specifically, let $\{(m_i, q_i)\}_{i=1}^{M}$ denote the padded ground-truth labels and let 
$\{(\hat{p}_j, \hat{q}_j)\}_{j=1}^{M}$ denote the set of model predictions. 
In addition, $m_i \in \{\mathrm{audio}, \mathrm{video}, \mathrm{none}\}$ is the ground-truth class label,
$q_i \in \mathbb{R}^3$ is the corresponding media quality vector, 
$\hat{p}_j \in [0,1]^3$ is the predicted class probability distribution, $\hat{q}_j \in \mathbb{R}^3$ is the predicted media quality vector, and $\Pi_M$ denotes the set of all permutations over $\{1, \dots, M\}$. 
We then define the pairwise matching cost between ground-truth index $i$ 
and prediction index $j$ as
$
c(i,j) = -\log \hat{p}_j(m_i) 
+ \mathbb{1}_{\{m_i \neq \mathrm{none}\}} 
\, \| \hat{q}_j - q_i \|_1.
$

The optimal assignment is obtained by solving the bipartite matching problem:
\[
\hat{\pi} = \arg\min_{\pi \in \Pi_M} 
\sum_{i=1}^{M} c\bigl(i, \pi(i)\bigr).
\]

The training loss is then computed over the matched pairs:
\[
\mathcal{L} = \sum_{i=1}^{M} \left[
-\log \hat{p}_{\hat{\pi}(i)}(m_i) 
+ \mathbb{1}_{\{m_i \neq \mathrm{none}\}} 
\, \lambda \, \| \hat{q}_{\hat{\pi}(i)} - q_i \|_1
\right].
\]

Notably, the hyperparameter $\lambda$ balances model performance by placing greater emphasis on channel identification (\ie $m$) or media quality inference (\ie $q$).
The second terms in the loss function for media quality are masked for metrics that are not applicable to the corresponding media type, \eg audio coverage ratio for a video channel.

\textbf{Inference:}
During real-time inference, the trained model always predicts $M$ elements in a channel vector as output per interval, \ie
$
\{(\hat{p}_j, \hat{q}_j)\}_{j=1}^M.
$
Within each element, the media type classification result ($\hat{p}_j$) will be checked against a pre-defined confidence threshold $\tau$: an element is removed from the channel vector as an invalid ``\textit{none}'' element if
$
\hat{p}_j(\mathrm{none}) \geq \tau.
$
Therefore, the output channel vector of the model becomes
$
\hat{\mathcal{L}}_{f,\Delta T}
=
\bigl\{
(\hat{m}_j, \hat{q}_j)
\;\big|\;
\hat{p}_j(\mathrm{none}) < \tau
\bigr\},
$ where $\hat{m}_j = \arg\max_{m \in \{\mathrm{audio},\, \mathrm{video}\}} \hat{p}_j(m)$ is the decoded media type of the $j$-th element.

\section{Additional Training and Inference Details for Conferencing Platform Classification}\label{Appendix:evaluation}

In order to train our platform classification module described in \ref{sec:platform_classification_method}, we gather a STUN finger printing dataset of all three platforms (Meet, Teams and Zoom). This dataset, overviewed in the ``\#Sessions'' section of Table~\ref{tab:evaluation}, is collected by repeatedly creating and joining meetings. To evaluate the capability of our method to filter out irrelevant real-time streaming flows (OOD) rather than misclassifying them as belonging to one of the known conferencing platforms, we augment this dataset with more than 1000 media streaming flows from other applications, including WhatsApp, QQChat, and Facebook.

This is achieved by using a distance based metric on the features computed from the STUN packets \ref{sec:platform_classification_method}. Let $\mathcal{C} = \{\text{Meet}, \text{Zoom}, \text{Teams}\}$ denote the set of known platforms, and let $f \in \mathbb{R}^d$ be the feature vector extracted from a given connection. We project the standardized features onto a discriminative subspace using Linear Discriminant Analysis (LDA), $z = W^\top f$, and compute the centroid of each known class in this subspace as
  $  \mu_c = \frac{1}{|S_c|} \sum_{i \in S_c} z_i, \forall c \in \mathcal{C},$
where $S_c$ is the set of training samples belonging to class $c$. Given a new connection, we compute the Euclidean distance from its projected features to the nearest class centroid as 
$d(z) = \min_{c \in \mathcal{C}} \lVert z - \mu_c \rVert_2,$ 
and flag it as out-of-distribution (OOD) if $d(z)$ exceeds a threshold $\tau$, set as the $95^{th}$ percentile of the distances observed on held-out known-class training data. Connections flagged as OOD are discarded, while the remaining in-distribution connections are passed to a trained random forest classifier to determine their platform label $\hat{c} \in \mathcal{C}$. This method correctly detects 98\% of OOD connections at a false positive rate of 5\% on known-class data.

\section{Additional Evaluation Results}\label{appendix:additionalEval}

\subsection{Comparing Our Platform Classification with Generic Flow Classification Methods}\label{appendix:genericClassificationMethod}
A number of prior works developed general-purpose network flow classification method with generic packet signatures and/or time-series patterns of packet streams. They are capable of classifying network flows that are properly labeled during training stage \cite{fastFlow,ggfast,RNN_CNN_classification,skype_traffic_classification,demystifying_commercial}. In this work, the platform classification is performed at the flow level and therefore can be alternatively performed with those techniques. 
However, compared to our ML classifiers with specialized attributes from the first $N$ STUN packets of media streaming flows, those generic flow classification methods fall short in macro F1 score (less than 90\%) and out-of-distribution (OOD) detection rate (less than 75\%), while also requiring more than ten packets to be processed. 

\subsection{Comparing with Prior Encryption-agnostic Methods for Two-Participant Sessions}\label{appendix:prior_work_comparison}

\begin{wraptable}{l}{0.3\columnwidth}
\vspace{-5mm}
  \small
  \caption{Comparing video frame rate estimation error (MAPE) of prior encryption-agnostic methods and our method on two-participant sessions.}
  \label{tab:prior_work_comparison}
  \vspace{-3mm}
    \resizebox{\linewidth}{!}{
  \begin{tabular}{l ccc}
    \toprule
    \textbf{Method} & \textbf{Meet} & \textbf{Teams} & \textbf{Zoom} \\
    \midrule
    \cite{no_app_layer}  & 6.3\% & 16.5\% & 6.9\% \\
    \cite{cisco_media_detection_video_qoe_encryption}  & 11.5\% & 28.8\% & 19.1\% \\
    \textbf{Ours} & 5.9\% & 7.4\% & 4.5\% \\
    \bottomrule
  \end{tabular}}
  \vspace{-5mm}
\end{wraptable}

Apart from a large body of prior methods that make inference on conferencing sessions using unencrypted RTP header fields, two recently developed encryption-agnostic methods \cite{no_app_layer,cisco_media_detection_video_qoe_encryption} estimate frame rate of the single video channel in two-participant sessions on aggregated attributes from packet sizes and inter-arrival times. 
Our precise method is not only applicable to sessions with more than two participants and QoE metrics for both video and audio channels, but also has better accuracy in estimating video frame rate for only two-participant sessions. To demonstrate it, we provide the comparison results in Table~\ref{tab:prior_work_comparison}. 
We can conclude that our method, which identifies packets belonging to each video frame, outperforms the two prior methods that work on aggregated volumetric attributes in terms of the mean absolute percentage error (MAPE). Noting that the work in \cite{no_app_layer} uses volumetric attributes per packet groups clustered with heuristic criteria such as packet sizes, exhibits closer performance to our method.
As for channel identification, both heuristic thresholds used in \cite{no_app_layer,cisco_media_detection_video_qoe_encryption} and our set prediction model achieved similarly high accuracy on two-participant sessions that can have at most one video and one audio channel in the streaming flows.

\subsection{Ablation Studies}\label{appendix:ablation}
We provide more evaluation results in our accepted version at ACM SIGMETRICS 2027.

\subsection{Evaluation on Generalization}\label{appendix:generalization}
We provide more evaluation results in our accepted version at ACM SIGMETRICS 2027.

\end{document}